\documentclass[twocolumn,tighten,times,trackchanges]{aastex631}
\newif\ifprintauthors
\printauthorsfalse

\usepackage{amsmath}

\let\keeptoday\today
\def\today{\keeptoday, GitID {\normalfont 54de19fe-dirty
}}

\usepackage{siunitx}
\DeclareSIUnit\parsec{pc}
\DeclareSIUnit\Mpc{\mega\parsec}

\usepackage{txfonts}
\newlength{\capheight}
\usepackage{textgreek}
\usepackage{acronym}
\usepackage{xspace}
\usepackage{multirow}

\definecolor{NOTECOLOR}{rgb}{0.4, 0.2, 0.1}
\definecolor{notecolor}{rgb}{1.0, 0.1, 0.1}
\definecolor{GREEN}{rgb}{0.0, 0.4, 0.0}

\usepackage{amstext}

\makeatletter
\@ifpackageloaded{cleveref}{
  \AtBeginDocument{
    \def\ltx@label#1{\cref@label{#1}}%
    \def\label@in@display@noarg#1{\cref@old@label@in@display{#1}}%
    \def\label@in@mmeasure@noarg#1{%
      \begingroup%
        \measuring@false%
        \cref@old@label@in@display{#1}%
      \endgroup}%
  }
}{}
\makeatother

\protected\def\protectedacused{\acused}

\acrodef{LIGO}[LIGO]{Laser Interferometer Gravitational-Wave Observatory}
\acrodef{LHO}[LHO]{\ac{LIGO} Hanford Observatory}
\acrodef{LLO}[LLO]{\ac{LIGO} Livingston Observatory}
\acrodef{KAGRA}[KAGRA]{KAGRA}\acused{KAGRA}
\acrodef{iKAGRA}[iKAGRA]{initial \ac{KAGRA}}
\acrodef{bKAGRA}[bKAGRA]{baseline \ac{KAGRA}}
\acrodef{GEO}[GEO\,600]{GEO\,600 \ac{GW} detector}
\acrodef{aLIGO}{Advanced \ac{LIGO}}
\acrodef{A+}{Advanced+ \ac{LIGO}}
\acrodef{Asharp}[\ensuremath{\text{A}^\sharp}]{\ac{LIGO} \acs{Asharp}}
\acrodef{AdV}{Advanced \acl{Virgo}}
\acrodef{AdV+}{Advanced \acl{Virgo}+}
\acrodef{Virgo}{Virgo}\acused{Virgo}
\acrodef{VirgoNEXT}[Virgo\_nEXT]{Virgo\_nEXT}\acused{VirgoNEXT}

\acrodef{LSC}[LSC]{\acs{LIGO} Scientific Collaboration}
\acrodef{LV}[LV]{\acs{LIGO}--\acs{Virgo} Collaboration\protect\protectedacused{LVC}}
\acrodef{LVC}[LV]{\acs{LIGO}--\acs{Virgo} Collaboration\protect\protectedacused{LV}}
\acrodef{LVK}[LVK]{\acs{LIGO}--\ac{Virgo}--\ac{KAGRA} Collaboration}
\acrodef{IGWN}[IGWN]{International \ac{GWH} Observatory Network}

\acrodef{O1}[O1]{first observing run}
\acrodef{O2}[O2]{second observing run}
\acrodef{O3}[O3]{third observing run}
\acrodef{O3a}[O3a]{first half of the third observing run}
\acrodef{O3b}[O3b]{second half of the third observing run}
\acrodef{O3GK}[O3GK]{observing run}
\acrodef{O4}[O4]{fourth observing run}
\acrodef{O4a}[O4a]{first part of the fourth observing run}
\acrodef{O4b}[O4b]{second part of the fourth observing run}
\acrodef{O4c}[O4c]{third (and final) part of the fourth observing run}
\acrodef{IR1}[IR1]{intermediate run 1}
\acrodef{O5}[O5]{fifth observing run}

\acrodef{BH}[BH]{black hole}
\acrodef{BBH}[BBH]{binary \ac{BH}}
\acrodef{BNS}[BNS]{binary \ac{NS}}
\acrodef{IMBH}[IMBH]{intermediate-mass \ac{BH}}
\acrodef{NS}[NS]{neutron star}
\acrodef{BHNS}[BHNS]{\ac{BH}--\ac{NS} binary}
\acrodefplural{BHNS}[BHNSs]{\ac{BH}--\ac{NS} binaries}
\acrodef{NSBH}[NSBH]{\ac{NS}--\ac{BH} binary}
\acrodefplural{NSBH}[NSBHs]{\ac{NS}--\ac{BH} binaries}
\acrodef{PBH}[PBH]{primordial \ac{BH}}
\acrodef{CBC}[CBC]{compact binary coalescence}

\acrodef{GW}[GW]{gravitational wave\protect\protectedacused{GWH}}
\acrodef{GWH}[GW]{gravitational-wave\protect\protectedacused{GW}}
\acrodef{IFO}[IFO]{interferometer}
\acrodef{SNR}[SNR]{signal-to-noise ratio}
\acrodef{FAR}[FAR]{false-alarm rate}
\acrodef{IFAR}[IFAR]{inverse false-alarm rate}
\acrodef{FAP}[FAP]{false alarm probability}
\acrodef{PSD}[PSD]{power spectral density}
\acrodef{GR}[GR]{general relativity}
\acrodef{NR}[NR]{numerical relativity}
\acrodef{PN}[PN]{post-Newtonian}
\acrodef{EOB}[EOB]{effective-one-body}
\acrodef{ROM}[ROM]{reduced-order model}
\acrodef{IMR}[IMR]{inspiral--merger--ringdown}
\acrodef{PDF}[pdf]{probability density function}
\acrodef{PE}[PE]{parameter estimation}
\acrodef{CI}[CI]{credible interval}
\acrodef{CL}[CL]{credible level}
\acrodef{EOS}[EoS]{equation of state}
\acrodef{KLD}[KLD]{Kullback--Leibler divergence}
\acrodef{JSD}[JSD]{Jensen--Shannon divergence}
\acrodef{GCN}[GCN]{General Coordinates Network}
\acrodef{GWTC}[GWTC]{Gravitational-Wave Transient Catalog}
\acrodef{GWOSC}[GWOSC]{Gravitational Wave Open Science Center}
\acrodef{WDM}[WDM]{Wilson--Daubechies--Meyer}
\acrodef{DQR}[DQR]{data-quality report}

\acrodef{CWB}[cWB]{coherent WaveBurst}
\acrodef{LAL}[LAL]{\ac{LIGO} algorithm library}

\acrodef{CHRoCC}{central heating radius of curvature correction}
\acrodef{NonSENS}{non-stationary estimation and noise subtraction}
\acrodef{RF}{radio frequency}
\acrodef{PNC}{phase noise cancellation}
\acrodef{ASC}{alignment sensing and control}
\acrodef{WFS}{wave-front sensing}
\acrodef{BPC}{beam position control}
\acrodef{ADS}{alignment dither systems}
\acrodef{OMC}{output mode cleaner}
\acrodef{LVDTs}{linear variable differential transformers}
\acrodef{GAS}{geometrical anti-spring}

\acrodef{PTA}{Pulsar Timing Array}

\newcommand\gwtc[1][?]{\mbox{GWTC\if#1?\else-#1\fi}}
\newcommand\thisgwtcversionmajor{5}
\newcommand\thisgwtcversionminor{0}
\newcommand\thisgwtcversionfull{\thisgwtcversionmajor.\thisgwtcversionminor}
\newcommand\thisgwtcversion\thisgwtcversionfull

\newcommand\PEpdfp{\ensuremath{p}}
\newcommand\PEdata{\ensuremath{d}}
\newcommand{\PEparameter}{\ensuremath{\boldsymbol{\theta}}}%

\newcommand\PEhyparameter{\ensuremath{\boldsymbol\Lambda}}
\newcommand\PEpdf[2][?]{\ensuremath{\PEpdfp({#2}\ifx#1?\else | {#1}\fi)}}

\newcommand\PEpriorpdfpi{\ensuremath{\pi}}
\newcommand\PEpdfprior[1]{\ensuremath{\PEpriorpdfpi({#1})}}
\newcommand\PEprior[1][\PEparameter]{\PEpdfprior{#1}}
\newcommand\PEpriorpe[1][\PEparameter]{{\let\keepPEpriorpdfpi\PEpriorpdfpi\def\PEpriorpdfpi{\keepPEpriorpdfpi_{\text{PE}}}\PEprior[#1]\let\PEpriorpdfpi\keepPEpriorpdfpi}}

\newcommand{\soft}[1]{\textsc{#1}}

\newcommand{\GSTLAL}{\soft{GstLAL}\xspace}

\newcommand{\CWB}{\soft{cWB}\xspace}

\newcommand{\PYCBC}{\soft{PyCBC}\xspace}
\newcommand{\MBTA}{\soft{MBTA}\xspace}

\newcommand{\BAYESWAVE}{\soft{BayesWave}\xspace}
\newcommand{\BILBY}{\soft{Bilby}\xspace}

\newcommand{\LALSUITE}{\soft{LALSuite}\xspace}

\newcommand{\ASIMOV}{\soft{Asimov}\xspace}
\newcommand{\PESUMMARY}{\soft{PESummary}\xspace}

\newcommand{\NUMPY}{\soft{NumPy}\xspace}
\newcommand{\SCIPY}{\soft{SciPy}\xspace}
\newcommand{\MATPLOTLIB}{\soft{Matplotlib}\xspace}
\newcommand{\SEABORN}{\soft{seaborn}\xspace}
\newcommand{\GWPY}{\soft{GWpy}\xspace}
\newcommand{\DYNESTY}{\soft{Dynesty}\xspace}

\newcommand{\IMRPhenomXPHM}{\soft{IMRPhenomXPHM}\xspace}
\newcommand{\IMRPhenomXPHMST}{\soft{IMRPhenomXPHM\_SpinTaylor}\xspace}

\acrodef{LSC}[LSC]{LIGO Scientific Collaboration}
\acrodef{LVC}[LVC]{LIGO Scientific and Virgo Collaboration}
\acrodef{aLIGO}{Advanced Laser Interferometer Gravitational-Wave Observatory}
\acrodef{aVirgo}{Advanced Virgo}
\acrodef{LIGO}[LIGO]{Laser Interferometer Gravitational-Wave Observatory}
\acrodef{IFO}[IFO]{interferometer}
\acrodef{LHO}[LHO]{LIGO-Hanford}
\acrodef{LLO}[LLO]{LIGO-Livingston}
\acrodef{O2}[O2]{second observing run}
\acrodef{O1}[O1]{first observing run}
\acrodef{O3}[O3]{third observing run}
\acrodef{O3a}[O3a]{first half of the third observing run}
\acrodef{O3b}[O3b]{second half of the third observing run}

\acrodef{BH}[BH]{black hole} 
\acrodef{BBH}[BBH]{binary black hole}
\acrodef{BNS}[BNS]{binary neutron star}
\acrodef{IMBH}[IMBH]{intermediate-mass black hole}
\acrodef{NS}[NS]{neutron star}
\acrodef{BHNS}[BHNS]{black hole--neutron star binaries}
\acrodef{NSBH}[NSBH]{neutron star--black hole binary}
\acrodef{PBH}[PBH]{primordial black hole binaries}
\acrodef{CBC}[CBC]{compact binary coalescence}
\acrodef{GW}[GW]{gravitational wave}
\acrodef{GWH}[GW]{gravitational-wave}
\acrodef{EM}[EM]{electromagnetic}

\acrodef{CWB}[cWB]{coherent WaveBurst}
\acrodef{SNR}[SNR]{signal-to-noise ratio}
\acrodef{IFAR}[IFAR]{inverse false alarm rate}
\acrodef{FAR}[FAR]{false alarm rate}
\acrodef{FAP}[FAP]{false alarm probability}
\acrodef{PSD}[PSD]{power spectral density}

\acrodef{LCDM}[$\Lambda$CDM]{Lambda cold dark matter}
\acrodef{FLRW}[FLRW]{Friedmann\textendash Lema\^itre\textendash Robertson\textendash Walker}
\acrodef{LSS}[LSS]{large scale structure}

\acrodef{GR}[GR]{general relativity}
\acrodef{NR}[NR]{numerical relativity}
\acrodef{PN}[PN]{post-Newtonian}
\acrodef{EOB}[EOB]{effective-one-body}
\acrodef{ROM}[ROM]{reduced-order model}
\acrodef{IMR}[IMR]{inspiral--merger--ringdown}

\acrodef{PDF}[PDF]{probability density function}
\acrodef{PE}[PE]{parameter estimation}
\acrodef{CI}[CI]{credible interval}
\acrodef{CR}[CR]{credible region}

\acrodef{EOS}[EoS]{equation of state}

\acrodef{LAL}[LAL]{LIGO Algorithm Library}
\acrodef{MC}[MC]{Monte Carlo}
\acrodef{KLD}[KLD]{Kullback--Leibler divergence}
\acrodef{JSD}[JSD]{Jensen--Shannon divergence}

\newcommand{\gwtcfive}[0]{GWTC-5.0\xspace}
\newcommand{\gwtcsix}[0]{GWTC-6.0\xspace}

\newcommand{\DLGW}{\ensuremath{D_\mathrm{L}^\mathrm{GW}}}
\newcommand{\DLEM}{\ensuremath{D_\mathrm{L}^{\mathrm{EM}}}}

\newcommand{\Hunit}{\ensuremath{\text{km\,s}^{-1}\,\text{Mpc}^{-1}}}

\acrodef{PLP}[PLP]{\textsc{PowerLaw+Peak}\xspace}
\acrodef{MLTP}[MLTP]{\textsc{Multi Peak}\xspace}
\newcommand{\fullpop}[0]{\textsc{FullPop}-4.0\xspace}
\newcommand{\fullpopthreepeak}[0]{\textsc{FullPop 3 Peaks}\xspace}
\newcommand{\bspline}[0]{\textsc{B-Spline}\xspace}

\acrodef{EFT}[EFT]{effective field theory}
\acrodef{CMB}[CMB]{cosmic microwave background}
\acrodef{ISW}[ISW]{integrated Sachs--Wolfe}

\newcommand{\gwcosmo}{\texttt{gwcosmo}\xspace}
\newcommand{\icarogw}{\texttt{icarogw}\xspace}

\newcommand{\HzeroImprovementCatAndEmptyfiducialsixty}{{\ensuremath{3.5\%}}}

\newcommand{\gladep}{\textsc{GLADE+ $K_s$-band}\xspace}
\newcommand{\des}{\textsc{DES $r$-band}\xspace}

\newcommand{\NbrCBCtotgwtcsix}{\ensuremath{303}\xspace}
\newcommand{\NbrCBCtotgwtcsixNOBRIGHT}{\ensuremath{302}\xspace}
\newcommand{\NbrCBCgwtcsix}{\ensuremath{61}\xspace}
\newcommand{\FARcutgwtcsix}{\ensuremath{0.25}\xspace}

\newcommand{\HzeroLambdaCDMSpectralFullPopgwtcsixsixty}{\ensuremath{68.7_{-12.1}^{+12.2}}\xspace}
\newcommand{\HzeroLambdaCDMSpectralFullPopgwtcsixninety}{\ensuremath{_{-19.4}^{+21.1}}\xspace}
\newcommand{\HzeroLambdaCDMSpectralFullPopThreePeaksgwtcsixsixty}{\ensuremath{63.6_{-11.9}^{+12.6}}\xspace}
\newcommand{\HzeroLambdaCDMSpectralFullPopThreePeaksgwtcsixninety}{\ensuremath{_{-18.7}^{+21.1}}\xspace}
\newcommand{\HzeroLambdaCDMSpectralFullPopDefaultGaussgwtcsixsixty}{\ensuremath{70.7_{-11.4}^{+13.0}}\xspace}
\newcommand{\HzeroLambdaCDMSpectralFullPopDefaultGaussgwtcsixninety}{\ensuremath{_{-18.3}^{+21.2}}\xspace}
\newcommand{\HzeroLambdaCDMSpectralFullPopThreePeaksDefaultGaussgwtcsixsixty}{\ensuremath{65.3_{-10.3}^{+11.9}}\xspace}
\newcommand{\HzeroLambdaCDMSpectralFullPopThreePeaksDefaultGaussgwtcsixninety}{\ensuremath{_{-17.1}^{+19.9}}\xspace}
\newcommand{\HzeroLambdaCDMSpectralFullPopTransitionGaussgwtcsixsixty}{\ensuremath{65.0_{-8.8}^{+9.6}}\xspace}
\newcommand{\HzeroLambdaCDMSpectralFullPopTransitionGaussgwtcsixninety}{\ensuremath{_{-14.4}^{+15.8}}\xspace}
\newcommand{\HzeroLambdaCDMSpectralFullPopThreePeaksTransitionGaussgwtcsixsixty}{\ensuremath{62.1_{-8.8}^{+8.1}}\xspace}
\newcommand{\HzeroLambdaCDMSpectralFullPopThreePeaksTransitionGaussgwtcsixninety}{\ensuremath{_{-14.1}^{+13.5}}\xspace}
\newcommand{\HzeroLambdaCDMSpectralFullPopLinearChieffQgwtcsixsixty}{\ensuremath{65.3_{-9.8}^{+10.9}}\xspace}
\newcommand{\HzeroLambdaCDMSpectralFullPopLinearChieffQgwtcsixninety}{\ensuremath{_{-15.4}^{+18.0}}\xspace}
\newcommand{\HzeroLambdaCDMSpectralFullPopThreePeaksLinearChieffQgwtcsixsixty}{\ensuremath{61.4_{-9.7}^{+10.5}}\xspace}
\newcommand{\HzeroLambdaCDMSpectralFullPopThreePeaksLinearChieffQgwtcsixninety}{\ensuremath{_{-17.0}^{+18.0}}\xspace}
\newcommand{\HzeroLambdaCDMSpectralFullPopLinearChieffZgwtcsixsixty}{\ensuremath{62.2_{-11.2}^{+12.5}}\xspace}
\newcommand{\HzeroLambdaCDMSpectralFullPopLinearChieffZgwtcsixninety}{\ensuremath{_{-18.3}^{+21.0}}\xspace}
\newcommand{\HzeroLambdaCDMSpectralFullPopThreePeaksLinearChieffZgwtcsixsixty}{\ensuremath{57.6_{-10.9}^{+12.3}}\xspace}
\newcommand{\HzeroLambdaCDMSpectralFullPopThreePeaksLinearChieffZgwtcsixninety}{\ensuremath{_{-17.1}^{+19.3}}\xspace}
\newcommand{\HzeroLambdaCDMSpectralBSplinesgwtcsixsixty}{\ensuremath{65.1_{-14.1}^{+14.9}}\xspace}
\newcommand{\HzeroLambdaCDMSpectralBSplinesgwtcsixninety}{\ensuremath{_{-21.6}^{+25.1}}\xspace}

\newcommand{\HzeroLambdaCDMDarkGLADEepsOneFullPopgwtcsixsixty}{\ensuremath{70.9_{-9.6}^{+11.4}}\xspace}
\newcommand{\HzeroLambdaCDMDarkGLADEepsOneFullPopgwtcsixninety}{\ensuremath{_{-15.6}^{+20.1}}\xspace}
\newcommand{\HzeroLambdaCDMDarkGLADEepsZeroFullPopgwtcsixsixty}{\ensuremath{70.3_{-11.0}^{+12.4}}\xspace}
\newcommand{\HzeroLambdaCDMDarkGLADEepsZeroFullPopgwtcsixninety}{\ensuremath{_{-18.3}^{+20.9}}\xspace}
\newcommand{\HzeroLambdaCDMDarkDESepsOneFullPopgwtcsixsixty}{\ensuremath{71.0_{-11.0}^{+11.6}}\xspace}
\newcommand{\HzeroLambdaCDMDarkDESepsOneFullPopgwtcsixninety}{\ensuremath{_{-19.3}^{+18.5}}\xspace}
\newcommand{\HzeroLambdaCDMDarkDESepsZeroFullPopgwtcsixsixty}{\ensuremath{70.0_{-11.1}^{+11.5}}\xspace}
\newcommand{\HzeroLambdaCDMDarkDESepsZeroFullPopgwtcsixninety}{\ensuremath{_{-19.1}^{+19.0}}\xspace}
\newcommand{\HzeroLambdaCDMDarkDELVEepsOneFullPopgwtcsixsixty}{\ensuremath{73.0_{-11.3}^{+11.6}}\xspace}
\newcommand{\HzeroLambdaCDMDarkDELVEepsOneFullPopgwtcsixninety}{\ensuremath{_{-18.9}^{+19.2}}\xspace}
\newcommand{\HzeroLambdaCDMDarkDELVEepsZeroFullPopgwtcsixsixty}{\ensuremath{71.4_{-12.0}^{+12.0}}\xspace}
\newcommand{\HzeroLambdaCDMDarkDELVEepsZeroFullPopgwtcsixninety}{\ensuremath{_{-19.9}^{+19.3}}\xspace}
\newcommand{\HzeroLambdaCDMDarkGLADEepsOneFullPopThreePeaksgwtcsixsixty}{\ensuremath{67.0_{-9.6}^{+10.3}}\xspace}
\newcommand{\HzeroLambdaCDMDarkGLADEepsOneFullPopThreePeaksgwtcsixninety}{\ensuremath{_{-15.5}^{+18.3}}\xspace}
\newcommand{\HzeroLambdaCDMDarkGLADEepsZeroFullPopThreePeaksgwtcsixsixty}{\ensuremath{64.6_{-10.6}^{+11.7}}\xspace}
\newcommand{\HzeroLambdaCDMDarkGLADEepsZeroFullPopThreePeaksgwtcsixninety}{\ensuremath{_{-16.9}^{+19.8}}\xspace}
\newcommand{\HzeroLambdaCDMDarkDESepsOneFullPopThreePeaksgwtcsixsixty}{\ensuremath{66.9_{-10.9}^{+11.2}}\xspace}
\newcommand{\HzeroLambdaCDMDarkDESepsOneFullPopThreePeaksgwtcsixninety}{\ensuremath{_{-18.7}^{+18.6}}\xspace}
\newcommand{\HzeroLambdaCDMDarkDESepsZeroFullPopThreePeaksgwtcsixsixty}{\ensuremath{65.4_{-11.4}^{+11.4}}\xspace}
\newcommand{\HzeroLambdaCDMDarkDESepsZeroFullPopThreePeaksgwtcsixninety}{\ensuremath{_{-19.3}^{+19.2}}\xspace}
\newcommand{\HzeroLambdaCDMDarkDELVEepsOneFullPopThreePeaksgwtcsixsixty}{\ensuremath{68.8_{-11.6}^{+11.6}}\xspace}
\newcommand{\HzeroLambdaCDMDarkDELVEepsOneFullPopThreePeaksgwtcsixninety}{\ensuremath{_{-20.9}^{+18.8}}\xspace}
\newcommand{\HzeroLambdaCDMDarkDELVEepsZeroFullPopThreePeaksgwtcsixsixty}{\ensuremath{66.4_{-11.7}^{+12.2}}\xspace}
\newcommand{\HzeroLambdaCDMDarkDELVEepsZeroFullPopThreePeaksgwtcsixninety}{\ensuremath{_{-20.3}^{+19.8}}\xspace}
\newcommand{\HzeroLambdaCDMDarkGLADEepsOneBSplinesgwtcsixsixty}{\ensuremath{69.4_{-10.1}^{+14.3}}\xspace}
\newcommand{\HzeroLambdaCDMDarkGLADEepsOneBSplinesgwtcsixninety}{\ensuremath{_{-17.6}^{+26.2}}\xspace}
\newcommand{\HzeroLambdaCDMDarkDESepsOneBSplinesgwtcsixsixty}{\ensuremath{69.0_{-13.1}^{+13.4}}\xspace}
\newcommand{\HzeroLambdaCDMDarkDESepsOneBSplinesgwtcsixninety}{\ensuremath{_{-22.5}^{+22.3}}\xspace}
\newcommand{\HzeroLambdaCDMDarkDELVEepsOneBSplinesgwtcsixsixty}{\ensuremath{70.4_{-15.5}^{+14.2}}\xspace}
\newcommand{\HzeroLambdaCDMDarkDELVEepsOneBSplinesgwtcsixninety}{\ensuremath{_{-27.5}^{+25.0}}\xspace}

\newcommand{\HzeroWCDMSpectralFullPopgwtcsixsixty}{\ensuremath{65.9_{-12.4}^{+18.5}}\xspace}
\newcommand{\HzeroWCDMSpectralFullPopgwtcsixninety}{\ensuremath{_{-19.3}^{+35.8}}\xspace}
\newcommand{\HzeroWCDMSpectralFullPopThreePeaksgwtcsixsixty}{\ensuremath{62.0_{-13.0}^{+19.7}}\xspace}
\newcommand{\HzeroWCDMSpectralFullPopThreePeaksgwtcsixninety}{\ensuremath{_{-19.8}^{+37.8}}\xspace}

\newcommand{\HzeroXinSpectralFullPopThreePeaksgwtcsixsixty}{\ensuremath{70.8_{-16.2}^{+21.9}}\xspace}
\newcommand{\HzeroXinSpectralFullPopThreePeaksgwtcsixninety}{\ensuremath{_{-24.9}^{+36.5}}\xspace}
\newcommand{\HzeroXinSpectralFullPopgwtcsixsixty}{\ensuremath{73.7_{-17.4}^{+23.1}}\xspace}
\newcommand{\HzeroXinSpectralFullPopgwtcsixninety}{\ensuremath{_{-26.1}^{+36.8}}\xspace}
\newcommand{\HzeroXinSpectralBsplinegwtcsixsixty}{\ensuremath{76.5_{-21.7}^{+23.9}}\xspace}
\newcommand{\HzeroXinSpectralBsplinegwtcsixninety}{\ensuremath{_{-31.4}^{+36.8}}\xspace}

\newcommand{\HzeroAlphaMSpectralFullPopThreePeaksgwtcsixsixty}{\ensuremath{80.1_{-21.7}^{+22.7}}\xspace}
\newcommand{\HzeroAlphaMSpectralFullPopThreePeaksgwtcsixninety}{\ensuremath{_{-31.9}^{+33.2}}\xspace}
\newcommand{\HzeroAlphaMSpectralFullPopgwtcsixsixty}{\ensuremath{77.6_{-19.4}^{+23.8}}\xspace}
\newcommand{\HzeroAlphaMSpectralFullPopgwtcsixninety}{\ensuremath{_{-30.0}^{+35.0}}\xspace}
\newcommand{\HzeroAlphaMSpectralBsplinegwtcsixsixty}{\ensuremath{85.4_{-24.9}^{+22.8}}\xspace}
\newcommand{\HzeroAlphaMSpectralBsplinegwtcsixninety}{\ensuremath{_{-38.0}^{+30.7}}\xspace}

\newcommand{\HzeroHeadlinesixtygwtcsix}{\ensuremath{71.9_{-6.3}^{+8.8}}\xspace}

\newcommand{\HzeroHeadlineCombinedsixtygwtcsix}{\ensuremath{71.9_{-6.3}^{+8.8}}\xspace}
\newcommand{\HzeroHeadlineCombinedsixtygwtcsixninety}{\ensuremath{_{-9.8}^{+14.9}}\xspace}
\newcommand{\HzeroHeadlineCombinedSpectralsixtygwtcsix}{\ensuremath{71.0_{-6.4}^{+9.3}}\xspace}
\newcommand{\HzeroHeadlineCombinedSpectralsixtygwtcsixninety}{\ensuremath{_{-10.2}^{+16.2}}\xspace}
\newcommand{\HzeroHeadlineSpectralsixtygwtcsix}{\ensuremath{68.7_{-12.1}^{+12.2}}\xspace}

\newcommand{\HzeroHeadlineCatalogsixtygwtcsix}{\ensuremath{71.0_{-11.0}^{+11.6}}\xspace}

\newcommand{\HzeroSpinBrightsixtygwtcsix}{\ensuremath{68.9_{-5.8}^{+6.5}}\xspace}

\newcommand{\preferredmassmodelgwtcsix}{\textsc{FullPop-4.0}\xspace}

\newcommand{\BFHzeroMassFullPopgwtcsix}{\ensuremath{0.00 \pm 0.08}\xspace}
\newcommand{\BFHzeroDarkGladePlusUnigwtcsix}{\ensuremath{0.07 \pm 0.08}\xspace}
\newcommand{\BFHzeroDarkGladePlusLumgwtcsix}{\ensuremath{-0.16 \pm 0.08}\xspace}
\newcommand{\BFHzeroDarkDESUnigwtcsix}{\ensuremath{0.06 \pm 0.08}\xspace}
\newcommand{\BFHzeroDarkDESLumgwtcsix}{\ensuremath{-0.10 \pm 0.08}\xspace}
\newcommand{\BFHzeroDarkDELVEUnigwtcsix}{\ensuremath{-0.14 \pm 0.08}\xspace}
\newcommand{\BFHzeroDarkDELVELumgwtcsix}{\ensuremath{-0.23 \pm 0.08}\xspace}
\newcommand{\BFHzeroMassFullPopBPLThreePgwtcsix}{\ensuremath{0.08 \pm 0.08}\xspace}
\newcommand{\BFHzeroDarkGladePlusUnithreePgwtcsix}{\ensuremath{0.20 \pm 0.09}\xspace}
\newcommand{\BFHzeroDarkGladePlusLumthreePgwtcsix}{\ensuremath{-0.02 \pm 0.09}\xspace}
\newcommand{\BFHzeroDarkDESUnithreePgwtcsix}{\ensuremath{0.06 \pm 0.08}\xspace}
\newcommand{\BFHzeroDarkDESLumthreePgwtcsix}{\ensuremath{0.00 \pm 0.08}\xspace}
\newcommand{\BFHzeroDarkDELVEUnithreePgwtcsix}{\ensuremath{-0.18 \pm 0.08}\xspace}
\newcommand{\BFHzeroDarkDELVELumthreePgwtcsix}{\ensuremath{-0.25 \pm 0.08}\xspace}
\newcommand{\BFHzeroSpinGaussiangwtcsix}{\ensuremath{0.00 \pm 0.15}\xspace}
\newcommand{\BFHzeroSpinTransitiongwtcsix}{\ensuremath{9.15 \pm 0.15}\xspace}
\newcommand{\BFHzeroSpinLinearChiEffQgwtcsix}{\ensuremath{-1.79 \pm 0.17}\xspace}
\newcommand{\BFHzeroSpinLinearChiEffZgwtcsix}{\ensuremath{-16.05 \pm 0.16}\xspace}
\newcommand{\BFHzeroSpinGaussianThreePgwtcsix}{\ensuremath{0.00 \pm 0.15}\xspace}
\newcommand{\BFHzeroSpinTransitionThreePgwtcsix}{\ensuremath{9.55 \pm 0.16}\xspace}
\newcommand{\BFHzeroSpinLinearChiEffQThreePgwtcsix}{\ensuremath{-2.25 \pm 0.18}\xspace}
\newcommand{\BFHzeroSpinLinearChiEffZThreePgwtcsix}{\ensuremath{-16.33 \pm 0.17}\xspace}
\newcommand{\BFHzeroMassBsplinegwtcsix}{\ensuremath{-5.12 \pm 0.13}\xspace}
\newcommand{\BFHzeroDarkGladePlusLumBsplinegwtcsix}{\ensuremath{-5.43 \pm 0.13}\xspace}
\newcommand{\BFHzeroDarkDESLumBsplinegwtcsix}{\ensuremath{-5.17 \pm 0.13}\xspace}
\newcommand{\BFHzeroDarkDELVELumBsplinegwtcsix}{\ensuremath{-5.49 \pm 0.13}\xspace}

\newcommand{\delve}{\textsc{DELVE $r$-band}\xspace}

\newcommand{\HzeroImprovementGladePepsOneSpectral}{\ensuremath{13.5\%}\xspace}
\newcommand{\HzeroImprovementDESEmptyfiducialSpectral}{\ensuremath{7.2\%}\xspace}
\newcommand{\HzeroImprovementDELVEAndEmptyfiducialSpectral}{\ensuremath{6.0\%}\xspace}
\newcommand{\HzeroImprovementSpinTransAndDefaultFullpopSpectral}{\ensuremath{24.7\%}\xspace}
\newcommand{\HzeroImprovementSpinTransAndUniformFullpopSpectral}{\ensuremath{27.6\%}\xspace}

\newcommand{\HzeroImprovementCombinedsixtyfromgwtcfive}{\ensuremath{8.5\%}\xspace}
\newcommand{\HzeroImprovementspectralsixtyfromgwtcfive}{\ensuremath{15.1\%}\xspace}
\newcommand{\HzeroImprovementdarksixtyfromgwtcfive}{\ensuremath{16.2\%}\xspace}
\newcommand{\HzeroImprovementCombinedsixtyfromgwtcfivegladep}{\ensuremath{11.7\%}\xspace}
\newcommand{\HzeroImprovementCombinedsixtyfromgwtcfivedes}{\ensuremath{8.5\%}\xspace}
\newcommand{\HzeroImprovementCombinedsixtyfromgwtcfivedelve}{\ensuremath{3.0\%}\xspace}
\newcommand{\ImprovementXizerowidesixtysix}{\ensuremath{14.4\%}\xspace}
\newcommand{\ImprovementcMwidesixtysix}{\ensuremath{6.5\%}\xspace}
\newcommand{\LSSComparecMwidesixtysix}{\ensuremath{82.5\%}\xspace}

\newcommand{\MGxiSpectralFullPopThreePeaksgwtcsixsixty}{\ensuremath{1.2_{-0.3}^{+0.5}}\xspace}
\newcommand{\MGxiSpectralFullPopThreePeaksgwtcsixninety}{\ensuremath{_{-0.5}^{+1.3}}\xspace}

\newcommand{\MGxiSpectralFullPopgwtcsixsixty}{\ensuremath{1.1_{-0.3}^{+0.4}}\xspace}
\newcommand{\MGxiSpectralFullPopgwtcsixninety}{\ensuremath{_{-0.7}^{+0.9}}\xspace}
\newcommand{\MGnSpectralFullPopgwtcsixsixty}{\ensuremath{3.2_{-2.4}^{+4.1}}\xspace}

\newcommand{\MGxiSpectralBsplinegwtcsixsixty}{\ensuremath{1.3_{-0.4}^{+0.7}}\xspace}
\newcommand{\MGxiSpectralBsplinegwtcsixninety}{\ensuremath{_{-0.8}^{+1.9}}\xspace}

\newcommand{\MGcMSpectralFullPopThreePeaksgwtcsixsixty}{\ensuremath{1.5_{-1.4}^{+1.6}}\xspace}
\newcommand{\MGcMSpectralFullPopThreePeaksgwtcsixninety}{\ensuremath{_{-2.3}^{+2.9}}\xspace}
\newcommand{\MGcMSpectralFullPopgwtcsixsixty}{\ensuremath{0.7_{-1.3}^{+1.4}}\xspace}
\newcommand{\MGcMSpectralFullPopgwtcsixninety}{\ensuremath{_{-2.0}^{+2.4}}\xspace}
\newcommand{\MGcMSpectralBsplinegwtcsixsixty}{\ensuremath{1.8_{-1.6}^{+1.8}}\xspace}
\newcommand{\MGcMSpectralBsplinegwtcsixninety}{\ensuremath{_{-2.5}^{+3.2}}\xspace}

\newcommand{\MGxiDgwPrecisionSixtySixAtPointZeroOne}{\ensuremath{1.1\%}}
\newcommand{\MGxiDgwPrecisionSixtySixAtPointOne}{\ensuremath{8.6\%}}
\newcommand{\MGxiDgwPrecisionSixtySixAtOne}{\ensuremath{26.0\%}}
\newcommand{\MGcmDgwPrecisionSixtySixAtPointZeroOne}{\ensuremath{0.7\%}}
\newcommand{\MGcmDgwPrecisionSixtySixAtPointOne}{\ensuremath{6.1\%}}
\newcommand{\MGcmDgwPrecisionSixtySixAtOne}{\ensuremath{30.8\%}}

\newcommand{\MGxiContractionRatioSixtySix}{\ensuremath{5.4}}
\newcommand{\MGcmContractionRatioSixtySix}{\ensuremath{4.2}}
\newcommand{\MGxiContractionRatioSixtySixAtOne}{\ensuremath{5.3}}

\newcommand{\MGxiContractionRatioSixtySixAtPointOne}{\ensuremath{6.8}}

\newcommand{\MGxiContractionRatioSixtySixAtPointZeroOne}{\ensuremath{8.7}}

\newcommand{\MGxiMappingSixtySixReweighted}{\ensuremath{1.2_{-0.4}^{+0.6}}}
\newcommand{\MGxiMappingSixtySixImprovementXiwrtXiMapping}{\ensuremath{46.2}}

\newcommand{\MGxiHzeroCorrelation}{\ensuremath{0.593}}
\newcommand{\MGcmHzeroCorrelation}{\ensuremath{0.673}}

\begin{document}

\title{GWTC-6: Constraints on the Cosmic Expansion Rate and Modified Gravitational-Wave Propagation}

\ifprintauthors
\input{source__LSC-Virgo-KAGRA-Authors-Aug-2024-aas}
\fi
\collaboration{0}{The LIGO Scientific Collaboration, the Virgo Collaboration, and the KAGRA Collaboration}

\correspondingauthor{LSC P\&P Committee, via LVK Publications as proxy}
\email{lvc.publications@ligo.org}

\begin{abstract}
We present updated cosmological constraints from \NbrCBCtotgwtcsix{} gravitational wave \textit{standard sirens} (compact binary coalescences, CBCs) reported in the sixth Gravitational-Wave Transient Catalog (\gwtcsix).
We infer cosmological parameters, including the Hubble constant $H_0$, with the luminosity distance--redshift relation, using features in the GW source mass spectrum and statistical host galaxy association.
Combining \textit{bright} and \textit{dark siren} information with a strongly-modeled multi-population mass model and using the luminosity-weighted \des galaxy catalog to construct the redshift prior, we measure $H_0 = \HzeroHeadlinesixtygwtcsix \,\Hunit$ (median and 68.3\% equal-tailed credible interval) in a flat-$\Lambda$CDM cosmology, a reduction in uncertainty of $\HzeroImprovementCombinedsixtyfromgwtcfivedes$ with respect to our previous \gwtcfive analysis.
We extend previously used \textit{strongly}-parametric models of the CBC mass spectrum to more flexible, \textit{weakly}-modeled parametrizations, and find that this leads to weaker, but consistent, constraints on the Hubble constant.
Adding a spin model that allows for a transition in mass of the spin magnitude distribution significantly improves the spectral siren constraint on the Hubble constant. 
We also investigate the interplay between the effective inspiral spin, the redshift, and the mass ratio of CBCs, and find that these correlations have only a mild effect on the cosmological inference at current sensitivity. 
Finally, we find no evidence for deviations from general relativity in the propagation of gravitational waves.

\end{abstract}

\keywords{Gravitational wave astronomy (675) -- Gravitational wave sources (677) -- Hubble constant (758) -- Observational cosmology (1146)}  

\section{Introduction}
\label{sec:introduction}
The completion of the \ac{O4c} of LIGO-Virgo-KAGRA (LVK) marks the conclusion of O4 and enables the first \emph{standard-siren} analysis of the complete dataset \citep{GWTC:Introduction, GWTC:Results}. Building on the companion analyses of the \ac{O4a} and the \ac{O4b}, we incorporate the newly analyzed \ac{O4c} observations and present the most up-to-date LVK gravitational-wave (\acsu{GW}) cosmology results, using the sixth Gravitational-Wave Transient Catalog (\gwtcsix) \citep{GWTC:Results}.
We infer the Hubble constant ($H_0$) using the full population of \acp{CBC} candidates reported in \gwtcsix, without restriction to binary black hole (BBH) candidates only. We select candidates based on a \ac{FAR} of less than \FARcutgwtcsix{} per year to reduce contamination from noise events. This allows us to combine GW170817~\citep{LIGOScientific:2017vwq}, the binary neutron star (BNS) merger with an \ac{EM} counterpart, with an additional \NbrCBCgwtcsix{} \ac{GW} detections from O4c used as dark or spectral sirens to obtain our final estimates of $H_0$ with a total of \NbrCBCtotgwtcsix{} candidates. 

GW170817 is an example of a \emph{bright siren}. For bright sirens, the redshift of the host galaxy can be determined via astronomical photometry or spectroscopy \citep{Holz:2005df, Dalal:2006qt, Nissanke:2009kt, Nissanke:2013fka, Mukherjee:2019qmm, LIGOScientific:2017adf, Chen:2017rfc,Feeney:2018mkj}.
In the absence of an \ac{EM} counterpart, redshift information is obtained by jointly exploiting features in the mass spectrum \citep[\emph{spectral sirens} or \emph{population} method;][]{Chernoff:1993th,Markovic:1993cr,Taylor:2011fs,Farr:2019twy,You:2020wju,Mastrogiovanni:2021wsd,Ezquiaga:2020tns,Ezquiaga:2022zkx} and, where applicable, from galaxy catalogs \citep[\emph{dark sirens} or \emph{galaxy catalog} method;][]{Schutz:1986gp,MacLeod:2007jd,DelPozzo:2011vcw,Nishizawa:2016ood,LIGOScientific:2018gmd,DES:2019ccw,Gray:2019ksv,DES:2020nay,LIGOScientific:2019zcs,Finke:2021aom,LIGOScientific:2021aug,Gair:2022zsa, Borghi:2023opd, Bom:2024afj,MacBride:2026ufy,McMahon:2026nhi}. 

We also constrain departures from \ac{GR} that modify the propagation of \acp{GW} over cosmological distances~\citep{Belgacem:2018lbp,Ezquiaga:2021ayr,Mancarella:2021ecn,Leyde:2022orh,Mastrogiovanni:2023emh,Chen:2023wpj,LIGOScientific:2025jau}.
Alternative methods to \ac{GW} cosmology have also been introduced, but are not considered here. These include \emph{cross-correlation} of the spatial distribution of \acp{GW} with large scale structures~\citep[LSS;][]{Oguri:2016dgk}, the use of \emph{tidal distortions} of neutron stars~\citep[NS;][]{Messenger:2011gi}, and synergies with \emph{intensity mapping} of neutral hydrogen~\citep{Dupletsa:2026uqs,NanadoumgarLacroze:2026} or with galaxy clusters~\citep{Beirnaert:2025}.

Our statistical Bayesian framework follows the \emph{spectral-} and \emph{dark-siren} methodology~\citep{Panther:2026tii} developed in previous LVK cosmology papers~\citep{LIGOScientific:2025jau,LIGOScientific:2026uyd}. Here, we focus on the expanded \gwtcsix{} dataset, the corresponding methodological updates, and their impact regarding cosmological constraints~\citep{GWTC:Results}.

Below, we summarize our main findings:  
\begin{itemize}
    \item {\bf Assuming our baseline model, we measure the Hubble constant at $H_0 = \HzeroHeadlinesixtygwtcsix\,\Hunit$ by combining the bright siren GW170817 and 302 dark sirens.} This value is still compatible with the early and late Universe ones obtained with the cosmic microwave background~\citep[CMB;][]{Planck:2018vyg} and supernovae type Ia~\citep[SNe-Ia;][]{Riess:2021jrx} respectively (Section~\ref{subsec:lcdm results}). 
    
    \item {\bf With \gwtcsix, we observe a clear improvement in the $H_0$ measurement obtained with the dark sirens compared to that obtained with the spectral sirens.} The inclusion of the extra 61 \ac{GW} candidates from O4c combined with the deep galaxy catalog \des shows a \HzeroImprovementDESEmptyfiducialSpectral \,reduction in the width of the 68.3\% \ac{CI} compared to spectral sirens; while in the previous LVK cosmology paper both methods were giving similar constraints. The dark sirens now provide a substantially tighter constraint than the single bright siren (Section.~\ref{subsec:lcdm results}). 
    
    \item {\bf Today's matter density parameter $\Omega_{\rm m,0}$ and the dark energy equation of state (EoS) parameter $w$ are still poorly measured.} The uniform prior of both parameters is recovered when inferred jointly with the rest of the hyperparameters; mainly because most current \ac{GW} candidates are still at relatively low redshift ($z\lesssim2$), with wide sky-localizations (Section~\ref{subsec:lcdm results}).
    
    \item {\bf Replacing strongly-modeled mass distributions with a weakly-modeled one, we find consistent values for the Hubble constant, though the posterior is less constrained}. After marginalizing over $H_0$, a weakly-modeled mass-spectrum reconstruction recovers the usual features in the primary and secondary mass distributions which correlate with $H_0$. We also report some support for an additional feature at higher masses, around $\sim60\,M_{\odot}$ which correlates less with cosmology (Section~\ref{subsec:discussion_weak_models}). For details on the astrophysical population, see \cite{GWTC:AstroDist}.
    
    \item {\bf A population model in which the spin magnitude evolves with mass is the most favored by the data and yields a tighter constraint on the Hubble constant.} With spectral sirens alone, for example, we obtain $H_0 = \HzeroLambdaCDMSpectralFullPopTransitionGaussgwtcsixsixty \, \Hunit$, a $\HzeroImprovementSpinTransAndDefaultFullpopSpectral$ reduction in uncertainty compared to the default spin model $H_0 = \HzeroLambdaCDMSpectralFullPopDefaultGaussgwtcsixsixty \, \Hunit$. In contrast, the weak support of correlations found between the effective inspiral spin $\chi_{\rm eff}$ and redshift has only a mild effect on the cosmological inference, and the same holds for correlations with the mass ratio (Section~\ref{subsec:discussion_spins}).
    
    \item {\bf We continue to find no evidence for a departure from general relativity related to \ac{GW} friction.} Testing both the phenomenological $\Xi_{0}\text{--}n$ and the running effective Planck mass $\alpha_M$ parametrizations of the GW-to-electromagnetic luminosity distance ratio, we find that this does not deviate from the prediction of general relativity (Section~\ref{subsec:mg results}).
\end{itemize}

The remainder of this paper is organized as follows. Section~\ref{sec:method} gives an overview of the inference framework and our population models, Section~\ref{sec:data} describes the \ac{GW} and galaxy-catalogs datasets, and Section~\ref{sec:results} presents the latest cosmological results. Section~\ref{sec:discussion} is dedicated to a more detailed discussion about systematic uncertainties, and we conclude in Section~\ref{sec:conclusion}.
Throughout this paper, unless otherwise stated, we assume a flat-$\Lambda$CDM cosmological model and the best-fit Planck-2015 value of $\Omega_{\rm m,0}=0.3065$ for the fractional matter density in the current epoch~\citep{Planck:2015fie}.

\section{Methods}
\label{sec:method}
\subsection{Standard Siren Statistical Framework}

\noindent Standard siren inference, which jointly infers cosmology and population-level properties of \ac{GW} sources, relies on a hierarchical Bayesian framework~\citep{Loredo:2004nn,Mandel:2018mve,Thrane:2018qnx,Vitale:2020aaz}. This framework requires three key ingredients: posterior samples for each source in the catalog, a method to account for the finite sensitivity of the detector network, and a model for the distribution of population and cosmological parameters. Assuming that GW detections follow an inhomogeneous Poisson process, the hierarchical likelihood (i.e., the likelihood of the data from all sources given these parameters) is
\begin{equation}
p\left( \{\PEdata_i\} | \PEhyparameter \right) \propto \xi(\PEhyparameter)^{-N_{\mathrm{obs}}} \, \prod_{i=1}^{N_{\mathrm{obs}}} \int \mathrm{d}\PEparameter \, \frac{p\big( {\PEparameter} | \PEdata_i,\PEhyparameter \big)}{\pi_{\rm PE}(\PEparameter)} 
 p_{\mathrm{pop}}(\PEparameter| \PEhyparameter) \, .
\label{eq:likelihood}
\end{equation}
Starting within the integrand, for any observed source $i$ in the catalog, $\PEparameter$ denotes the source frame parameters of the GW source, such as its masses, spin, redshift, or sky localization. For each GW source, these individual parameters are given in the form of samples from the posterior probability $p\big( {\PEparameter} | \PEdata_i,\PEhyparameter \big)$ for the parameters ${\PEparameter}$ given the observed data $\PEdata_i$. These are assumed to be obtained with a parameter estimation (PE) prior that we denote $\pi_{\rm PE}(\PEparameter)$, and, once converted from the detector to the source frame, depend on cosmology.
The likelihood remains unchanged from the two previous LVK cosmology papers~\citep{LIGOScientific:2025jau,LIGOScientific:2026uyd}.

The population distribution, denoted by $p_{\mathrm{pop}}(\PEparameter | \PEhyparameter)$, is constructed using an ensemble of models summarized in Table~\ref{tab:summary_of_models} and detailed in Section~\ref{subsec:population_models}. A novelty of this work is the inclusion of a weakly-modeled mass distribution, alongside the traditional strongly-modeled ones.
The parameters governing these models are often referred to as \textit{hyperparameters}, echoing the hierarchical likelihood, and are denoted here by $\PEhyparameter$, which include both population and cosmological parameters. The hierarchical Bayesian framework infers them jointly using a nested sampling technique.
The term preceding the integral in Equation~\eqref{eq:likelihood} accounts for the selection effects. It depends on the expected fraction of mergers that the detector network would observe, $\xi(\PEhyparameter)$, which is estimated via an injection campaign~\citep{Essick:2025zed, LIGOScientific:2025jau}; and on the number of GW detections in the catalog, $N_{\mathrm{obs}}$. The larger the number of simulated signals recovered, the more accurate is the estimation of the instrument's selection effects~\citep{Tiwari:2017ndi,Farr:2019rap,Essick:2022ojx,Talbot:2023pex, Heinzel:2025ogf}. 
Finally, following the previous LVK cosmology papers, we also marginalize over the total number of mergers in the observing time, using a scale-invariant prior~\citep{Mandel:2018mve,LIGOScientific:2025jau,LIGOScientific:2026uyd}.

When spectral sirens are combined with a galaxy catalog, i.e., in the dark siren approach, the framework incorporates an additional term referred to as the line-of-sight (LOS) redshift prior. The LOS redshift prior describes the probability of having galaxies at a given sky localization $\Omega$ (in right ascension and declination), combining two contributions: galaxies contained in the catalog with a redshift estimate, and a model for unobserved out-of-catalog galaxies. A detailed discussion on its derivation is provided in Appendix~\ref{app:gal_cat_method}.

In this paper, we sample the hyperparameter posterior using two independent pipelines, {\icarogw} and {\gwcosmo}~\citep{Mastrogiovanni:2023emh,Mastrogiovanni:2023zbw,Gray:2023wgj,Papadopoulos:2026puy}.

\begin{deluxetable*}{lll}
\tablecaption{Mass, spin, rate, and cosmological models, as well as galaxy catalogs, used in this work. Weakly-modeled distributions are marked with a dagger ($\dagger$).\label{tab:summary_of_models}}
\tablehead{
    \colhead{\textbf{Name}} & \colhead{\textbf{Description}} & \colhead{\textbf{References}}
}
\startdata
\multicolumn{3}{c}{\textsc{\textbf{Mass}}} \\
\hline
\fullpop & \parbox[t]{0.6\textwidth}{A multi-population model for all compact binary types (BNS, NSBH, and BBH). Uses a broken power law connected with a dip, and two Gaussian peaks. The primary and secondary masses are linked using a mass-dependent pairing function.} & \parbox[t]{0.25\textwidth}{\centering \cite{Farah:2021qom},\cite{Fishbach:2020ryj}, \cite{Mali:2024wpq}} \\ \noalign{\vskip 4pt}
\hline
\fullpopthreepeak & \parbox[t]{0.6\textwidth}{Extension of the \fullpop, with an extra Gaussian peak at higher masses.} & \parbox[t]{0.25\textwidth}{\centering \cite{Pierra:2026hbh}} \\ \noalign{\vskip 4pt}
\hline
$\bspline^{\dagger}$ & \parbox[t]{0.6\textwidth}{A multi-population model. The primary and secondary masses are constructed using B-splines, and jointly connected using a pairing function.}  & \parbox[t]{0.25\textwidth}{\centering App.~\ref{app:bspline}, \cite{Tagliazucchi:2026gxn}, \cite{Gennari:2026dfy}} \\ \noalign{\vskip 4pt}
\hline\hline
\multicolumn{3}{c}{\textsc{\textbf{Spin}}} \\
\hline
Default Gaussian & \parbox[t]{0.6\textwidth}{A normal distribution truncated at between $[0,1]$ for the spin magnitude of BBHs, or $[0,0.4]$ for neutron stars, and a mixture of an isotropic component and a normal component truncated at $\pm 1$ for the cosine tilt angles.} &  \parbox[t]{0.25\textwidth}{\centering \cite{LIGOScientific:2025pvj}, \cite{LIGOScientific:2026ctl}} \\ \noalign{\vskip 4pt}
\hline
Transition Gaussian & \parbox[t]{0.6\textwidth}{Models for the spin magnitude as a truncated Gaussian transitioning to another one, via a mass-dependent window function.}  & \parbox[t]{0.25\textwidth}{\centering \cite{Pierra:2024fbl}, \cite{Berti:2025usa}}\\ \noalign{\vskip 4pt} 
\hline
Linear $\chi_{\rm eff}$ & \parbox[t]{0.6\textwidth}{Models for $\chi_{\rm eff}$ as a truncated normal distribution whose location and standard
deviation depends linearly on the mass ratio, or the redshift.}& \parbox[t]{0.25\textwidth}{\centering App.~\ref{app:linear_chieff}, \cite{Callister:2021fpo}, \cite{Biscoveanu:2022qac}, \cite{LIGOScientific:2026ctl}} \\ \noalign{\vskip 4pt}
\hline\hline
\multicolumn{3}{c}{\textsc{\textbf{Rate}}} \\
\hline
Madau\textendash Dickinson & \parbox[t]{0.6\textwidth}{A model for the merger rate evolution as function of redshift of all CBCs, based on the star formation rate of Madau \& Dickinson.}& \parbox[t]{0.25\textwidth}{\centering \cite{Madau:2014bja}, \cite{LIGOScientific:2026uyd}} \\ \noalign{\vskip 4pt}
\hline \hline
\multicolumn{3}{c}{\textsc{\textbf{Cosmology}}} \\ 
\hline
flat-$\Lambda$CDM & \parbox[t]{0.6\textwidth}{Standard cosmological model, assuming zero curvature.} & \parbox[t]{0.25\textwidth}{\centering \cite{Planck:2015fie,Perivolaropoulos:2021jda}}\\ \noalign{\vskip 4pt}
\hline
$\Xi_0\text{\textendash}n$ & \parbox[t]{0.6\textwidth}{Modified gravity with GW-friction for the luminosity distance ratio, covers a large range of luminal theories.} & \parbox[t]{0.25\textwidth}{\centering App.~\ref{app:xi0}, \cite{Belgacem:2018lbp}, \cite{Belgacem:2019tbw},\cite{LIGOScientific:2026uyd}} \\ \noalign{\vskip 4pt}
\hline 
$\alpha_M$& \parbox[t]{0.6\textwidth}{Modified gravity with GW-friction for the luminosity distance ratio. Inspired by Horndeski gravity for scalar-tensor gravity.} & \parbox[t]{0.25\textwidth}{\centering App.~\ref{app:cM}, \cite{Horndeski:1974wa}, \cite{Kobayashi:2011nu}, \cite{LIGOScientific:2026uyd}} \\ \noalign{\vskip 4pt}
\hline\hline
\multicolumn{3}{c}{\textsc{\textbf{Galaxy catalog}}} \\
\hline
\gladep & \parbox[t]{0.6\textwidth}{All sky catalog constructed from the combination of six surveys. Mainly with photometric redshift.} & \parbox[t]{0.25\textwidth}{\centering \cite{Dalya:2018cnd}, \cite{Dalya:2021ewn}, \cite{LIGOScientific:2026uyd}}\\ \noalign{\vskip 4pt}
\hline
\des & \parbox[t]{0.6\textwidth}{The Dark Energy Survey Year 6 Gold catalog is a deep cosmology-focused photometric survey.} & \parbox[t]{0.25\textwidth}{\centering App.~\ref{app:des}, \cite{DES:2025key}, \cite{McMahon:2026nhi}}\\ \noalign{\vskip 4pt}
\hline
\delve & \parbox[t]{0.6\textwidth}{The DECam Local Volume Exploration Survey galaxy catalog, a composition of all science-grade Dark Energy Camera data acquired from 2012-2025, including \des.} & \parbox[t]{0.25\textwidth}{\centering App.~\ref{app:delve}, \cite{AstroDataLab:2021smn}, \cite{DELVE:2022wbh}, \cite{DELVE:2025ihq}, \cite{MacBride:2026ufy}}\\ \noalign{\vskip 4pt}
\enddata
\end{deluxetable*}

\subsection{Population overview}
\label{subsec:population_models}

This section introduces the compact binary population distributions (mass, spin, and merger rate) used in the standard siren inference. The overview of all models is provided in Table~\ref{tab:summary_of_models}.

Compared to the GWTC-5.0 cosmology paper \citep{LIGOScientific:2026uyd}, we move away from standard siren inference based on BBH systems only; instead we focus exclusively on parametrizations which describe the full mass spectrum of CBCs. 
This choice avoids the risk of introducing biases related to the source classification, while allowing us to exploit information from the entire catalog. 
We employ two distinct kinds of population models, namely \textit{strongly-modeled} and \textit{weakly-modeled}. In our Bayesian framework, they enter the $p_{\mathrm{pop}}(\cdot)$ term in Equation~\eqref{eq:likelihood}. \textit{Strongly-modeled} populations are less flexible, often less agnostic, and usually yield stronger constraints on the inferred parameters \citep{LIGOScientific:2025pvj,LIGOScientific:2026ctl}, but can also be prone to systematic errors linked to mismodeling, affecting both population and cosmological parameters, which can be hard to resolve \citep{Pierra:2023deu}. \textit{Weakly-modeled} populations, on the other hand, do not rely on astrophysical assumptions for their construction, but rather are based on flexible, generic classes of functions such as splines, Gaussian processes, or Gaussian mixtures \citep{Ray:2023upk,Heinzel:2024jlc,Farah:2024xub,Leyde:2026bat,DeRenzis:2026hcp}. Due to their high flexibility, they are expected to be more agnostic, but often yield weaker constraints and can exhibit a more subtle dependence on specific prior choices \citep{Tagliazucchi:2026gxn,Pierra:2025hoc,DeRenzis:2026hcp}.
For \ac{GW} cosmology, having access to both families of models allows us to test how robust our constraints are to assumptions about the source population.

\subsubsection{Masses}
\label{subsubsec:mass_distribution} 

For strongly-modeled mass distributions, we employ the \fullpop and \fullpopthreepeak models, both of which were also used in the GWTC-5.0 cosmology analysis~\citep{LIGOScientific:2026uyd}. Both of them are phenomenological models defined in terms of simple functional forms that contain features motivated by astrophysical expectations or previous \ac{GW} observations. 
Detailed descriptions for these models are given in \cite{Farah:2021qom, Pierra:2026hbh, LIGOScientific:2025jau, LIGOScientific:2026uyd}, and their priors can be found in Appendix~\ref{app:overview_models}.

In addition to the GWTC-5.0 models, we introduce our first weakly-modeled mass model, the \bspline.
Unlike the \textsc{B-Spline} model of \citet{LIGOScientific:2025pvj}, which does not assume an underlying shape, the mass function is built using a power law truncated between a minimum and maximum mass, smoothed at the lower edge. 
On top of this baseline power law, we superimpose a flexible B-Spline component, whose free coefficients allow the mass distribution to deviate from a pure power law wherever the data prefer it, without assuming the location or shape of such features in advance.
The primary and secondary mass distributions are identically modeled with these B-splines, and later combined using a pairing function on the mass ratio, following the same prescription as our strongly-modeled mass functions.
The flexibility of the model is controlled by the number and placement of spline knots, which set where deviations from the power law are allowed to occur. Following earlier results~\citep{Tagliazucchi:2026gxn,Gennari:2026dfy}, we consider logarithmically-spaced knot configurations, which spread the model's resolution evenly across multiple orders of magnitude while guaranteeing a good coverage of low masses. In our fiducial configuration, the end points of the knot grid are attached to the minimum and maximum mass parameters, so that the knot positions are not sampled individually but move with these two parameters during the inference.
More details about the model are given in Appendix~\ref{app:bspline}.

In this work, we assume that all mass distributions are independent of redshift, since observational evidence for redshift evolution of the BBH mass spectrum remains inconclusive~\citep{Heinzel:2024hva,Afroz:2025xpp,Lalleman:2025xcs,Gennari:2025nho,Agapito:2026kak,GWTC:AstroDist}.

\subsubsection{Spins}
\label{subsubsec:spin_distribution} 
 
Recent studies have reported evidence that the spin of merging binaries correlates with other population properties, as well as with source properties such as the mass ratio and the cosmological redshift~\citep{Callister:2021fpo,Franciolini:2022iaa,Mould:2022ccw,Biscoveanu:2022qac,Godfrey:2023oxb,Pierra:2024fbl,Heinzel:2023hlb,Heinzel:2024hva,Li:2024rmi,Antonini:2024het,Berti:2025usa,Tong:2025xir,LIGOScientific:2026uyd,GWTC:AstroDist}. Such correlations might impact the estimation of cosmological parameters~\citep{Tong:2025xvd,LIGOScientific:2026uyd}. In our framework, spins are jointly inferred with the mass and merger rate and enter the likelihood as an extra $p_{\rm pop}(\cdot)$ term.
Inference without an explicit spin model (here referred to as Default Uniform) is equivalent to assuming the spin distribution used as the prior in the PE, i.e., uniform spin magnitudes and isotropic tilt angles, only if the same distribution is also assumed when estimating the detection sensitivity. Since the latest sensitivity injections were not drawn from this distribution, we reweight them to match the PE prior. However, observations support spin distributions that deviate from this fiducial choice~\citep{GWTC:AstroDist}, and including spin models makes the modeling of the \ac{GW} sources more general. In this work, we therefore test different spin models.
Specifically, we differentiate two kinds of spin parametrizations: the ones using spin magnitudes $\chi$ and tilt-angle cosines $\cos\theta$, and the ones using the effective inspiral spin $\chi_{\rm eff}$ and the effective precession spin $\chi_{\rm p}$.

\textit{Our simplest spin model}, the \textsc{Default Gaussian}~\citep{LIGOScientific:2026ctl}, describes the spins by their magnitudes and tilt angles. This model will mainly be used as a base result for comparison with more complex prescriptions and previous works. The \textsc{Default Gaussian} does not allow for correlations with other population parameters.

\textit{Our second model}, \textsc{Transition Gaussian}~\citep{Pierra:2024fbl}, is also formulated in terms of spin magnitudes and tilt angles. It allows for a possible mass-transition of the spin magnitude distributions between two truncated Gaussians, via a window function. The steepness and transitioning value are inferred alongside other parameters, while the tilt angles are defined as in the \textsc{Default Gaussian} model. Such a spin model is of interest given recent evidence for correlations between the spin magnitudes and masses of BBHs \citep{Pierra:2024fbl,Li:2025rhu,LIGOScientific:2025pvj,GWTC:AstroDist}.

\textit{Our last model} explores correlations of the effective inspiral spin. We use the \textsc{Linear} $\chi_{\rm eff}$ spin model~\citep{LIGOScientific:2025pvj,GWTC:AstroDist}, which allows for correlations between $\chi_{\rm eff}$ and either the mass ratio between primary and secondary components $q=m_2/m_1$ or the redshift $z$. This model treats the effective spin distribution as a Gaussian truncated to the physical range and both its mean and (log-)width are allowed to vary linearly with either $q$ or $z$.

\subsubsection{Merger rate}
\label{subsubsec:merger_rate_distribution}

As in GWTC-4.0 and GWTC-5.0, we model the merger rate as a function of redshift with the Madau\textendash Dickinson parametrization~\citep{Madau:2014bja,LIGOScientific:2025jau,LIGOScientific:2026uyd}. This model is flexible enough to reduce to a simple power law for low redshifts and potentially infer a local maximum at higher redshift. A parameter of interest (due to correlations with cosmological parameters), denoted $\gamma$, controls the slope of that power law at low redshift. 

\subsection{Cosmological models}
\label{subsec:cosmological_models}
Like population models, which can be interchanged to explore new correlations or assess the robustness of the inference, it is possible to use different cosmological models.
Assuming a homogeneous and isotropic Universe, the luminosity distance of any source depends on the Hubble parameter $H(z)=H_0\,E(z)$, where $H_0$ is the Hubble constant and $E(z)$ the dimensionless expansion rate.
\paragraph{Base cosmology} We adopt a flat-$\Lambda$CDM cosmological model. Under this assumption, the Universe is composed of a combination of a matter density component $\Omega_{\rm m,0}$ (cold dark matter plus baryonic matter) and a dark energy one $\Omega_{\Lambda}=1-\Omega_{\rm m,0}$. The radiation component is assumed negligible at redshifts comparable to those of detected \ac{GW} signals ($z\lesssim 2$). Hence, the expansion rate of the Universe depends on the matter density parameter, as well as on $H_0$.
Possible extensions include an evolving dark energy equation of state (e.g., via $w_0$, $w_a$) instead of a cosmological constant, as described in \cite{LIGOScientific:2025jau, LIGOScientific:2026uyd}.
Previous data did not have the constraining power to properly test such models, therefore we choose a flat-$\Lambda$CDM with no dark energy evolution as our fiducial cosmology, and implement a flat-$w$CDM model as an additional check.

\paragraph{Modified gravity} We also analyze our data in the context of modified gravity (MG), focusing on \emph{GW friction}~\citep{Saltas:2014dha,Pettorino:2014bka,Nishizawa:2017nef,Amendola:2017ovw,Lagos:2019kds}, often described in terms of \emph{modified GW propagation}~\citep{Belgacem:2017ihm,Belgacem:2018lbp,LISACosmologyWorkingGroup:2019mwx}, which allows the \ac{GW} luminosity distance $\DLGW$ to differ from the \ac{EM} luminosity distance $\DLEM$.
Following our previous LVK cosmology analyses~\citep{LIGOScientific:2025jau,LIGOScientific:2026uyd}, we constrain two parametrizations of the \ac{GW}\textendash \ac{EM} luminosity-distance ratio, $\DLGW / \DLEM$: the phenomenological $\Xi_0$\textendash $n$ form~\citep{Belgacem:2018lbp,LISACosmologyWorkingGroup:2019mwx}, and the $\alpha_M$ form inspired by Horndeski gravity~\citep{Bellini:2014fua,Gleyzes:2014rba,Lagos:2019kds}. For both, we assume luminal \ac{GW} propagation speed, $c_T$, as motivated by GW170817~\citep{LIGOScientific:2017zic}, no modifications to \ac{GW} generation or to the waveform \textit{at source}, and a flat-$\Lambda$CDM expansion history. The \ac{GR} limits are $\Xi_0 = 1$ and $c_M=0$, respectively, where $c_M$ sets the amplitude of $\alpha_M$. Further details, including the equations, assumptions, relation to \ac{LSS} constraints, and interpretation in terms of an effective gravitational coupling, are given in Appendix~\ref{app:MG}.

\subsection{Baseline configuration}
\label{subsec:fiducial}
Unless stated otherwise, our baseline standard siren inference assumes the \fullpop mass model, the Madau\textendash Dickinson merger rate, and a flat-$\Lambda$CDM cosmology. We adopt the \fullpop as our baseline mass model because it is the simplest of our multi-population mass distributions that gives a good description of the data, and allows a direct comparison with the GWTC-4.0 and GWTC-5.0 cosmology analyses~\citep{LIGOScientific:2025jau,LIGOScientific:2026uyd}. We use the other two mass models to assess the impact of additional mass features and of the functional form of the assumed mass distribution on the cosmological inference (Sections~\ref{subsec:lcdm results} and~\ref{subsec:discussion_weak_models}). The baseline configuration also assumes uniform spin magnitudes and isotropic tilt angles. The LOS redshift priors are built from the \des galaxy catalog, with each galaxy weighted by its luminosity ($\epsilon=1$; see Section~\ref{subsec:galaxy catalogs}). 

\section{Datasets}
\label{sec:data}
This section presents the set of selected \ac{GW} candidates used as standard sirens, the injection campaign for the estimation of selection effects and the three galaxy catalogs.

\subsection{GW data}\label{subsec:gw_events}
We analyze \ac{CBC} candidates from the \gwtcsix \citep{GWTC:Results}, which combines previously detected events \citep{LIGOScientific:2026sit,LIGOScientific:2026wfs} and the new candidates from the \ac{O4c} observing run. 
This catalog is built from the set of significant triggers identified via template-based matched-filtering from official LVK search pipelines: \textsc{GstLAL} \citep{Messick:2016aqy, Sachdev:2019vvd, Tsukada:2023edh, Sakon:2022ibh, Joshi:2025nty}, \textsc{MBTA} \citep{Allene:2025saz} and \textsc{PyCBC} \citep{Allen:2005fk, DalCanton:2014hxh, Usman:2015kfa, Nitz:2017svb}, as well as the weakly modeled excess-power
search performed by the cWB pipeline \citep{Klimenko:2005xv, Klimenko:2008fu, Klimenko:2015ypf, Mishra:2024zzs}. Details about the search algorithms for \gwtcsix are given in \cite{GWTC:Methods}.

For cosmology purposes, we apply a stricter significance threshold than the one reported in the \gwtcsix catalog in order to reduce the contamination from noise triggers (candidates with non-astrophysical origin). Following  previous LVK cosmology studies, we require a $\ac{FAR}<\FARcutgwtcsix\,\mathrm{yr}^{-1}$ for at least one of the search pipelines; whereas this time we do not differentiate candidates based on their nature (BH or NS) and rather use a single unified dataset of \acp{CBC}.
\textbf{This yields a total of \NbrCBCtotgwtcsix \ac{CBC} \ac{GW} candidates, with \NbrCBCgwtcsix of them found during the O4c observing run.}
Unlike in previous LVK cosmology analyses, we re-introduce the massive BBH candidate GW231123\_135430 to our dataset, as it is also used in other population-based studies~\citep{LIGOScientific:2025rsn, GWTC:AstroDist}. We comment the effect of this choice in Section~\ref{subsec:lcdm results}.
GW170817 is not included in our dark siren sample but is treated separately as a bright siren. \cite{Colombo:2026xkj} showed that, with current data, analyzing it separately and combining its bright siren $H_0$ measurement with the dark siren result a posteriori does not introduce a bias.

\begin{figure}[t!]
    \centering
    \includegraphics[width=\linewidth]{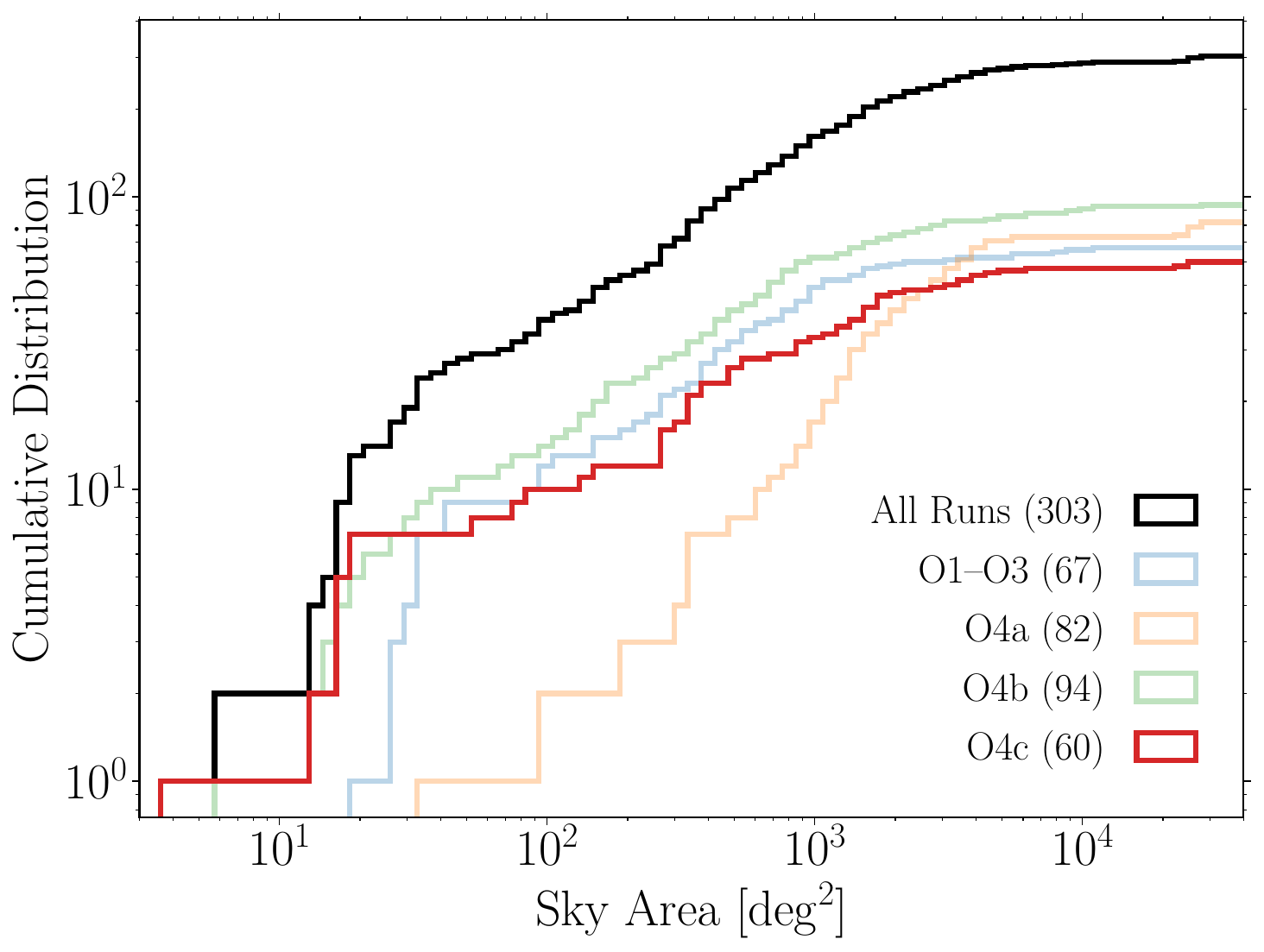}
    \caption{Cumulative distribution of the size of the $90\%$ \ac{CR} of the sky localization of \ac{CBC} candidates observed to date in black (\NbrCBCtotgwtcsix total events including GW170817) and candidates from \ac{O4c} in red (\NbrCBCgwtcsix events). Selections of candidates from other observing periods are shown for comparison.}
    \label{fig:sky_localization}
\end{figure}

Figure~\ref{fig:sky_localization} shows the cumulative distribution of the 90\% \ac{CR} of the sky localization of \ac{CBC} events observed in all LVK observing runs, up to and including \ac{O4c}. 
The sky localization of the GW events detected during \ac{O4c} has similar precision to \gwtcfive thanks to the participation of \ac{Virgo} resulting in better triangulation from three detectors~\citep{Fairhurst:2009tc,Fairhurst:2010is,Ouzriat:2025ben}.
A more exhaustive list of the \ac{GW} candidates' properties can be found in \citet{GWTC:Results}.

Different waveform models have been used to perform the PE for each \ac{GW} candidate across the observing runs~\citep{GWTC:Methods}. For our analysis, we use posterior samples produced with a single waveform approximant rather than a mixture of samples from different waveforms~\citep{GWTC:Methods,GWTC:Results}.
In particular, for candidates from the O1, O2 and O3 observing runs, we use the same posterior samples as in \cite{LIGOScientific:2025jau}.
For events from the \ac{O4a}, \ac{O4b} and \ac{O4c} observing runs, we use the posterior samples produced with the \IMRPhenomXPHMST model~\citep{Colleoni:2024knd}, except for GW230529\_181500, for which we use posterior samples produced using the \IMRPhenomXPHM waveform model and released in~\cite{LIGOScientific:2024elc}.
The impact of waveform systematics is discussed in this work solely for GW231123\_135430 as it re-enters our GW dataset. Waveform systematics can be significant below \ac{SNR}~$\sim$100, with some effects appearing even at SNR~$\sim$35~\citep{Dhani:2024jja}. However, for the vast majority of binaries the statistical uncertainty dominates over systematic waveform (and other) errors, and hence the impact on the population and cosmological inferences is expected to be small~\citep{Kapil:2024zdn,GWTC:Results}\footnote{For GW200115\_042309, GW230529\_181500 and GW250207\_115645, \icarogw uses the IMRPhenomNSBH:HighSpin, IMRPhenomNSBH and IMRPhenomXAS:Bilby waveform respectively; while \gwcosmo uses IMRPhenomXPHM:HighSpin for the first two and IMRPhenomXPHM-SpinTaylor:Bilby for the last one. We verified that at the cosmological and population inference level, the effect is negligible.}.

The fraction of sources expected to be detected, $\xi(\PEhyparameter)$, is estimated using the updated set of detected injections (simulated \ac{GW} signals) \citep{Essick:2023toz,Essick:2025zed,GWTC:Methods}. More details on how the injections are used to compute this expression can be found in \cite{LIGOScientific:2025jau}.

The joint cosmological and population parameters inference is performed with the normalizing-flow-enhanced nested-sampling package \texttt{nessai}~\citep{Williams:2021qyt,nessai} via the \texttt{bilby} package~\citep{Ashton:2018jfp}. 
All \gwcosmo runs set the number of live points to $n_{\rm live}=1000$, while \icarogw runs use $n_{\rm live}=500$.
If not stated otherwise, all the results we present are combined samples from the \icarogw and \gwcosmo pipelines. Posterior distributions are built from an equal-weighted mixture of samples.
We use \icarogw-only samples for the \bspline analyses, the runs with varying $\Omega_{\rm m,0}$ and $w$ parameters, for alternative spin parametrizations, and MG analyses. 
When quoting results throughout the text, we always report the median value plus its 68.3\% equal-tailed \ac{CI}. The corresponding 90\% \ac{CI} are given in parentheses in the Tables~\ref{tab:H0resultsSummary} and \ref{tab:H0MGresultsSummary}. To quantify the gain in precision of a result relative to a reference, we use the relative reduction in the width of the 68.3\% \ac{CI}; the reference is stated in each case.

When comparing different models, we use the Bayes factor (BF), which is the ratio of the Bayesian evidence $\mathcal{Z}$ of two models. We estimate the Bayesian evidence $\mathcal{Z}$ of each model with the nested sampler \texttt{nessai}~\citep{Williams:2021qyt}, together with its statistical uncertainty $\sigma_{\ln\mathcal{Z}} \simeq \sqrt{H/n_{\rm live}}$, where $H$ is the information gain from prior to posterior. We define the BF $\mathcal{B}$ of model $A$ with respect to a reference model $R$ as $\log_{10}\mathcal{B}_{A,R} = \log_{10}\mathcal{Z}_A - \log_{10}\mathcal{Z}_R$, and propagate the uncertainties in quadrature. When both pipelines are available, we use the mean of their $\log_{10}\mathcal{Z}$. The quoted uncertainties are 68.3\% \ac{CI}. 

\subsection{Galaxy Catalogs}
\label{subsec:galaxy catalogs}

\begin{figure*}
    \centering
    \includegraphics[width=\linewidth]{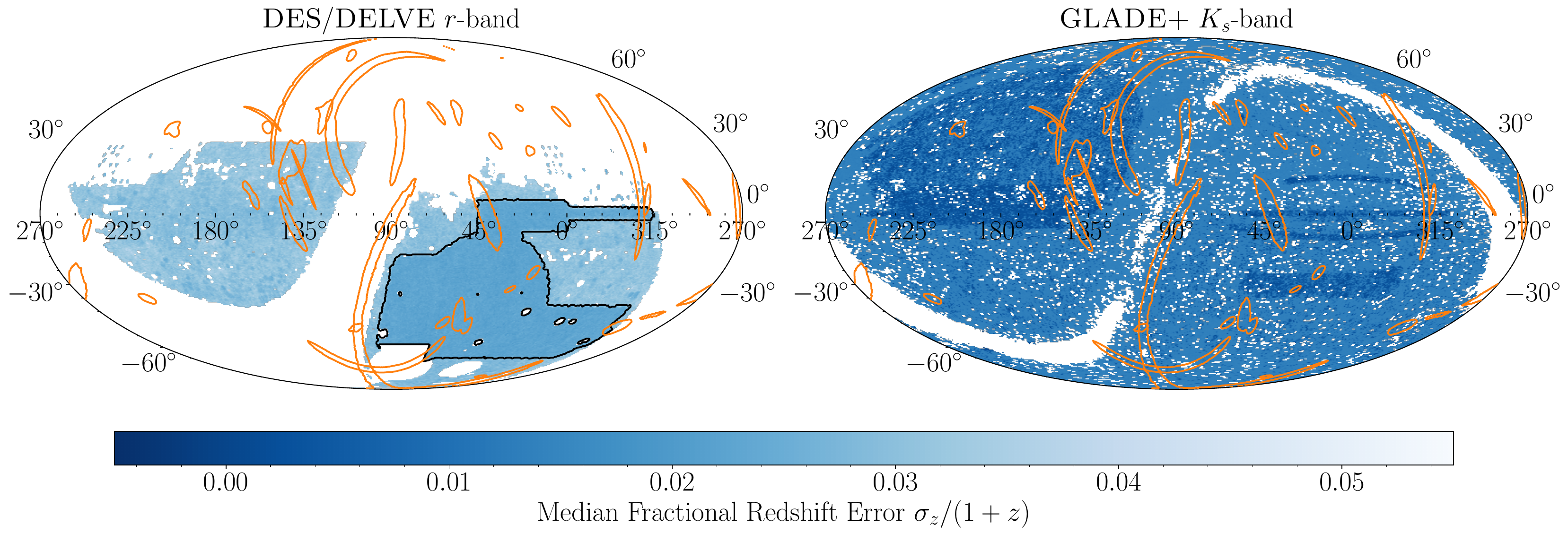}
    \caption{Left: survey footprints of the \delve (blue) and \des (black outline) galaxy catalogs, colored according to the median fractional redshift error in each pixel. Inside the \textsc{DES} footprint, the \textsc{DELVE} and \textsc{DES} catalogs are equivalent. Contours of the 90\% credible areas for the top 10\% of \ac{GW} events with the smallest localization volume are overlaid in orange. Right: survey footprints of the \gladep galaxy catalog with the same event contours.}
    \label{fig:galaxy_catalog_footprint}
\end{figure*}

\begin{figure*}
    \centering
    \includegraphics[width=\linewidth]{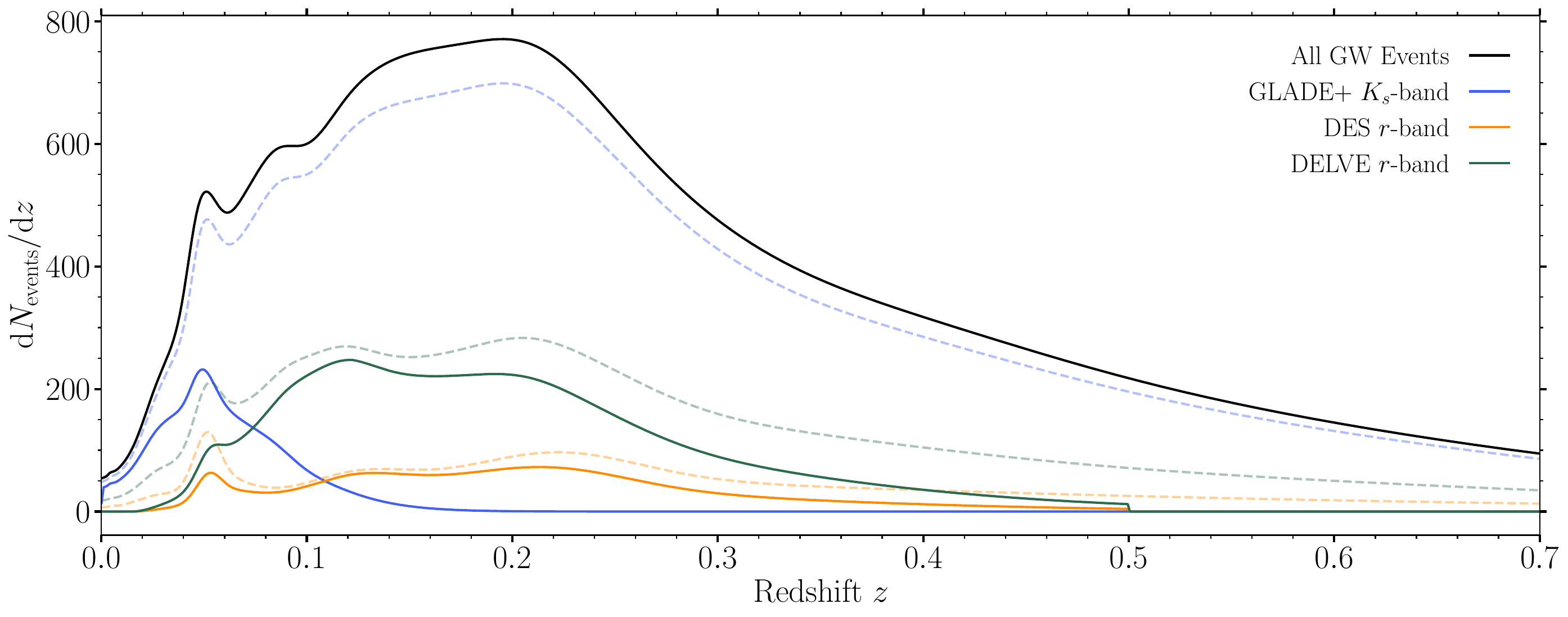}
    \caption{Radial coverage of all catalogs with respect to the localization volumes of all \ac{GW} candidates (events) in \gwtcsix, assuming $H_0=70\,\Hunit$ to convert \ac{GW} luminosity distances to redshift, purely for example. The dashed lines correspond to the overlap of areas between the events and the catalogs, and the solid lines correspond to the overlap of volumes (see Section~\ref{app:fractional_coverage}).}
    \label{fig:gw_coverage}
\end{figure*}

\begin{table*}[t!]
    \centering
    \begin{tabular}{ccccccccc}
    \hline
    \hline
    \hline
    Galaxy Catalog & Sky Coverage & $N_{\rm galaxies}$ & $z_{\rm med}$ & Photo-$z$ $\sigma_{z}/(1+z)$  & Spectro-$z$ $\sigma_{z}/(1+z)$ & $f_{\rm cov,all}$ & $f_\mathrm{cov,10\%}$ & $m_{\rm lim}$ \\
    & $[\mathrm{deg}^2]$ & & & & & \\
    \hline\hline
    \gladep & $37,201$ & $1.0 \times 10^6$ & 0.08 & $<1.5\%$ (77\%) & $<0.1\%$ (23\%) & 5\% & 24\% & $13.4\pm0.5$ \\
    \des & $4,923$ & $5.8 \times 10^6$ & 0.24 & $<3\%$ (100\%) & - & 6\% & 9\% & $20$ \\
    \delve & $15,859$ & $17.1 \times 10^6$ & 0.25 & $<3\%$ (100\%) & - & 18\% & 28\% & $20$ \\
    \hline
    \hline
    \hline
    \end{tabular}
    \caption{Summary and comparison of the galaxy catalogs used in this analysis after all relevant cuts have been applied. Sky Coverage and $N_{\rm galaxies}$ are the area covered by the catalog footprint and the number of galaxies included in our analysis after cuts. $z_\mathrm{med}$ is the median redshift, and $\frac{\sigma_{z}}{1+z}$ is the fractional error of all galaxies in the catalog, shown separately for photometric and spectroscopic redshifts, with the percentage of galaxies belonging to each type of redshift. $f_\mathrm{cov,all}$ and $f_\mathrm{cov,10\%}$ are the fraction of localization volume of all \ac{GW} events and the best-localized $10\%$ of \ac{GW} events by volume, respectively (see Section~\ref{app:fractional_coverage}). $m_{\rm lim}$ is the limiting magnitude cut imposed for our analysis, which for \gladep is the median magnitude in each pixel and for \des and \delve is a fixed magnitude.}
    \label{table:data_catalogs}
\end{table*}

We incorporate redshift information from three different galaxy catalogs for dark sirens (see Table~\ref{table:data_catalogs}). Like in our previous studies, from GWTC-3.0 to \gwtcfive, we use the $K_s$-band (near-infrared) selection from the GLADE+ galaxy catalog \citep{Dalya:2018cnd, Dalya:2021ewn}. There are no changes to the data used for \gladep compared to \gwtcfive. Also following the \ac{O4b} analysis, we use the Dark Energy Survey \citep[DES;][]{DES:2005dhi} Year 6 Gold catalog \citep{DES:2025key}, which uses data acquired with the Dark Energy Camera (DECam).

The new galaxy catalog used in this work comes from the third data release of the DECam Local Volume Exploration Survey \textsc{DELVE}~\citep{AstroDataLab:2021smn, DELVE:2022wbh, DELVE:2025ihq}. \delve provides coadded imaging and photometric catalogs in the griz bands on $\sim20,000 \deg^2$ of the high-Galactic-latitude ($|b|>10 \deg$) sky. \delve is built by combining more than 150 nights of dedicated observing with public archival DECam data, including DES, the DECam Legacy Survey (DECaLS), the DECam eROSITA Survey (DeROSITAS), and numerous other community programs \citep{DES:2026fyc,Zenteno:2025hix}. We refer the reader to Appendix~\ref{app:galaxy_catalogs} for the specific details of \des and \delve for the purposes of this analysis.

The survey footprints of each catalog are shown in Figure~\ref{fig:galaxy_catalog_footprint}, and their coverage of relevant \ac{GW} events is shown in Figure~\ref{fig:gw_coverage}. As originally introduced in \cite{Gray:2019ksv} and detailed in Appendix \ref{app:gal_cat_method}, each galaxy from the catalogs above can be weighted according to its luminosity in the photometric band employed for the catalog. This is quantified in terms of the $\epsilon$ parameter in such a way that for each galaxy $j$, its weight is $w_j \propto L^\epsilon_{j,\mathrm{band}}$. In this work we explored two cases: $\epsilon=0$ (\textit{uniform weighting}) and $\epsilon=1$ (\textit{luminosity weighting}).
\section{Results}
\label{sec:results}

In this section, we present our cosmological results based on the spectral and dark siren analyses, which deliver a joint inference of cosmological and population parameters.
These include parameters that govern the assumed mass, spin, and merger rate distribution models, as well as different parametrizations for deviations from GR on cosmological scales. For the $H_0$ results, we also combine our dark siren constraints with those from the bright siren GW170817. The bright siren $H_0$ posterior is computed analogously to \citet{LIGOScientific:2025jau}, by fixing the mass model parameters to the result of a spectral siren run with the fiducial \preferredmassmodelgwtcsix mass model on GWTC-6.0 data.

We organize the results as follows.
Section~\ref{subsec:lcdm results} focuses on the measurement of $H_0$ for a flat-$\Lambda$CDM cosmology obtained with either spectral sirens and/or dark sirens, and also explores the impact of a number of modeling assumptions. We summarize all $\Lambda$CDM results in Table~\ref{tab:H0resultsSummary}.
Section~\ref{subsec:mg results} presents constraints on modified \ac{GW} propagation and its links to the measured cosmological and population parameters. We summarize all MG results in Table~\ref{tab:H0MGresultsSummary}.

\subsection{$\Lambda$CDM Cosmology}
\label{subsec:lcdm results}

\begin{figure*}[ht!]
    \centering
    \includegraphics[width=\textwidth]{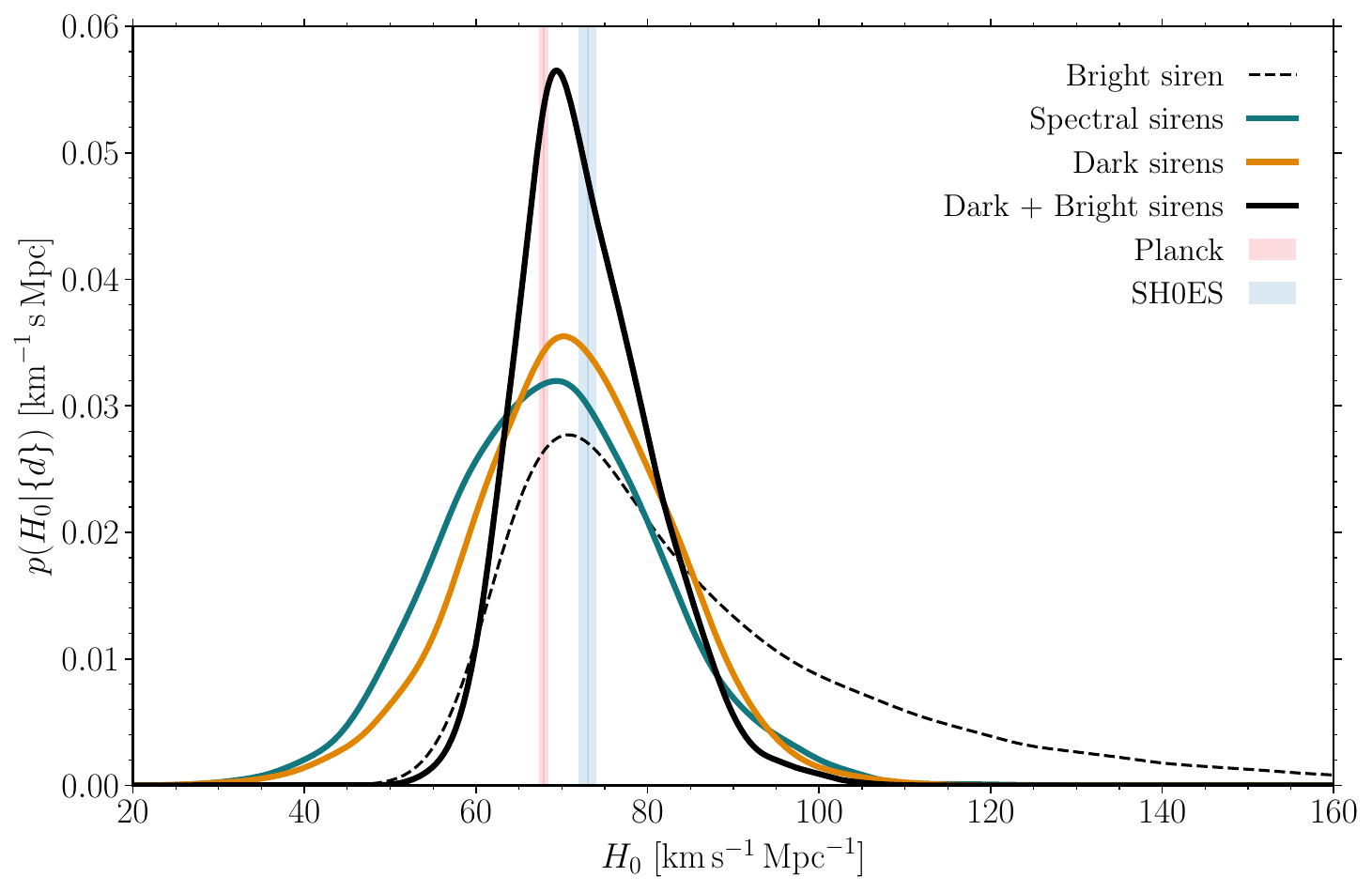}
    \caption{Marginalized Hubble constant posteriors. 
    Dark dotted line: obtained from the bright siren GW170817 and its \ac{EM} counterpart.
    Blue line: obtained with the spectral siren method and the \preferredmassmodelgwtcsix\ mass model.
    Orange line: obtained via the dark siren method with \des luminosity-weighting galaxy catalog ($\epsilon=1$).
    Black line: Combining $H_0$ posterior of the dark and bright siren results.
    The pink and blue shaded areas identify the 68.3\% \ac{CI} constraints on $H_0$ inferred from CMB anisotropies \citep{Planck:2015fie} and in the local Universe from SH0ES \citep{Riess:2021jrx}, respectively. 
    Our baseline result using both bright and dark sirens produced a constraint of $H_0 = \HzeroHeadlinesixtygwtcsix \, \Hunit$, while the spectral and dark analyses produced constraints of $H_0 = \HzeroHeadlineSpectralsixtygwtcsix \, \Hunit$ and $H_0 = \HzeroHeadlineCatalogsixtygwtcsix \, \Hunit$, respectively.}
    \label{fig:H0 combined catalog}
\end{figure*}

Our baseline analysis uses dark sirens, analyzed with the \fullpop mass model, uniform spin magnitudes, isotropic tilt angles and the \des galaxy catalog with luminosity weighting ($\epsilon=1$). When combined with the bright siren GW170817, we obtain 
\begin{equation}
    H_0 = \HzeroHeadlineCombinedsixtygwtcsix\,\Hunit \quad \text{(dark+bright sirens)},
    \label{eq:H0_headline}
\end{equation}
improving the precision of the measurement with respect to \gwtcfive~\citep{LIGOScientific:2026uyd} by \HzeroImprovementCombinedsixtyfromgwtcfive.
Figure~\ref{fig:H0 combined catalog} presents the marginalized posterior distributions of the Hubble constant for all our standard siren methodologies (bright, spectral and dark), assuming our baseline configuration.
Our best estimate of the Hubble constant, given in Equation~\eqref{eq:H0_headline}, is obtained by combining the dark sirens with the bright siren GW170817 (black curve in Figure~\ref{fig:H0 combined catalog}).
Spectral and dark siren constraints alone, i.e.~when not combined with GW170817, provide 
\begin{eqnarray}
    H_0 &=& \HzeroHeadlineSpectralsixtygwtcsix\,\Hunit \quad \text{(spectral sirens)}, \label{eq:H0_spectral} \\
    H_0 &=& \HzeroHeadlineCatalogsixtygwtcsix\,\Hunit \quad \text{(dark sirens)} \label{eq:H0_dark}    
\end{eqnarray}
respectively.
With current data (\gwtcsix), the contribution to the inference of $H_0$ is still dominated by spectral sirens, with growing contributions from galaxy catalog information, here with the \des. 
When combined with the bright siren result, the spectral/dark siren analysis contributes in particular to reducing the tail at high $H_0$ values. This tail arises from the degeneracy between the distance and the inclination of GW170817, as configurations with larger inclination correspond to smaller distances and hence higher $H_0$~\citep{LIGOScientific:2017adf}. For the spectral and dark siren constraints, the central limit theorem ensures that the posterior converges to a normal distribution for a sufficiently large number of independent observations.

In addition to the baseline model, we consider two other mass models, also spanning the entire \ac{CBC} spectrum: the strongly-modeled \fullpopthreepeak model with an additional high-mass component, and the weakly-modeled \bspline model.
We compute the BF of different population and galaxy catalog model assumptions relative to the \fullpop spectral case, derived from the average evidence of the pipelines (see Table~\ref{tab:bayes_factors}). 

Since the evidence depends on the prior volume of each model, BFs must be interpreted with care. Although weakly modeled, our \bspline model has a fixed, finite set of hyperparameters and is applied to the same data, selection effects, and choice of cosmological model and priors as the strongly-modeled ones. Its evidence is therefore as well-defined as for any parametric model, and BFs between the two families are formally valid. They are, however, conditional on the chosen number of spline coefficients and on their priors, which set the flexibility of the model (see Section~\ref{subsec:discussion_weak_models}). Similarly, BFs involving galaxy catalogs also depend on the construction of the LOS redshift prior, as discussed below.
We find comparable evidence for the \fullpopthreepeak and \fullpop parametric models. As the BFs show no strong preference between them, we continue to adopt \fullpop as our baseline mass distribution, opting for the model with fewer free parameters and aligning with previous LVK cosmological work. Recent studies also find mild support for an additional high-mass feature \citep{MaganaHernandez:2024qkz,Pierra:2026hbh,Li:2025iux,DeRenzis:2026hcp,GWTC:AstroDist}, which can be captured by \fullpopthreepeak and \bspline, and which correlates with cosmology (see also Section~\ref{subsec:discussion_weak_models}).
The \bspline model, on the other hand, is disfavored by the BF ($\log_{10}\mathcal{B} = \BFHzeroMassBsplinegwtcsix$ relative to \fullpop). Nevertheless, it recovers an $H_0$ posterior consistent with the other models (Table~\ref{tab:H0resultsSummary}), and a broadly consistent mass spectrum, with some localized regions where the $90\%$ credible bands do not overlap (see Appendix~\ref{app:mass-spectrum}). We interpret the latter as being related to the wider reconstruction of the $10\,M_{\odot}$ peak by the \bspline model; we discuss this further in Section~\ref{subsec:discussion_weak_models} below.
In general, despite the different functional forms, the three mass models yield consistent cosmological constraints. The medians of the spectral siren $H_0$ posteriors differ by at most $\sim 5$\,\Hunit.
This reflects the fact that all models similarly reconstruct the position of the peaks and edges of the mass distribution, which provide most of the constraining power for the cosmological measurement.

\begin{table*}[t]
\centering
\begin{ruledtabular}
{\setlength{\tabcolsep}{3pt}
\renewcommand{\arraystretch}{1.25}
\begin{tabular}{lcccccc}
\hline
\bf Cosmology
& \bf Analysis
& \bf Mass model
& \bf Galaxy catalog
& \bf $\epsilon$
& \bf Spin model
& \bf $H_0$\,[\Hunit]
\\
\hline \hline

\multirow{27}{*}{$\Lambda$CDM}
& \multirow{11}{*}{Spectral}
& \multirow{5}{*}{\fullpop}
& -- & -- & --  & \HzeroLambdaCDMSpectralFullPopgwtcsixsixty (\HzeroLambdaCDMSpectralFullPopgwtcsixninety)
\\
& & & -- & -- & Default Gaussian$^\dagger$
& \HzeroLambdaCDMSpectralFullPopDefaultGaussgwtcsixsixty (\HzeroLambdaCDMSpectralFullPopDefaultGaussgwtcsixninety)
\\
& & & -- & -- & Transition Gaussian$^\dagger$
 & \HzeroLambdaCDMSpectralFullPopTransitionGaussgwtcsixsixty (\HzeroLambdaCDMSpectralFullPopTransitionGaussgwtcsixninety)
\\
& & & -- & -- & Linear $\chi_{\mathrm{eff}}$--$q$$^\dagger$
 & \HzeroLambdaCDMSpectralFullPopLinearChieffQgwtcsixsixty (\HzeroLambdaCDMSpectralFullPopLinearChieffQgwtcsixninety)
\\
& & & -- & -- & Linear $\chi_{\mathrm{eff}}$--$z$$^\dagger$
 & \HzeroLambdaCDMSpectralFullPopLinearChieffZgwtcsixsixty (\HzeroLambdaCDMSpectralFullPopLinearChieffZgwtcsixninety)
\\
\cline{3-7}

& & \multirow{5}{*}{\fullpopthreepeak}
& -- & -- & --  & \HzeroLambdaCDMSpectralFullPopThreePeaksgwtcsixsixty (\HzeroLambdaCDMSpectralFullPopThreePeaksgwtcsixninety)
\\
& & & -- & -- & Default Gaussian$^\dagger$
& \HzeroLambdaCDMSpectralFullPopThreePeaksDefaultGaussgwtcsixsixty (\HzeroLambdaCDMSpectralFullPopThreePeaksDefaultGaussgwtcsixninety)
\\
& & & -- & -- & Transition Gaussian$^\dagger$
 & \HzeroLambdaCDMSpectralFullPopThreePeaksTransitionGaussgwtcsixsixty (\HzeroLambdaCDMSpectralFullPopThreePeaksTransitionGaussgwtcsixninety)
\\
& & & -- & -- & Linear $\chi_{\mathrm{eff}}$--$q$$^\dagger$
 & \HzeroLambdaCDMSpectralFullPopThreePeaksLinearChieffQgwtcsixsixty (\HzeroLambdaCDMSpectralFullPopThreePeaksLinearChieffQgwtcsixninety)
\\
& & & -- & -- & Linear $\chi_{\mathrm{eff}}$--$z$$^\dagger$
 & \HzeroLambdaCDMSpectralFullPopThreePeaksLinearChieffZgwtcsixsixty (\HzeroLambdaCDMSpectralFullPopThreePeaksLinearChieffZgwtcsixninety)
\\
\cline{3-7}

& & \bspline$^\dagger$
& -- & -- & --  & \HzeroLambdaCDMSpectralBSplinesgwtcsixsixty (\HzeroLambdaCDMSpectralBSplinesgwtcsixninety)
\\
\cline{2-7}
& Spectral+Bright & \fullpop & -- & -- & -- & \HzeroHeadlineCombinedSpectralsixtygwtcsix (\HzeroHeadlineCombinedSpectralsixtygwtcsixninety)
\\
\cline{2-7}

& \multirow{15}{*}{Dark} & \multirow{6}{*}{\fullpop}
& \multirow{2}{*}{GLADE+ $K_s$-band} & 0 & -- & \HzeroLambdaCDMDarkGLADEepsZeroFullPopgwtcsixsixty (\HzeroLambdaCDMDarkGLADEepsZeroFullPopgwtcsixninety)
\\
& & & & 1 & -- & \HzeroLambdaCDMDarkGLADEepsOneFullPopgwtcsixsixty (\HzeroLambdaCDMDarkGLADEepsOneFullPopgwtcsixninety)
\\
\cline{4-7}
& & & \multirow{2}{*}{DES $r$-band} & 0 & --  & \HzeroLambdaCDMDarkDESepsZeroFullPopgwtcsixsixty (\HzeroLambdaCDMDarkDESepsZeroFullPopgwtcsixninety)
\\
& & & & 1 & --  & \HzeroLambdaCDMDarkDESepsOneFullPopgwtcsixsixty (\HzeroLambdaCDMDarkDESepsOneFullPopgwtcsixninety)
\\
\cline{4-7}
& & & \multirow{2}{*}{DELVE $r$-band} & 0 & -- & \HzeroLambdaCDMDarkDELVEepsZeroFullPopgwtcsixsixty(\HzeroLambdaCDMDarkDELVEepsZeroFullPopgwtcsixninety)
\\
& & & & 1 & -- & \HzeroLambdaCDMDarkDELVEepsOneFullPopgwtcsixsixty (\HzeroLambdaCDMDarkDELVEepsOneFullPopgwtcsixninety)
\\
\cline{3-7}

& & \multirow{6}{*}{\fullpopthreepeak}
& \multirow{2}{*}{GLADE+ $K_s$-band}
& 0 & -- & \HzeroLambdaCDMDarkGLADEepsZeroFullPopThreePeaksgwtcsixsixty (\HzeroLambdaCDMDarkGLADEepsZeroFullPopThreePeaksgwtcsixninety)
\\
& & & & 1 & -- & \HzeroLambdaCDMDarkGLADEepsOneFullPopThreePeaksgwtcsixsixty (\HzeroLambdaCDMDarkGLADEepsOneFullPopThreePeaksgwtcsixninety)
\\
\cline{4-7}

& & & \multirow{2}{*}{DES $r$-band}
& 0 & -- & \HzeroLambdaCDMDarkDESepsZeroFullPopThreePeaksgwtcsixsixty (\HzeroLambdaCDMDarkDESepsZeroFullPopThreePeaksgwtcsixninety)
\\
& & & & 1 & -- & \HzeroLambdaCDMDarkDESepsOneFullPopThreePeaksgwtcsixsixty (\HzeroLambdaCDMDarkDESepsOneFullPopThreePeaksgwtcsixninety)
\\
\cline{4-7}

& & & \multirow{2}{*}{DELVE $r$-band}
& 0 & -- & \HzeroLambdaCDMDarkDELVEepsZeroFullPopThreePeaksgwtcsixsixty (\HzeroLambdaCDMDarkDELVEepsZeroFullPopThreePeaksgwtcsixninety)
\\
& & & & 1 & -- & \HzeroLambdaCDMDarkDELVEepsOneFullPopThreePeaksgwtcsixsixty (\HzeroLambdaCDMDarkDELVEepsOneFullPopThreePeaksgwtcsixninety)
\\
\cline{3-7}

& & \multirow{3}{*}{\bspline$^\dagger$}
& GLADE+ $K_s$-band
& 1 & -- & \HzeroLambdaCDMDarkGLADEepsOneBSplinesgwtcsixsixty (\HzeroLambdaCDMDarkGLADEepsOneBSplinesgwtcsixninety)
\\
& & & DES $r$-band
& 1 & -- & \HzeroLambdaCDMDarkDESepsOneBSplinesgwtcsixsixty(\HzeroLambdaCDMDarkDESepsOneBSplinesgwtcsixninety)
\\
& & & DELVE $r$-band
& 1 & -- & \HzeroLambdaCDMDarkDELVEepsOneBSplinesgwtcsixsixty(\HzeroLambdaCDMDarkDELVEepsOneBSplinesgwtcsixninety)
\\
\cline{2-7}
& Dark+Bright & \fullpop & DES $r$-band & 1 & --
& \HzeroHeadlineCombinedsixtygwtcsix (\HzeroHeadlineCombinedsixtygwtcsixninety)
\\
\hline \hline
\multirow{2}{*}{$w$CDM$^\dagger$} & \multirow{2}{*}{Spectral} & \fullpop
& -- & & -- & \HzeroWCDMSpectralFullPopgwtcsixsixty (\HzeroWCDMSpectralFullPopgwtcsixninety)
\\
\cline{3-7}
 & & \fullpopthreepeak
& -- & & -- & \HzeroWCDMSpectralFullPopThreePeaksgwtcsixsixty (\HzeroWCDMSpectralFullPopThreePeaksgwtcsixninety)
\\
\hline
\end{tabular}
}
\end{ruledtabular}
\caption{Summary of $H_0$ estimations. We report the median together with the symmetric $68.3\%$ and $90\%$ \ac{CI}, with the latter given in parentheses. Analyses marked with a dagger ($\dagger$) are done solely with the \icarogw pipeline. Host weighting refers to the probability of a galaxy hosting a \ac{CBC}, taken either as uniform ($\epsilon=0$) or proportional to its luminosity in the catalog's band ($\epsilon=1$; Section~\ref{subsec:galaxy catalogs}).} 
\label{tab:H0resultsSummary}
\end{table*}

\begin{table*}[t]
\centering
\begin{ruledtabular}
\begin{tabular}{l c cc cc cc}
\hline

\multicolumn{8}{c}{\textbf{Galaxy Catalogs}} \\
\cline{1-8}

& 
& \multicolumn{2}{c}{\textbf{\gladep}} 
& \multicolumn{2}{c}{\textbf{\des}} 
& \multicolumn{2}{c}{\textbf{\delve}} \\

\cline{3-4} \cline{5-6} \cline{7-8}
\textbf{Mass Model}
& \textbf{Spectral} 
& $\epsilon=0$ & $\epsilon=1$ 
& $\epsilon=0$ & $\epsilon=1$ 
& $\epsilon=0$ & $\epsilon=1$ \\

\hline\hline

\fullpop 
& \BFHzeroMassFullPopgwtcsix
& \BFHzeroDarkGladePlusUnigwtcsix
& \BFHzeroDarkGladePlusLumgwtcsix
& \BFHzeroDarkDESUnigwtcsix
& \BFHzeroDarkDESLumgwtcsix 
& \BFHzeroDarkDELVEUnigwtcsix
& \BFHzeroDarkDELVELumgwtcsix \\

\fullpopthreepeak 
& \BFHzeroMassFullPopBPLThreePgwtcsix 
& \BFHzeroDarkGladePlusUnithreePgwtcsix
& \BFHzeroDarkGladePlusLumthreePgwtcsix
& \BFHzeroDarkDESUnithreePgwtcsix
& \BFHzeroDarkDESLumthreePgwtcsix 
& \BFHzeroDarkDELVEUnithreePgwtcsix
& \BFHzeroDarkDELVELumthreePgwtcsix \\

\bspline
& \BFHzeroMassBsplinegwtcsix 
& --
& \BFHzeroDarkGladePlusLumBsplinegwtcsix
& --
& \BFHzeroDarkDESLumBsplinegwtcsix 
& --
& \BFHzeroDarkDELVELumBsplinegwtcsix \\

\hline
\hline

\multicolumn{8}{c}{\textbf{Spin Models}} \\
\cline{1-8}

\textbf{Mass Model}
& \textbf{Default Gaussian}
& \textbf{Transition Gaussian}
& \textbf{Linear} $\chi_{\mathrm{eff}}$--$q$
& \textbf{Linear} $\chi_{\mathrm{eff}}$--$z$
& \multicolumn{3}{c}{} \\

\hline\hline

\fullpop
& \BFHzeroSpinGaussiangwtcsix
& \BFHzeroSpinTransitiongwtcsix
& \BFHzeroSpinLinearChiEffQgwtcsix
& \BFHzeroSpinLinearChiEffZgwtcsix
& \multicolumn{3}{c}{} \\

\fullpopthreepeak
& \BFHzeroSpinGaussianThreePgwtcsix
& \BFHzeroSpinTransitionThreePgwtcsix
& \BFHzeroSpinLinearChiEffQThreePgwtcsix
& \BFHzeroSpinLinearChiEffZThreePgwtcsix
& \multicolumn{3}{c}{} \\

\hline
\end{tabular}
\end{ruledtabular}
\caption{Bayesian evidence comparison: logarithmic BF using base-10 logarithms for different mass and spin population models, as well as galaxy catalog choices.
All values are relative to the \fullpop model with no catalog information (i.e.~spectral), except for the spin models, which are relative to the \textsc{Default Gaussian} model.
In all cases a positive value indicates a preference for a given model over the reference model. The full CBC models used in the mass model and luminosity weighting columns implicitly assume a uniform spin distribution.
The quoted uncertainties are 68.3\% \ac{CI}. 
}\label{tab:bayes_factors}
\end{table*}

Adding galaxy catalog information tightens the $H_0$ posterior relative to the spectral siren analysis, for all three catalogs and all mass models, and slightly shifts its median towards higher values (Table~\ref{tab:H0resultsSummary}).
For our baseline configuration, the \des catalog improves the precision by \HzeroImprovementDESEmptyfiducialSpectral{} relative to the spectral siren result, compared with \HzeroImprovementCatAndEmptyfiducialsixty{} in GWTC-5.0. The features of the mass spectrum remain the main source of information on $H_0$, but the relative contribution of the galaxy catalogs has substantially increased. The comparison between the three catalogs is presented later in this section.
With \fullpop, the BFs do not show a significant preference for any of the three catalogs.
An important caveat is that these BFs compare not only the inclusion of galaxy catalog information against the spectral result, but also the specific choices made in constructing the galaxy catalog prior, such as the LOS redshift prior (see Section~\ref{subsec:discussion_galaxy_cat}).

Regarding the spin model selection, we find that including a spin model is always strongly preferred over omitting one. This is because the PE prior on spin magnitudes and orientation angles does not match the astrophysical distribution, which disfavors the no-spin-model (i.e. uniform spin) case~\citep{LIGOScientific:2018jsj,LIGOScientific:2020kqk,GWTC:AstroDist}.
We also find a strong preference for an evolving spin magnitude distribution over a non-evolving one: the Transition Gaussian spin model has a $\log_{10}\mathcal{B}$ of \BFHzeroSpinTransitiongwtcsix over the Default Gaussian model (trend already observed with \gwtcfive to a smaller extent). Both Linear-$\chi_{\rm eff}$ models are disfavored relative to the Default Gaussian model, with the $\chi_{\rm eff}$--$q$ model preferred over the $\chi_{\rm eff}$--$z$ one. These results are also true with the \fullpopthreepeak. We discuss their relative impact on cosmology below.
Despite this preference, we do not adopt the Transition Gaussian as our baseline model, because only the \icarogw pipeline has the possibility to include spin models.

\begin{figure*}
    \centering
    \includegraphics[width=\textwidth]{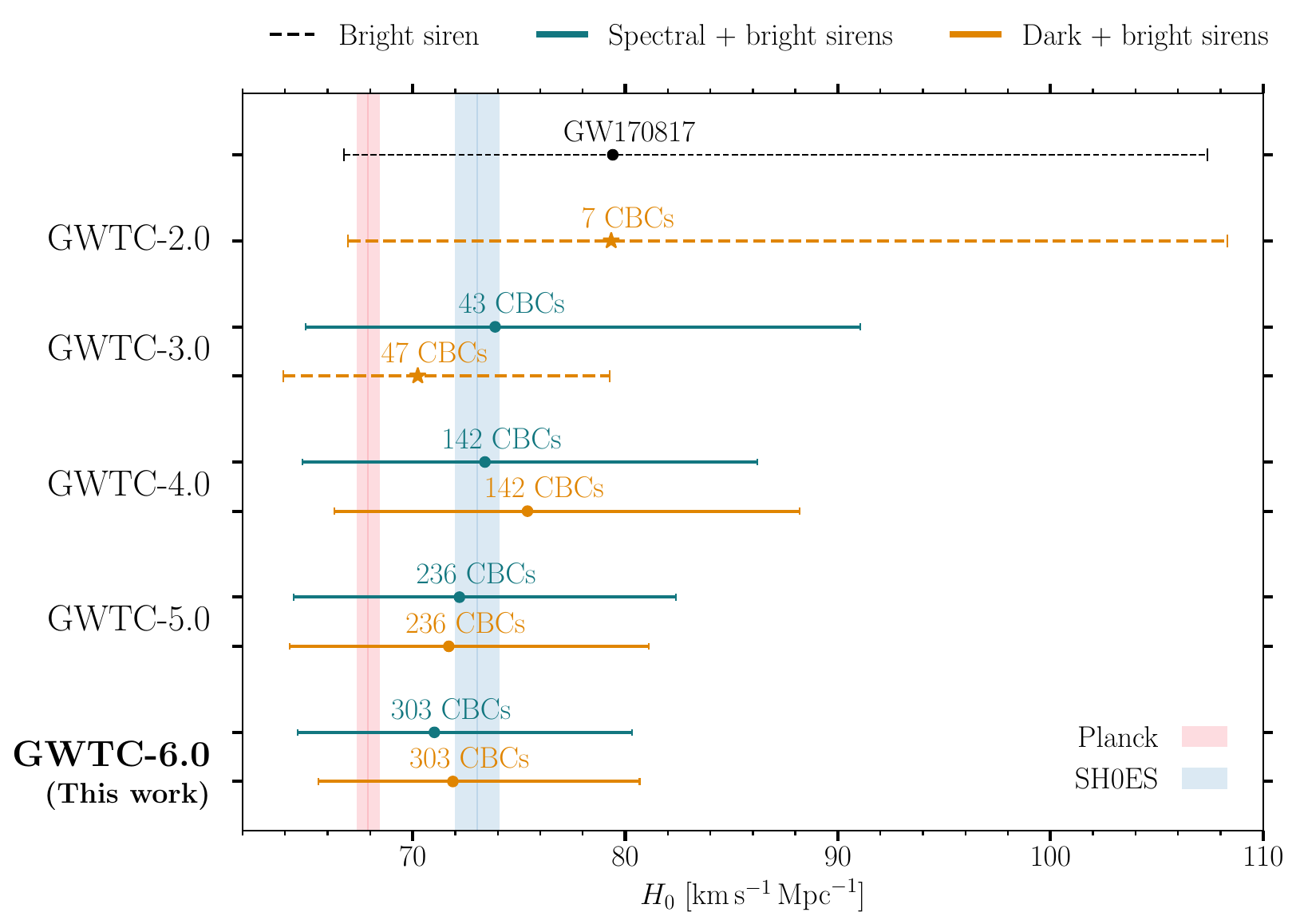}
    \caption{Summary of $H_0$ measurements from \ac{GW} detections, combining bright siren analyses with dark or spectral siren analyses conducted by the \ac{LVK} from GWTC-2.0 up to GWTC-6.0. 
    The black dotted line shows the bright siren result alone, recalculated for this study with our fiducial mass model; this result is then combined with the dark and spectral siren analyses to obtain the final \gwtcsix estimate of $H_0$.
    All results previous to GWTC-4.0 use bright siren $H_0$ samples from~\citet{LIGOScientific:2019zcs}. 
    We report spectral siren results in blue and dark siren results in orange; in both cases, the bright siren result is included in the combined constraint. 
    The capped error bar covers the symmetric 68.3\% \ac{CI}. 
    Studies which assumed a fixed population model are marked with a dashed line and a star for the median value; these are considered less reliable. 
    The total number of \ac{CBC} events used in the analysis is indicated on top of each line. The pink and green vertical bands indicate the Planck~\citep{Planck:2015fie} and SH0ES~\citep{Riess:2021jrx} median and $1\sigma$ values, respectively.
    For details about the analysis settings with previous \ac{GW} catalogs, see the respective publications: GWTC-2.0~\citep{LIGOScientific:2019zcs}, GWTC-3.0~\citep{LIGOScientific:2021aug}, GWTC-4.0~\citep{LIGOScientific:2025jau}, GWTC-5.0~\citep{LIGOScientific:2026uyd}.}
    \label{fig:h0_summary_plot}
\end{figure*}

The LVK $H_0$ history plot, updated with the \gwtcsix result, is shown in Figure~\ref{fig:h0_summary_plot}; it spans all measurements since GWTC-2.0. The overall improvement visible for both spectral and dark sirens reflects the growing number of detected \ac{GW} events, for which the uncertainty is expected to decrease as $1/\sqrt{N_{\rm obs}}$ at best~\citep{Chen:2017rfc,Farr:2019twy,Gray:2019ksv}. In practice, the observed improvement is also shaped by their varying informativeness for cosmology, as well as by the improvements made over the years to our population models, the inference framework, and the galaxy catalogs.

\begin{figure*}[t]
	\centering
	\includegraphics[width=\textwidth]{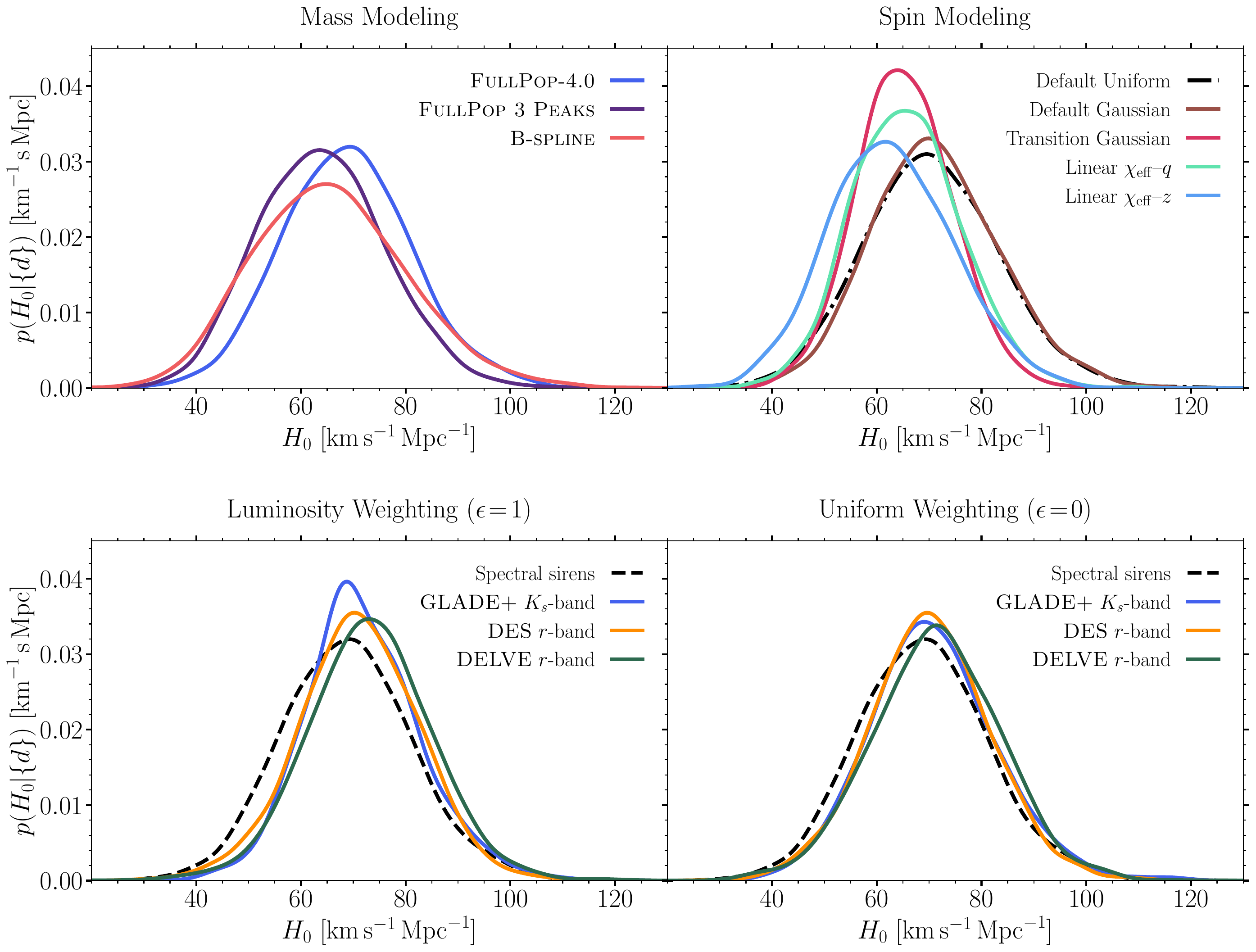} 
	\caption{Top left panel: Hubble constant posteriors with the spectral siren method, assuming three different mass models: \fullpop, \fullpopthreepeak and \bspline. 
    Top right panel: Hubble constant posteriors comparing the effects of different spin models, compared to a case where no spin information is taken into account.
    Bottom left panel: Hubble constant posteriors for dark siren analysis with different galaxy catalogs, assuming that host weighting is proportional to luminosity in the photometric band indicated in the legend.
	Bottom right panel: Hubble constant posteriors for dark siren analysis with different galaxy catalogs, assuming that host weighting is uniform.
	}
	\label{fig:H0 lumi weights and mass models}
\end{figure*}

In Figure~\ref{fig:H0 lumi weights and mass models}, we highlight the impact of population model assumptions on the marginalized posteriors of $H_0$, both for mass and spin distributions, as well as for the galaxy weighting prescription. Table~\ref{tab:H0resultsSummary} summarizes all the Hubble constant measurements associated with these different model assumptions.
All the curves shown in the top (bottom) panels of Figure~\ref{fig:H0 lumi weights and mass models} are from spectral (dark) siren analyses, with 302 CBCs (the bright siren GW170817 is not considered here, as we aim to isolate model assumptions). 
The top-left panel presents the spectral siren results based on the three different source mass models.
The top-right panel shows the impact of spin modeling with spectral sirens, ranging from the simplest spin-magnitude model to correlated spin models.
The two bottom panels (left to right) display the impact of luminosity-weighting for dark sirens, respectively $\epsilon=1$ and $\epsilon=0$, for all three galaxy catalogs considered in our analysis with the baseline mass model.

From the top-left panel of Figure~\ref{fig:H0 lumi weights and mass models}, we first notice that all three multi-population mass models yield consistent $H_0$ posteriors, regardless of whether they are strongly or weakly parametrized.
The \bspline model provides a broader posterior than the other two, owing to its wider reconstruction of the mass feature around $10\,M_{\odot}$; and increasing its complexity by adding more splines mitigates this effect, at the cost of spurious features appearing as shown in Appendix~\ref{app:mass-spectrum}. We discuss this trade-off in Section~\ref{subsec:discussion_weak_models}.
The \fullpopthreepeak model gives a slightly tighter $H_0$ constraint, despite only a mild preference in the BF. The additional constraining power comes from the extra mass feature reconstructed at $\sim 60\,M_{\odot}$, which correlates with $H_0$, as found in \cite{Pierra:2026hbh}. This third mass scale contributes less to the constraint than the other features of the mass spectrum.

The top-right panel of Figure~\ref{fig:H0 lumi weights and mass models} instead shows the effects of spin-model assumptions. Once again, the marginalized $H_0$ posteriors are in good agreement with each other, and for most of them with comparable precision, regardless of whether the parametrization uses spin magnitudes or effective inspiral spin. 
\textbf{We find that the preferred spin model, Transition Gaussian, yields the tightest spectral-siren-only constraint on the Hubble constant}, 
\begin{equation}
    H_0 = \HzeroLambdaCDMSpectralFullPopTransitionGaussgwtcsixsixty\,\Hunit \quad \text{(Transition Gaussian)}.
    \label{eq:H0_spin_transition}
\end{equation}
This corresponds to a $\HzeroImprovementSpinTransAndDefaultFullpopSpectral$ improvement compared to the Default Gaussian and a $\HzeroImprovementSpinTransAndUniformFullpopSpectral$ improvement with respect to the baseline spectral siren result with spins fixed to the PE prior (Default Uniform).
This is induced by the appearance of a new mass scale created by the spin transition, an effect further explained later in Section~\ref{subsec:discussion_spins}. 
The Default Gaussian model yields a Hubble constant posterior ($\HzeroLambdaCDMSpectralFullPopDefaultGaussgwtcsixsixty \, \Hunit$) highly similar to the no-spin case, while the two Linear-$\chi_{\rm eff}$ models, in which the width of the effective inspiral spin distribution varies with the mass ratio or the redshift, give $\HzeroLambdaCDMSpectralFullPopLinearChieffQgwtcsixsixty \, \Hunit$ and $\HzeroLambdaCDMSpectralFullPopLinearChieffZgwtcsixsixty \, \Hunit$, respectively.
Therefore, although we find some support for correlations between the width of the effective spin distribution and either the mass ratio or the redshift, in agreement with \citet{GWTC:AstroDist}, these correlations have some impact on the inferred value of $H_0$, but it is milder than for the Transition Gaussian model, as the correlations are weaker. We refer the reader to \citet{GWTC:AstroDist} for dedicated analyses with a fixed cosmology.

The bottom panels of Figure~\ref{fig:H0 lumi weights and mass models} show the effect of using different galaxy catalogs and coupled to various luminosity weights (see Sec.~\ref{subsec:galaxy catalogs}), either $\epsilon = 0$ (uniform weighting) or $\epsilon = 1$ (luminosity weighting). 
While \gladep\ provides a tighter constraint with luminosity weighting, we note that the BFs in Table~\ref{tab:bayes_factors} show a preference for \des.
The bottom panels indicate that although small differences appear between the use of different galaxy catalogs, the resulting $H_0$ posteriors are still in agreement with one another.
These differences might become more relevant with larger datasets and better-localized events, in which case marginalizing over the weighting power-law index would constitute a more robust choice~\citep{Gray:2026loe,Agapito:2026pbb}.
The inclusion of \gladep information improves the spectral siren constraint on the Hubble constant by approximately \HzeroImprovementGladePepsOneSpectral{}, while \des information provides a \HzeroImprovementDESEmptyfiducialSpectral{} improvement, and \delve information gives a \HzeroImprovementDELVEAndEmptyfiducialSpectral{} improvement, i.e. smaller than that from \des\ data.
The decrease in constraining power from increasing the galaxy catalog area could be explained by several factors (see Section~\ref{subsec:discussion_galaxy_cat} for a more in-depth discussion). For one, the region of \delve that is not part of \des is heterogeneous and exhibits a minor but measurable degradation in depth, photometric quality, and photometric redshift precision~\citep{MacBride:2026ufy}. Additionally, the dark siren with the smallest localization volume, GW190814, lies completely within the \des footprint, meaning that other dark sirens that lie solely within the \delve footprint may introduce additional scatter relative to the \des-only dark siren population.

Besides modeling systematics, we also tested the impact of waveform systematics~\citep{Dhani:2025xgt,Hoy:2025ule} on GW231123\_135430 by repeating both the spectral and dark siren analyses with the NRSur waveform model. We find that the cosmological results are unchanged. In addition, \citet{Pierra:2026ffj} performed a leave-one-out analysis of this event in a similar setup and found only a minor effect on the cosmological inference.

All the previous results obtained in this section assume a fixed value of $\Omega_{\rm m,0}= 0.3065$ as well as a fixed dark energy EoS parameter $w=-1$.
We find that, when they are jointly inferred with the other cosmological and population parameters using spectral sirens, the current \ac{GW} candidates from \gwtcsix still provide poor constraints on $\Omega_{\rm m,0}$ and $w$, essentially recovering the prior. Results are reported in App.~\ref{app:w0cdm}.

\subsection{Modified Gravity}
\label{subsec:mg results}
We now present the results on constraints on deviations from \ac{GR} in the luminosity distance ratio, $\DLGW/\DLEM$, as described in Section~\ref{subsec:cosmological_models} and in Appendix~\ref{app:MG}. 
These analyses are carried out using spectral sirens and all three mass distributions, without explicitly modeling the spin distribution, which is equivalent to assuming uniform and isotropic spins\footnote{Only posterior samples obtained by the \icarogw pipeline are used for MG results.}.
We do not use galaxy catalog information for the MG analyses. This choice is justified by additional runs using the \des galaxy catalog with luminosity weighting, which produced negligible changes in the final posteriors. This is expected because deviations from GR primarily emerge at redshifts where current galaxy catalogs are largely incomplete. 
We report the complete summary of cosmological and MG parameters in Table~\ref{tab:H0MGresultsSummary}, obtained using a uniform prior for the Hubble constant, $H_0\sim\text{U}(10, 120)\ \Hunit$. The upper bound is lower than the one used for $\Lambda$CDM inferences. This choice follows from the fact that allowing for modified GW propagation in conjunction with a wide prior on $H_0$ would lead to unphysical assumptions on the inferred source redshifts~\citep{LIGOScientific:2026uyd,LIGOScientific:2025jau}.  

\begin{figure*}
    \centering
    \includegraphics[width=0.45\textwidth]{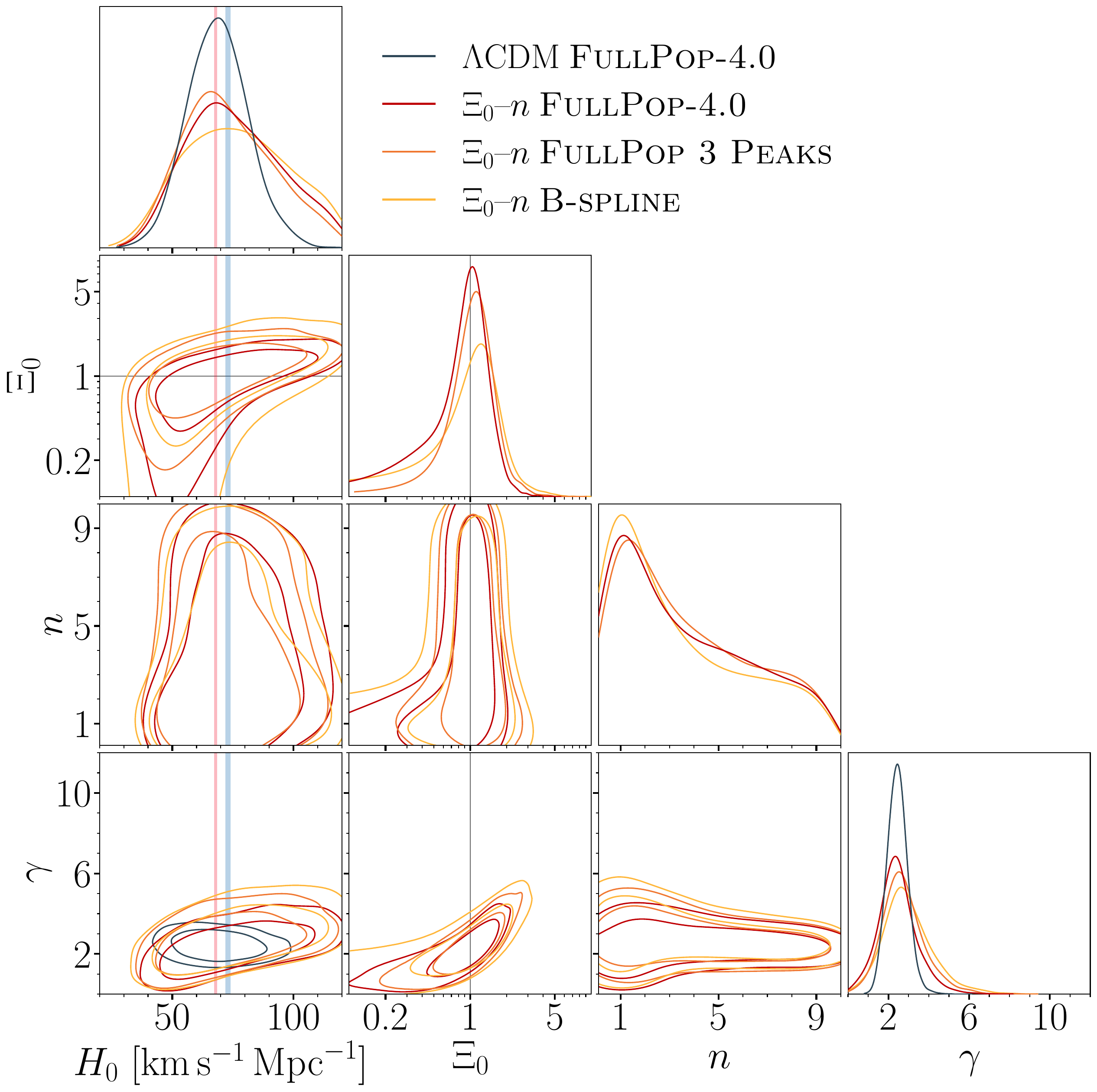}
    \hfill
    \includegraphics[width=0.45\textwidth]{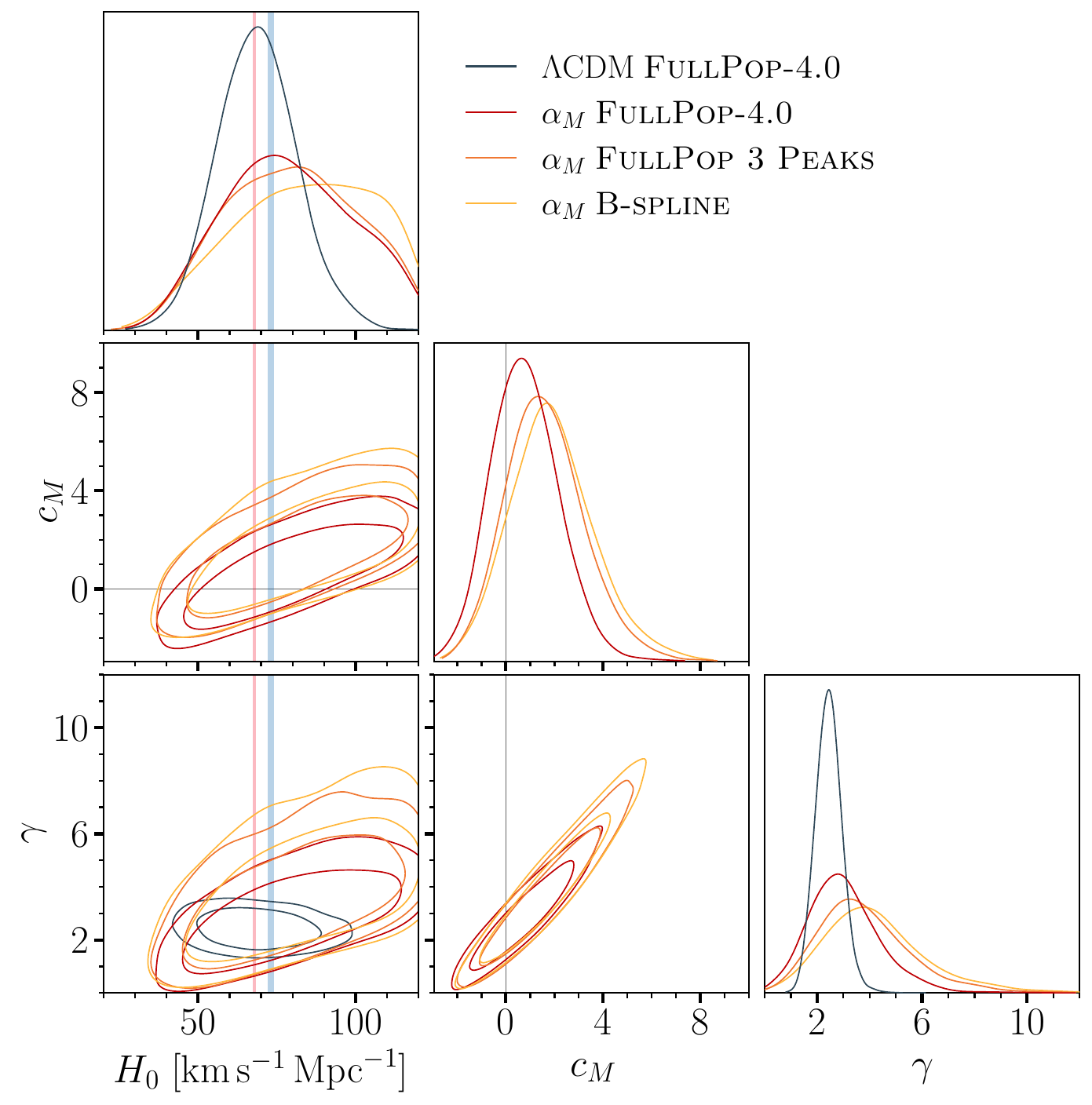}
    \caption{Reduced corner plots of the MG parametrizations $\Xi_0$--$n$ (left), and $\alpha_M$ (right), displaying the Hubble constant $H_0$, the MG parameters, and the merger rate slope $\gamma$, comparing mass models. Contours indicate the $68.3\%$ and $90\%$ CR. Additional lines indicate the GR limit and $H_0$ measurements from Planck \citep[red]{Planck:2015fie} and SH0ES \citep[blue]{Riess:2021jrx}.}
    \label{fig:mg_cornerplots_simple}
\end{figure*}

\begin{table*}[t]
\centering
\setlength{\tabcolsep}{10pt}
\renewcommand{\arraystretch}{1.}

\begin{ruledtabular}
\begin{tabular}{llccc}
\hline
\textbf{Gravity model}
& \textbf{Mass model}
& \textbf{$\Xi_0$}
& \textbf{$c_M$}
& \textbf{$H_0$\,[\Hunit]}
\\
\hline
\hline

\multirow{3}{*}{$\Xi_0$--$n$}
& \multirow{1}{*}{\fullpop}
& \MGxiSpectralFullPopgwtcsixsixty (\MGxiSpectralFullPopgwtcsixninety)
& --
& \HzeroXinSpectralFullPopgwtcsixsixty (\HzeroXinSpectralFullPopgwtcsixninety)
\\
\cline{2-5}
& \multirow{1}{*}{\fullpopthreepeak}
& \MGxiSpectralFullPopThreePeaksgwtcsixsixty (\MGxiSpectralFullPopThreePeaksgwtcsixninety)
& --
& \HzeroXinSpectralFullPopThreePeaksgwtcsixsixty
  (\HzeroXinSpectralFullPopThreePeaksgwtcsixninety)
\\
\cline{2-5}
& \multirow{1}{*}{\bspline}
& \MGxiSpectralBsplinegwtcsixsixty (\MGxiSpectralBsplinegwtcsixninety)
& --
& \HzeroXinSpectralBsplinegwtcsixsixty (\HzeroXinSpectralBsplinegwtcsixninety)
\\
\hline

\multirow{3}{*}{$\alpha_M$}
& \multirow{1}{*}{\fullpop}
& --
& \MGcMSpectralFullPopgwtcsixsixty (\MGcMSpectralFullPopgwtcsixninety)
& \HzeroAlphaMSpectralFullPopgwtcsixsixty (\HzeroAlphaMSpectralFullPopgwtcsixninety)
\\
\cline{2-5}
& \multirow{1}{*}{\fullpopthreepeak}
& --
& \MGcMSpectralFullPopThreePeaksgwtcsixsixty (\MGcMSpectralFullPopThreePeaksgwtcsixninety)
& \HzeroAlphaMSpectralFullPopThreePeaksgwtcsixsixty
  (\HzeroAlphaMSpectralFullPopThreePeaksgwtcsixninety)
\\
\cline{2-5}
& \multirow{1}{*}{\bspline}
& --
& \MGcMSpectralBsplinegwtcsixsixty (\MGcMSpectralBsplinegwtcsixninety)
& \HzeroAlphaMSpectralBsplinegwtcsixsixty (\HzeroAlphaMSpectralBsplinegwtcsixninety)
\\
\hline
\end{tabular}
\end{ruledtabular}

\caption{Summary of the cosmological parameters ($H_0$, $\Xi_0$ and $c_M$) obtained with spectral sirens for different models of gravity and mass parametrizations. We report the median together with the symmetric $68.3\%$ and $90\%$ \ac{CI}, with the latter given in parentheses. All constraints are obtained using the uniform prior $H_0 \sim \mathrm{U}(10,120)\,\Hunit$.}
\label{tab:H0MGresultsSummary}
\end{table*}
We discuss results for the $\Xi_0\text{\textendash}n$ and $\alpha_M$ parametrizations (see App.~\ref{app:overview_models} for details on each model).
For the $\Xi_0\text{\textendash}n$ model, we adopt a wide log-uniform prior on $\Xi_0\sim\text{LogU}(0.1, 10)$ and a uniform prior on $n\sim\text{U}(0.1,10)$. These are chosen so to be symmetric around GR.
We find
\begin{equation}
\Xi_0 = \MGxiSpectralFullPopgwtcsixsixty \,,
\end{equation}
with the \ac{GR} value, $\Xi_0=1$, lying within the 68.3\% \ac{CI}. The left panel of Figure~\ref{fig:mg_cornerplots_simple} shows the two-dimensional corner plot for $H_0$, the two cosmological parameters of the MG model $\Xi_0$ and $n$, and the power-law index of the merger rate $\gamma$. In agreement with our previous work~\citep{LIGOScientific:2026uyd} and other previous studies \citep{Mancarella:2021ecn,Leyde:2022orh,Chen:2023wpj}, we find a strong correlation between $\gamma$ and both $H_0$ and $\Xi_0$. These correlations are expected since the MG model affects the relationship between $\DLGW$ and $z$, and therefore the observability of sources as a function of redshift.

For the $\alpha_M$ parametrization, using a wide uniform prior $c_M\sim\text{U}(-10, 10)$, we estimate 
\begin{equation}
c_M = \MGcMSpectralFullPopgwtcsixsixty \, ,
\end{equation}
for which the \ac{GR} value, $c_M=0$, also lies within the 68.3\% \ac{CI}. The right panel of Figure~\ref{fig:mg_cornerplots_simple} shows the results for the $\alpha_M$ parametrization.
Similarly to the $\Xi_0$--$n$ parametrization, we observe a strong correlation between the MG parameter, the Hubble constant and the merger rate slope $\gamma$, but to a greater extent. This is attributed to the fixed time evolution in this parametrisation~\citep{LIGOScientific:2026uyd,LIGOScientific:2025jau} w.r.t. the $\Xi_0$--$n$. 
Both $\Xi_0$ and $c_M$ are positively correlated with $H_0$, with Pearson correlation coefficients \MGxiHzeroCorrelation \, and \MGcmHzeroCorrelation \,, respectively. 

We next compare the constraints on $\gamma$ and $H_0$ to the $\Lambda$CDM case.
The constraints on $\gamma$ are substantially tighter in $\Lambda$CDM, since the additional correlations with the MG parameters broaden its posterior in the MG scenarios. In these scenarios, the inferred $H_0$ also shifts towards higher values, although the results remain statistically consistent with those obtained under $\Lambda$CDM. The inclusion of the MG parameters also slightly broadens the $H_0$ posterior, as expected from their correlations with $H_0$ (see Figure~\ref{fig:mg_cornerplots_simple} and the last column of Table~\ref{tab:H0MGresultsSummary}).
Furthermore, we test the impact of the mass model on these results. While the inferred values of $H_0$ remain broadly consistent across the different mass parametrizations, with shifts in the posterior central values smaller than the typical statistical uncertainties, the MG parameters exhibit a greater sensitivity to the assumed mass model, particularly in their posterior central values. 
Adopting \fullpopthreepeak, we find $\Xi_0=\MGxiSpectralFullPopThreePeaksgwtcsixsixty$ and $c_M=\MGcMSpectralFullPopThreePeaksgwtcsixsixty$, while the \bspline model yields $\Xi_0=\MGxiSpectralBsplinegwtcsixsixty$ and $c_M=\MGcMSpectralBsplinegwtcsixsixty$. 
Nevertheless, these variations should be interpreted in light of the broad posterior uncertainties.
While $\Xi_0 = 1$ remains within the 68.3\% \ac{CI} for all mass models, the \ac{GR} value $c_M = 0$ lies outside the 68.3\% \ac{CI} for \fullpopthreepeak and \bspline, but within the 90\% \ac{CI} (Table~\ref{tab:H0MGresultsSummary}). This is only a weak departure from GR, and given that we have examined multiple mass models, the significance is further reduced. We therefore do not interpret it as evidence for a deviation from GR. 

\begin{figure}[t]
    \centering
    \includegraphics[width=\linewidth]{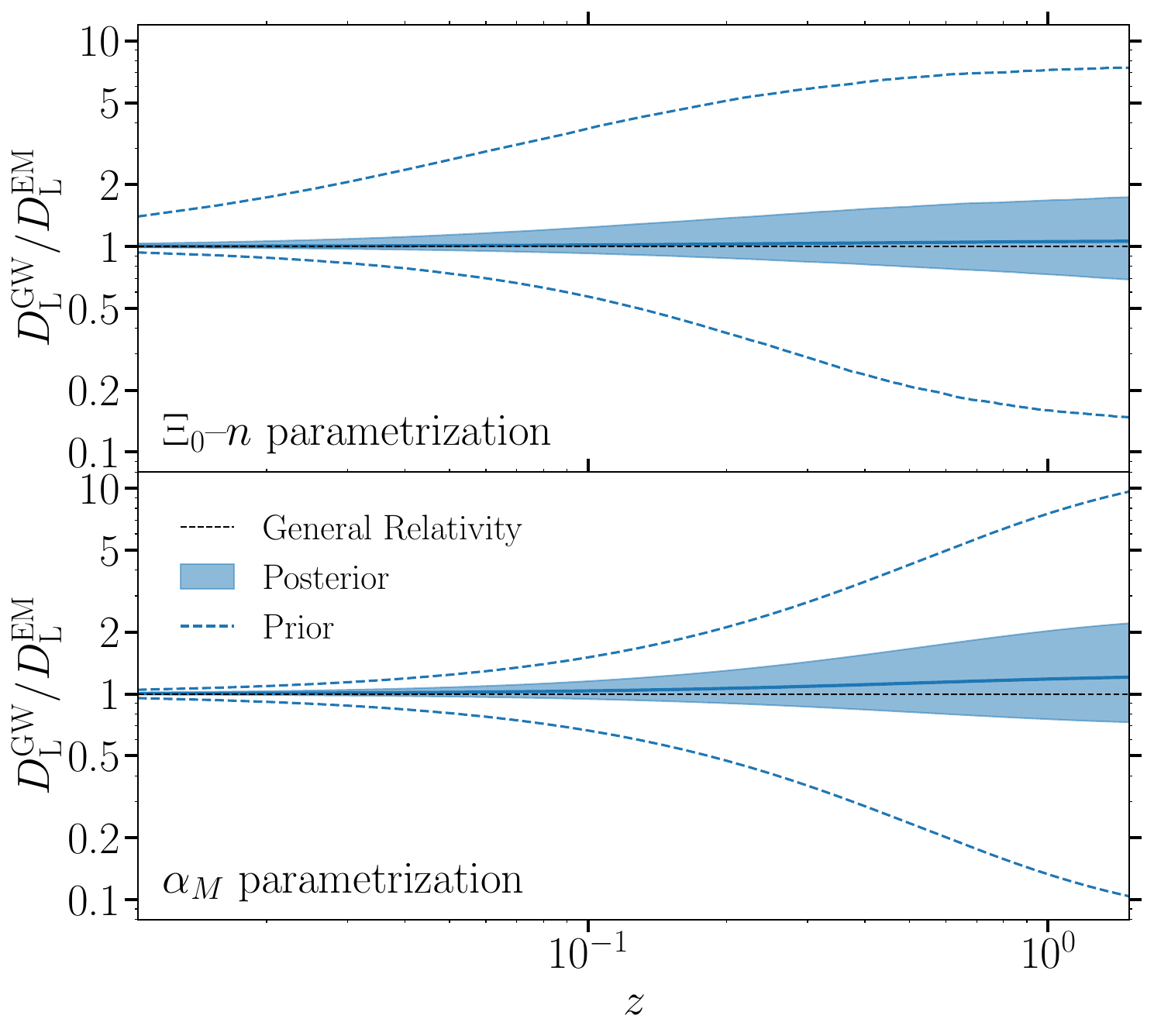}
    \caption{Reconstructed ratio $\DLGW/\DLEM$ as a function of cosmological redshift $z$, for the two MG strongly-parametrized models, $\Xi_0$--$n$ and $\alpha_M$ (top and bottom panel respectively). 
	The blue contours show the 90\% \ac{CI} with median (solid curve) reconstructed from spectral siren analyses with the \fullpop mass model. The black dashed curves show the \ac{GR} prediction and the blue dashed curves represent the 90\% \ac{CI} of the implied prior.}
    \label{fig:dL_z_PPC}
\end{figure}

In Figure~\ref{fig:dL_z_PPC}, we present the reconstructed luminosity distance ratio $\DLGW / \DLEM$ as a function of the cosmological redshift for the $\Xi_0$--$n$ and $\alpha_M$ models.
For each analysis, we display the reconstructed ratio derived from their respective posterior distributions as well as the \ac{GR} limit ($D_{\rm L}^{\rm GW}/D_{\rm L}^{\rm EM}=1$) shown as a black dashed line; the $90\%$ prior contour is also displayed for comparison.
In accordance with the measured values discussed previously, the luminosity distance ratio across redshifts is consistent with GR.  
While the overall uncertainty increases with redshift -- due to a lack of distant GW candidates ($z>1.5$) -- the asymmetry of the contours around $D_{\rm L}^{\rm GW}/D_{\rm L}^{\rm EM}=1$ is partially inherited from the asymmetry of the marginalized posteriors on $\Xi_0$ and $c_M$ visible in Figure~\ref{fig:mg_cornerplots_simple} and by the prior choices on the said MG parameters (see Appendix~\ref{subsec:MG_prior_systematics} for more details about prior effects).

\section{Discussion}
\label{sec:discussion}

\subsection{Comparison with previous results}
\label{subsec:comparison_previous_results}
Turning to the Hubble tension and our flat-$\Lambda$CDM analyses shown in Figure~\ref{fig:h0_summary_plot}, all our results remain statistically consistent with the values reported by both the Planck~\citep{Planck:2015fie,Planck:2018vyg} and SH0ES~\citep{Riess:2020fzl,Riess:2021jrx} collaborations at the 68.3\%\,\ac{CI}. Our new baseline spectral siren measurement yields a \HzeroImprovementspectralsixtyfromgwtcfive{} improvement with respect to~\citet{LIGOScientific:2026uyd}, driven by the increased number of events. With our best standard siren result using galaxy catalogs, we find an \HzeroImprovementCombinedsixtyfromgwtcfivedes{} improvement with respect to the GWTC-5.0 result when using the \des catalog. 
For comparison, the \gladep (\delve) dark siren constraint shows an improvement of \HzeroImprovementCombinedsixtyfromgwtcfivegladep{} (\HzeroImprovementCombinedsixtyfromgwtcfivedelve{}) respectively with respect to \gwtcfive standard sirens.

Beyond standard cosmology, our data also probe MG through its effects on GW propagation.
Compared to GWTC-5.0~\citep{LIGOScientific:2025jau,LIGOScientific:2026uyd}, we adopt wider priors on the MG parameters of both models (see Table~\ref{tab:prior_cosmo}), now symmetric around GR.
Despite this more conservative choice, the constraint on $\Xi_0$ improves by $\ImprovementXizerowidesixtysix$ relative to GWTC-5.0.
Similarly, the constraint on $c_M$ improves by $\ImprovementcMwidesixtysix$.

Our results can also be compared with those from LSS and CMB observations, assuming that the running of the effective Planck mass, parametrized by $\alpha_M$, arises from a scalar degree of freedom within the \ac{EFT} of dark energy framework. Unlike our propagation-only GW analysis, those studies impose ghost- and gradient-stability conditions on scalar perturbations, which can restrict the allowed parameter space~\citep{Noller:2018wyv,Baker:2020apq}. Moreover, most LSS studies adopt $\alpha_M(z)=c_M^{\rm LSS}\Omega_{\rm DE}(z)$, so that, for a common $\Lambda$CDM background, our coefficient satisfies $c_M=\Omega_\Lambda c_M^{\rm LSS}$ (see Appendix~\ref{app:cM} for more details). Constraints have recently improved progressively thanks to the Dark Energy Spectroscopic Instrument (DESI) clustering measurements, galaxy--CMB integrated Sachs–Wolfe correlations, CMB lensing, and complementary weak-lensing and structure-growth observables~\citep{Ishak:2024jhs,Seraille:2024beb,Chudaykin:2025gdn,Shah:2026etz,Li:2026sbr}. Among the most stringent results, \citet{Lu:2025sjg} combine BOSS full-shape clustering, DESI galaxy correlations, Planck CMB and lensing, DESI DR2 BAO, and supernovae, obtaining $c_M^{\rm LSS}=0.25^{+0.25}_{-0.43}$ (68.3\% \ac{CI}) for a $\Lambda$CDM background, marginalizing over braiding. This constraint is \LSSComparecMwidesixtysix more precise than the current GW one, although the GW-based measurement has different systematics and no scalar-sector stability priors entering the cosmological perturbation analyses.

\subsection{Weakly- vs strongly-modeled mass models}
\label{subsec:discussion_weak_models}
Standard siren constraints have been shown to be sensitive to the shape of the assumed source mass distribution, and therefore to the choice of model and priors imposed on its hyperparameters. With respect to previous analyses~\citep{LIGOScientific:2021aug,KAGRA:2021duu,LIGOScientific:2025jau,LIGOScientific:2026uyd}, we adapted some of our priors (Tables~\ref{tab:fullpop} and~\ref{tab:fullpopthreepeak}) based on their findings to avoid prior-induced effects~\citep{Gennari:2025nho}, and included a weakly-modeled mass distribution, the \bspline; which is more flexible than the \fullpop and \fullpopthreepeak models. Although \bspline models have been tested in previous population studies \citep{LIGOScientific:2025pvj,LIGOScientific:2026ctl}, for the first time we include it in an LVK cosmology analysis.
Since all our analyses use the same dataset, their constraints on the Hubble constant can easily be compared. We find that they all recover similar marginal posteriors (cf.~Table~\ref{tab:H0resultsSummary}), with the \bspline model giving a slightly less precise value. This is expected, as more flexible models typically yield wider constraints. In addition, the reconstructed mass spectra show that the most prominent feature, the $10\,M_{\odot}$ peak, is broader in both the primary and secondary mass with this model, and therefore carries less cosmological information; see Appendix~\ref{app:mass-spectrum}.
The rest of the mass spectrum is well recovered by the \bspline model and is in good agreement with the other two, strongly-modeled, ones. The inferred mass spectra are also in agreement with the latest LVK population analysis~\citep{GWTC:AstroDist}.

One current limitation of this model is related to the number of splines used for the reconstruction, as well as the prior assigned to the knot locations. For the baseline analysis, we use a total of twelve splines, which appears insufficient to fit sharp features such as the $10\,M_{\odot}$ peak. Increasing the number of splines can mitigate this issue, but also leads to the appearance of spurious features in regions sparsely populated with events (see bottom panel of Figure~\ref{fig:bspline_node_systematics}). Future cosmology works should explore a more sophisticated smoothing prior that introduces some dependence between neighboring knots to avoid overfitting~\citep{Payne:2022xan,LIGOScientific:2025pvj,LIGOScientific:2026ctl}, or adopt approaches that let the data determine the number and positioning of basis components~\citep{DeRenzis:2026hcp}. For the baseline \bspline result, we therefore chose a number of splines that prevent strong overfitting, at the expense of a broader reconstruction of the narrowest features. The broader peak reconstruction also explains the BF associated with the \bspline model, disfavoring it over the strongly-modeled ones. 

We also explore a configuration with fixed positions of the knots upon which splines are constructed, which yields a stiffer model than our fiducial configuration in which the knot positions vary (see dotted lines of Figure~\ref{fig:bspline_node_systematics}). 
With the same number of splines, the $H_0$ posterior is inconsistent with respect to the free-knot configuration, as the inferred locations of the mass features correlating with the cosmology are shifted.
In particular, the $H_0$ posterior median with fixed-knots lies outside the 68.3\% but within the 90\% \ac{CI} of the free-knot result, highlighting the sensitivity of the inference to the spline configuration. 
Increasing the number of splines for the fixed-knot configuration brings back the $H_0$ posterior closer to the values found with the other ones, compensating the fixed position with sheer number of basis functions. 
Instead, for the free-knot configuration, the $H_0$ posterior slightly departs from the values found with the other models, including the results with a lower number of free knots. These results highlight that overfitting has a significant impact on the cosmological inference, owing to the important degeneracy between $H_0$ and features in the mass models. For the reasons discussed above, a dedicated smoothing prior would be needed to avoid overfitting when increasing the number of knots and to ensure robust results. We refer the reader to \cite{GWTC:AstroDist} for a detailed discussion about the use of weakly-modeled population models.

While all of our mass models find similar mass distributions and cosmology, the \bspline and \fullpopthreepeak results support the presence of a high-mass feature around $60\,M_{\odot}$; more visible in the primary mass. This feature is not new: it has been reported in several works as a peak, a knee, or a change of slope~\citep{MaganaHernandez:2024qkz,Pierra:2026hbh,Wang_2026,Tiwari_2026,DeRenzis:2026hcp,Mould2026}, and we refer the reader to the \gwtcsix population study for a more detailed discussion \citep{GWTC:AstroDist}.
The improvement on the $H_0$ posterior found with the \fullpopthreepeak model is due to this extra high-mass scale, which correlates with the cosmology, in agreement with \citet{Pierra:2026hbh,LIGOScientific:2026uyd}.

Finally, we do not model any redshift evolution of the mass distribution, since current data do not robustly support it~\citep{GWTC:AstroDist}. 
Unmodeled evolution of mass features can bias cosmological inference~\citep{Mukherjee_2022,Pierra:2023deu,Agarwal:2024hld,Roy:2024oxh}, but \citet{Agapito:2026kak} found that $H_0$ constraints at current sensitivity are robust to smooth evolution of the main BBH mass-spectrum features. 
This assumption may need to be relaxed as detector sensitivity and redshift reach improve, and future studies should test for such effects in standard sirens cosmology, to disentangle it from cosmological effects~\citep{Ezquiaga:2022zkx,Chen:2024gdn,Mali:2024wpq}.

\subsection{Galaxy catalog systematics}
\label{subsec:discussion_galaxy_cat}
While we consider both luminosity-weighted and uniformly-weighted schemes for potential host galaxies, we favor the luminosity-weighted scheme over uniform weights. 
As the understanding of host galaxy tracers are an active field of research \citep{Neijssel:2019irh,Adhikari:2020wpn,Santoliquido:2020axb,Broekgaarden:2021efa,Rauf:2023oiy,Srinivasan:2023vaa,Hanselman:2024hqy,Li:2025hrh,Perna:2024lod}, the probability of a galaxy hosting a \ac{CBC} is expected to roughly scale with its stellar mass, and its luminosity by proxy \citep{OShaughnessy:2016nny,Artale:2019doq,Gray:2019ksv,Vijaykumar:2023bgs}. 
The BFs from our analysis do show a slight preference ($\mathrm{log}_{10}\mathcal{B}\lesssim 0.2$) for the uniformly-weighted model, but not enough to distinguish between the weighting models (see Table~\ref{tab:bayes_factors}). 
Marginalizing over the luminosity-weighting parameter would constitute a more robust approach; recent work~\citep{Gray:2026loe,Agapito:2026pbb} showed that this possibility can be included in dark siren pipelines.
The exact correlation between LOS redshift prior choices for catalogs and their resulting evidences is complex and not yet fully understood, especially when convolved with different mass and spin models.

Our dark siren results show a small but consistent improvement in precision over spectral sirens for all galaxy catalogs considered. Compared to the spectral siren result using the \preferredmassmodelgwtcsix mass model, \gladep provides a \HzeroImprovementGladePepsOneSpectral improvement, \des provides a \HzeroImprovementDESEmptyfiducialSpectral improvement, and \delve provides a \HzeroImprovementDELVEAndEmptyfiducialSpectral improvement. These results suggest that the information gained from galaxy catalogs is still subdominant to spectral siren constraints, although the precision gain relative to spectral sirens has increased compared to~\citep{LIGOScientific:2026uyd} due to the addition of well-localized candidates in \gwtcsix. Improvements to the \ac{GW} detector sensitivity will sharpen the distance precision and future spectroscopic surveys will improve the galaxy redshift precision, both of which will have a non-negligible impact on the constraint from galaxy catalog dark sirens \citep{Borghi:2023opd,Cross-Parkin:2025xwf}

Our galaxy catalogs have different optical filters and unique systematic considerations (see Appendix~\ref{app:galaxy_catalogs}). We model the expected number density with a redshift-independent Schechter function and assume that missing galaxies are uniformly distributed in comoving volume and isotropically in sky position. While the latter is the most conservative choice, viable alternative assumptions include having them trace the distribution of cataloged galaxies~\citep{Finke:2021aom} or follow prior knowledge of LSS~\citep{Dalang:2023ehp, Leyde:2024tov, Dalang:2024gfk, Leyde:2025rzk}. With deeper catalogs such as \delve and \des, redshift evolution of the Schechter function may have an effect on the expected number of galaxies; although we do not model this effect in this analysis, and other studies have found that modeling an evolving luminosity function does not measurably affect the result \citep{MacBride:2026ufy}.

Furthermore, in this work, we model the uncertainty on galaxy redshift using a Gaussian distribution, which is often not representative of the true redshift probability density function (PDF) of each galaxy. More comprehensive approaches, such as the use of full photo-$z$ PDFs, have been explored in the literature \citep{DES:2020nay,Bom:2024afj,Alfradique:2023giv,Alfradique:2026dsq}. 
Redshift uncertainties can propagate into derived quantities, such as K-corrections and absolute luminosities. \citet{Turski:2023lxq} investigated two common error models (Gaussian and modified Lorentzian) and found that, under current levels of uncertainty, the choice of redshift error model does not significantly affect constraints on the Hubble constant. Nonetheless, this conclusion may not hold as future galaxy catalogs become more complete and systematic uncertainties are reduced, potentially making the choice of redshift uncertainty model more consequential.

Additionally, each catalog presents unique assumptions and challenges which have a large effect on the resulting measurement. \gladep is a combination of independent catalogs from different instruments and incongruent magnitude limits, mixing photometric and spectroscopic redshifts. The effect of combining catalogs in this way is not yet fully understood. Further issues can arise if the galaxy catalog deviates from the given Schechter function parametrization, which can be caused by, for example, residual stellar contamination.

\textsc{DES}, while it avoids many of the above issues by consisting of a single photometric catalog, does show overdensities in the redshift distribution of galaxies which are persistent across the entire footprint. While some of these features can be explained by real astrophysical clustering and overdensities \citep{McMahon:2026nhi}, they may also originate from biased photometric redshift estimation which may project spurious features across the entire galaxy distribution. This effect will be mitigated in the future with better photometric observations across more filters and wavelengths. \textsc{DELVE}, as a direct extension to \textsc{DES}, is in addition to these effects prone to having different redshift bias functions for different regions of the catalog \citep{MacBride:2026ufy}. This region-dependent bias is driven by inhomogeneous depths, which propagate to photometric precision and redshift features. This is a contributing factor to the poor performance of \textsc{DELVE} compared to \textsc{DES}, despite the addition of well-localized sources in \gwtcsix that are in the \textsc{DELVE} footprint but not in \textsc{DES}.

\subsection{Considerations on spin modeling effects}
\label{subsec:discussion_spins}
For the first time in an LVK cosmology analysis, we explore a wide variety of spin parametrizations and their impact on standard siren cosmological inference, ranging from a simple uncorrelated model to more complex ones designed to capture correlations with the mass, the mass ratio, or the redshift.

We find that the most favored model, Transition Gaussian, is also the one giving the tightest $H_0$ constraint (see Figure~\ref{fig:H0 lumi weights and mass models} and Table~\ref{tab:bayes_factors}) of $H_0 = \HzeroLambdaCDMSpectralFullPopTransitionGaussgwtcsixsixty \, \Hunit$. This improvement  of $\HzeroImprovementSpinTransAndUniformFullpopSpectral$ with respect to our baseline spectral sirens arises from an additional scale in the spin distribution, which adds to the features already present in the mass distribution. This scale is set by the parameter $m_{\rm t}$, the mass at which the spin magnitude distribution transitions from the first Gaussian component to the second. With current data, the first component favors nearly non-spinning objects ($\chi < 0.1$), and the distribution transitions rapidly at $m_{\rm t}=51.4^{+6.1}_{-4.5}\,M_\odot$ to a second component with higher spins, peaking at $\chi=0.6^{+0.2}_{-0.3}$. We also find that the fraction of mergers in the high-spin component at low masses is about $10\%$ and is inconsistent with zero.
This transition in the spin distribution is anti-correlated with $H_0$, similarly to mass features. Although, as the spin transition occurs at a different mass range, it acts as a new scale and improves the constraining power of the method.
\textbf{When combined with the posterior of GW170817, this gives $H_0 = \HzeroSpinBrightsixtygwtcsix \, \Hunit$, the most precise estimate of the Hubble constant in this work.}

For the Linear spin models, the inclusion of a correlation between the effective inspiral spin and either the mass ratio or the redshift has some impact on the Hubble constant estimate compared to a non-evolving spin result (see Figure~\ref{fig:H0 lumi weights and mass models}), and both models are disfavored by the BFs. 
Unlike the Transition Gaussian model, which improves the $H_0$ constraint via a new spin scale related to the mass, the two Linear models only display weak correlations between the evolving width of the effective inspiral spin distribution and the Hubble constant. 
In both cases, we find that the Linear spin models results are in agreement with the results of \citet{Callister:2021fpo,Biscoveanu:2022qac,Heinzel2023,LIGOScientific:2025pvj,LIGOScientific:2026ctl, GWTC:AstroDist}. These correlations are still mild and are subdominant compared to the features in the mass distribution, which explains their negligible impact on the cosmological inference, but they persist when the cosmological parameters are left free~\citep{GWTC:AstroDist}. 

\subsection{Considerations on modified gravity}
\label{subsec:discussion_MG}
In general, the discussions made in previous paragraphs also apply to MG. In particular, the potential redshift evolution of mass features discussed above may be significant due to the redshift dependence of modified \ac{GW} propagation; and dedicated studies could be beneficial to quantify this impact.

A specific issue for MG is the dependence of the results on the choice of parametrization.
To assess the constraining power of the different parametrizations, we compare the inferred precision on the distance ratio $\DLGW/\DLEM(z)$ as a function of redshift. At $z=0.01$, the 68.3\% uncertainties obtained with the $\Xi_0$--$n$ and $\alpha_M$ parametrizations are \MGxiDgwPrecisionSixtySixAtPointZeroOne \, and \MGcmDgwPrecisionSixtySixAtPointZeroOne, respectively. These increase to \MGxiDgwPrecisionSixtySixAtPointOne \,  and \MGcmDgwPrecisionSixtySixAtPointOne \, at $z=0.1$, and to \MGxiDgwPrecisionSixtySixAtOne \,  and \MGcmDgwPrecisionSixtySixAtOne \, at $z=1$. Thus, the $c_M$ parametrization yields tighter constraints at low redshift, whereas $\Xi_0$--$n$ is more informative at higher redshift. However, these differences partly reflect the assumed functional forms and priors, rather than solely the information provided by the data (see prior in Figure~\ref{fig:dL_z_PPC}).

To quantify the information gain, we also measure the prior-to-posterior contraction directly in distance-ratio--redshift space, following~\cite{Mancarella:2026tjm}. We sample the redshift interval in 100 linearly-spaced redshift bins.
In each redshift bin, we compute the width of the central 68.3\% interval of the bin-averaged $\ln[\DLGW/\DLEM(z)]$ for both prior and posterior samples. We then define the overall contraction as the ratio of the root-mean-square of the prior interval widths to that of the posterior widths, evaluated across redshift bins. Integrating up to redshift $z=1.5$, the resulting contraction factors are \MGxiContractionRatioSixtySix\ for $\Xi_0$--$n$ and \MGcmContractionRatioSixtySix\ for $c_M$.
To further assess how this quantity varies with redshift, we calculate the contraction ratios at $z=0.01$, $z=0.1$, and $z=1$. For $\Xi_0$--$n$, we find \MGxiContractionRatioSixtySixAtPointZeroOne \,, \MGxiContractionRatioSixtySixAtPointOne \, and \MGxiContractionRatioSixtySixAtOne, respectively. This shows that the data is more constraining at low redshift. For $c_M$, as the distance ratio is constructed from a single free parameter, the contraction ratio is the same for all redshifts. 

We also map the constraint on $c_M$ into a corresponding constraint on $\Xi_0$ at our fiducial value of $\Omega_{\rm m,0}$, using a known correspondence between the two~\citep{LISACosmologyWorkingGroup:2019mwx,Baker:2020apq,Mancarella:2021ecn}; see Appendix~\ref{app:MG} for details. We account for a different prior choice with appropriate posterior re-weighting, and average over 100 realizations to reduce sampling fluctuations; see~\citep{LIGOScientific:2026uyd} for details. 
We obtain $\Xi_0=\MGxiMappingSixtySixReweighted$. This is consistent with the direct $\Xi_0$--$n$ analysis, although with larger uncertainties, particularly in the upper tail of the posterior. The difference can be attributed to the distinct redshift evolution allowed by the two parametrizations: while the $\alpha_M$ ansatz fixes the evolution of the distance ratio, $\Xi_0$--$n$ marginalizes over the additional shape parameter $n$. In the former case, the resulting stronger correlation between $c_M$ and the low-redshift merger-rate evolution parameter $\gamma$ contributes to the broader marginal posterior on the equivalent $\Xi_0$.

The $\Xi_0-n$ parametrization covers a large space of luminal MG theories~\citep{LISACosmologyWorkingGroup:2019mwx}; moreover, for fixed $\Omega_{\rm m,0}$, a suitable choice of $n$ can closely approximate the distance-ratio evolution predicted by the $\alpha_M$ ansatz~\citep{LISACosmologyWorkingGroup:2019mwx,Baker:2020apq,Mancarella:2021ecn} (see Appendix~\ref{app:MG} for details). Still, neither parametrization captures \emph{arbitrary} deviations from GR.
More flexible or model-independent reconstructions of the distance ratio can provide valuable complementary tests of the robustness of modified-propagation constraints; recently, \citep{Colangeli:2026kbi,Mancarella:2026tjm} introduced flexible reconstructions of the distance ratio, finding no deviations from GR with the GWTC-5.0 catalog.

Finally, our baseline analysis fixes $\Omega_{\rm m,0}$ to the value inferred from Planck observations assuming flat-$\Lambda$CDM~\citep{Planck:2015fie}. In a fully consistent Horndeski framework, $\alpha_M$ also affects cosmological perturbations and CMB observables, potentially altering the inferred cosmological parameters. Fixing $\Omega_{\rm m,0}$ may therefore introduce a bias in our constraints on $c_M$, although we expect this effect to be subdominant given their current statistical uncertainties. A self-consistent joint analysis of GW and CMB observations is beyond the scope of this work~\citep{Lagos:2019kds}.

Imposing a narrower prior on $H_0$ can yield a more precise constraint on $\Xi_0$ and $c_M$. While this choice of narrower prior was considered in previous LVK work~\citep{LIGOScientific:2025jau,LIGOScientific:2026uyd}, we restrict these analyses to the more conservative choice of a wide prior on $H_0$.

\section{Conclusions}
\label{sec:conclusion}
We have presented our newest cosmological constraints obtained from the \gwtcsix catalog of \ac{GW} events identified by the \ac{LVK} detectors. 
Our headline result is the updated bound on the Hubble constant, $H_0 = \HzeroHeadlinesixtygwtcsix \,\Hunit$, obtained by combining \NbrCBCtotgwtcsixNOBRIGHT{} \ac{GW} dark sirens with the bright siren GW170817.
This result uses the \fullpop mass model and redshift priors constructed from the \des galaxy catalog, with the \ac{GW} host probability proportional to the galaxy luminosity. All the $H_0$ values obtained with the various data sets, model assumptions and galaxy catalogs are summarized in Table~\ref{tab:H0resultsSummary}.
Compared to \gwtcfive, the dark siren result of \gwtcsix{} has a $\HzeroImprovementdarksixtyfromgwtcfive$ smaller $68.3\%$ credible interval width, with the addition of 67 \ac{GW} candidates to our data set (\NbrCBCgwtcsix{} from the O4c observing run).

With \gwtcsix, the galaxy catalog information now yields a significant gain in the inference of $H_0$. Going from the spectral siren analysis to the dark siren analysis tightens the constraint by $\HzeroImprovementDESEmptyfiducialSpectral$ with \des, by $\HzeroImprovementGladePepsOneSpectral$ with \gladep, and by $\HzeroImprovementDELVEAndEmptyfiducialSpectral$ with \delve, the new catalog built from the DECam Local Volume Exploration Survey, which extends the sky coverage. This is the first time that the galaxy catalog contributes a significant improvement on top of the spectral siren information. The data also favors luminosity-weighted host probabilities ($\epsilon=1$), with which the catalog gain appears; without them, the spectral and dark siren constraints are similar.
Although \gladep gives the largest gain, the BFs prefer \des, which we therefore keep as our baseline catalog. The smaller gain with \delve, despite its larger area, may be due to the heterogeneous depth and photometric-redshift quality of the footprint outside DES \citep{MacBride:2026ufy}. The resulting $H_0$ posteriors nevertheless agree across the three catalogs, which suggests that survey area alone does not guarantee a better constraint: depth, completeness, and photometric quality matter at least as much. This is encouraging for upcoming galaxy surveys and for the larger \ac{GW} catalogs of future observing runs, where the catalog contribution is expected to grow as the photometric uniformity, and by extension, the redshift precision, will become a better controlled systematic.

The standard siren results are sensitive to the population model adopted for the \ac{CBC} mass distribution. For the first time in this series of analyses, we use only multi-population mass models, \fullpop and \fullpopthreepeak, and compare them with the weakly-modeled \bspline. While the \bspline yields a broader $H_0$ posterior, the inferred populations are consistent across the different mass models.
Beyond the mass distribution, we also explore a wide variety of spin models. For the first time, we find that the data strongly prefer a transition in the spin magnitude distribution at a mass of $m_{\rm t}=51.4^{+6.1}_{-4.5}\,M_\odot$, which yields $H_0 = \HzeroLambdaCDMSpectralFullPopTransitionGaussgwtcsixsixty \,\Hunit$, corresponding to an improvement of $\HzeroImprovementSpinTransAndUniformFullpopSpectral$ with respect to the baseline spectral sirens. In contrast, correlations between the effective inspiral spin and either the mass ratio or the redshift are only weakly correlated with the cosmology, and lead to at most a marginal improvement on $H_0$. Our results show that spin information can help cosmological inference, and we encourage including spin models more systematically in future standard siren analyses.

Besides placing constraints on the Hubble constant for a flat-$\Lambda$CDM Universe, we have presented bounds on strongly parametrized deviations from \ac{GR} affecting the \ac{GW} luminosity distance. A summary of these constraints is given in Table~\ref{tab:H0MGresultsSummary}.
Using two commonly employed parametrizations, we obtain the spectral siren bounds $\Xi_0 = \MGxiSpectralFullPopgwtcsixsixty$, $n = \MGnSpectralFullPopgwtcsixsixty$ and $c_M = \MGcMSpectralFullPopgwtcsixsixty$, where the \ac{GR} limit is recovered for $\Xi_0=1$ and $c_M=0$, respectively. 
Hence, our results show no evidence for deviations from \ac{GR} on cosmological distance scales, and including galaxy catalog information does not significantly improve the constraints compared to the spectral siren analysis alone.

While not on an equal footing with LSS and CMB constraints (for parameters where these are available), this work demonstrates the potential of \ac{LVK} events to act as an independent probe of cosmological MG.
The improved constraining power achieved in this work relative to previous observing runs is also relevant for combinations with other cosmological probes such as weak lensing, which can constrain $\Lambda$CDM parameters beyond $H_0$ \citep{DES:Multiprobe_2026, Multiprobe:Andrade}. 
Across different choices of galaxy catalogs, mass models, and spin models, our cosmological constraints remain mutually consistent, demonstrating the robustness of our results. However, given the current sample of \ac{GW} events, these constraints do not yet resolve the Hubble tension.

The next few years will see data releases from Stage IV galaxy surveys, including the Dark Energy Spectroscopic Instrument~\citep{DESI:2016fyo}, the 4–metre Multi-Object Spectroscopic Telescope~\citep{2019Msngr.175....3D}, Euclid~\citep{EUCLID:2011zbd,Euclid:2024yrr}, the Nancy Grace Roman Space Telescope~\citep{Spergel:2015sza} and the Vera Rubin Observatory~\citep{LSST:2008ijt}.
Data from these \ac{EM} campaigns are expected to strengthen the galaxy catalog component of the dark siren method. Forecasts show that combining a spectroscopic galaxy catalog with the $\sim100$ highest-\ac{SNR} mergers observed by a network of more than three detectors at O5 sensitivity could constrain $H_0$ to the percent level, even when the catalog contains only half of the potential host galaxies within the \ac{GW} detection volume~\citep{Borghi:2023opd,Borghi:2025pav,ET:2025xjr}. Wide-field spectroscopic surveys such as the Wide Field Spectroscopic Telescope~\citep{WST:2024rai} and Spec-S5~\citep{Spec-S5:2025uom} could provide the galaxy redshifts needed to reach this precision once a detector network of comparable sensitivity becomes operational. However, these forecasts are optimistic, as the assumed detector network is not part of the current LVK observing plans~\citep{GWTC:ObsScenario}.

Future runs of the \ac{LVK} detectors are expected to yield further bright siren detections, although these will remain rare. As their number grows, particularly for BNS mergers with \ac{EM} counterparts, a joint \ac{GW}-\ac{EM} hierarchical inference will become necessary to properly combine bright and dark sirens~\citep{Colombo:2026xkj}, including modeling of  \ac{EM} selection effects~\citep{Chen:2023dgw,Mancarella:2024qle}. For now, since GW170817 remains our only bright siren, we combine its posterior with the dark siren results a posteriori, a choice that \cite{LIGOScientific:2025jau} verified introduces no bias in the inferred mass spectrum. Such future events would likely boost the constraining power of \ac{GW} measurements of $H_0$.

Starting in mid January 2027, a six-month intermediate observing run named IR1 will begin, expected to deliver more \ac{GW} candidates ahead of a longer pre-O5 period for commissioning and hardware installations~\citep{GWTC:ObsScenario,GWTC:Introduction}. During this period, the two LIGO detectors will observe alongside Virgo, and KAGRA depending on its status. This future run may yield further bright sirens, but these remain rare. Regardless, the spectral and dark sirens now provide steady progress towards precision \ac{GW} cosmology.

\emph{Data Availability:} 
All strain data analyzed as part of GWTC–6.0 are publicly available through \ac{GWOSC}.
The details of this data release and information about the digital version of the GWTC–6.0 are described in \citet{OpenData}.
The data products generated by the methods described within this work are available from Zenodo~\citep{lvk_cosmo_data_release_gwtc6}.

\section*{Acknowledgements}
This material is based upon work supported by NSF's LIGO Laboratory, which is a
major facility fully funded by the National Science Foundation.
The authors also gratefully acknowledge the support of
the Science and Technology Facilities Council (STFC) of the
United Kingdom, the Max-Planck-Society (MPS), and the State of
Niedersachsen/Germany for support of the construction of Advanced LIGO 
and construction and operation of the GEO\,600 detector. 
Additional support for Advanced LIGO was provided by the Australian Research Council.
The authors gratefully acknowledge the Italian Istituto Nazionale di Fisica Nucleare (INFN),  
the French Centre National de la Recherche Scientifique (CNRS) and
the Netherlands Organization for Scientific Research (NWO)
for the construction and operation of the Virgo detector
and the creation and support  of the EGO consortium. 
The authors also gratefully acknowledge research support from these agencies as well as by 
the Council of Scientific and Industrial Research of India, 
the Department of Science and Technology, India,
the Science \& Engineering Research Board (SERB), India,
the Ministry of Human Resource Development, India,
the Spanish Agencia Estatal de Investigaci\'on (AEI),
the Spanish Ministerio de Ciencia, Innovaci\'on y Universidades,
the European Union NextGenerationEU/PRTR (PRTR-C17.I1),
the ICSC - Centro Nazionale di Ricerca in High Performance Computing, Big Data
and Quantum Computing, funded by the European Union NextGenerationEU,
the Comunitat Auton\`oma de les Illes Balears through the Conselleria d'Educaci\'o i Universitats,
the Conselleria d'Innovaci\'o, Universitats, Ci\`encia i Societat Digital de la Generalitat Valenciana and
the CERCA Programme Generalitat de Catalunya, Spain,
the Polish National Agency for Academic Exchange,
the National Science Centre of Poland and the European Union - European Regional
Development Fund;
the Foundation for Polish Science (FNP),
the Polish Ministry of Science and Higher Education,
the Swiss National Science Foundation (SNSF),
the Russian Science Foundation,
the European Commission,
the European Social Funds (ESF),
the European Regional Development Funds (ERDF),
the Royal Society, 
the Scottish Funding Council, 
the Scottish Universities Physics Alliance, 
the Hungarian Scientific Research Fund (OTKA),
the French Lyon Institute of Origins (LIO),
the Belgian Fonds de la Recherche Scientifique (FRS-FNRS), 
Actions de Recherche Concert\'ees (ARC) and
Fonds Wetenschappelijk Onderzoek - Vlaanderen (FWO), Belgium,
the Paris \^{I}le-de-France Region, 
the National Research, Development and Innovation Office of Hungary (NKFIH), 
the National Research Foundation of Korea,
the Natural Sciences and Engineering Research Council of Canada (NSERC),
the Canadian Foundation for Innovation (CFI),
the Brazilian Ministry of Science, Technology, and Innovations,
the International Center for Theoretical Physics South American Institute for Fundamental Research (ICTP-SAIFR), 
the Research Grants Council of Hong Kong,
the National Natural Science Foundation of China (NSFC),
the Israel Science Foundation (ISF),
the US-Israel Binational Science Fund (BSF),
the Leverhulme Trust, 
the Research Corporation,
the National Science and Technology Council (NSTC), Taiwan,
the United States Department of Energy,
and
the Kavli Foundation.
The authors gratefully acknowledge the support of the NSF, STFC, INFN and CNRS for provision of computational resources.

This work was supported by MEXT,
the JSPS Leading-edge Research Infrastructure Program,
JSPS Grant-in-Aid for Specially Promoted Research 26000005,
JSPS Grant-in-Aid for Scientific Research on Innovative Areas 2402: 24103006,
24103005, and 2905: JP17H06358, JP17H06361 and JP17H06364,
JSPS Core-to-Core Program A.\ Advanced Research Networks,
JSPS Grants-in-Aid for Scientific Research (S) 17H06133, 20H05639 and 26K21721,
JSPS Grant-in-Aid for Transformative Research Areas (A) 26A204: JP26H00407,
the joint research program of the Institute for Cosmic Ray Research,
University of Tokyo,
the National Research Foundation (NRF),
the Computing Infrastructure Project of the Global Science experimental Data hub
Center (GSDC) at KISTI,
the Korea Astronomy and Space Science Institute (KASI),
the Ministry of Science and ICT (MSIT) in Korea,
Academia Sinica (AS),
the AS Grid Center (ASGC) and the National Science and Technology Council (NSTC)
in Taiwan under grants including the Science Vanguard Research Program,
the Advanced Technology Center (ATC) of NAOJ, 
the Mechanical Engineering Center of KEK
and Vietnam National Foundation for Science and Technology Development 
(NAFOSTED) 103.01-2025.147.

Additional acknowledgements for support of individual authors may be found in the following document: \\
\texttt{https://dcc.ligo.org/LIGO-M2300033/public}.
For the purpose of open access, the authors have applied a Creative Commons Attribution (CC BY)
license to any Author Accepted Manuscript version arising.
We request that citations to this article use 'A. G. Abac {\it et al.} (LIGO-Virgo-KAGRA Collaboration), ...' or similar phrasing, depending on journal convention.

\software{Calibration of the \ac{LIGO} strain data was performed with \GSTLAL{}-based
calibration software pipeline~\citep{Viets:2017yvy}.
Data-quality products and event-validation results were computed using the
\soft{DMT}{}~\citep{DMTdocumentation}, \soft{DQR}{}~\citep{DQRdocumentation},
\soft{DQSEGDB}{}~\citep{Fisher:2020pnr}, \soft{gwdetchar}{}~\citep{gwdetchar-software},
\soft{hveto}{}~\citep{Smith:2011an}, \soft{iDQ}{}~\citep{Essick:2020qpo},
\soft{Omicron}{}~\citep{Robinet:2020lbf} and
\soft{PythonVirgoTools}{}~\citep{pythonvirgotools} software packages and contributing
software tools.  Analyses in this catalog relied upon the \LALSUITE{} software
library~\citep{lalsuite, Wette:2020air}.  The detection of the signals and subsequent
significance evaluations in this catalog were performed with the
\GSTLAL{}-based inspiral software
pipeline~\citep{Messick:2016aqy,Sachdev:2019vvd,Hanna:2019ezx,Cannon:2020qnf},
with the \MBTA{} pipeline~\citep{Adams:2015ulm,Aubin:2020goo,Allene:2025saz}, and with the
\PYCBC{}~\citep{Usman:2015kfa,Nitz:2017svb,Davies:2020tsx} and the
\CWB{}~\citep{Klimenko:2004qh,Klimenko:2011hz,Klimenko:2015ypf} packages.
Estimates of the noise spectra and glitch models were obtained using
\BAYESWAVE{}~\citep{Cornish:2014kda,Littenberg:2015kpb,Cornish:2020dwh}.
Source-parameter estimation was performed
with the \BILBY{} library~\citep{Ashton:2018jfp,Romero-Shaw:2020owr} using the
\DYNESTY{} nested sampling package~\citep{Speagle:2019ivv}. 
\PESUMMARY{} was used to postprocess and collate parameter-estimation
results~\citep{Hoy:2020vys}.  The various stages of the parameter-estimation
analysis were managed with the \ASIMOV{} library~\citep{Williams:2022pgn}.
Plots were prepared with \MATPLOTLIB{}~\citep{Hunter:2007ouj},
\SEABORN{}~\citep{Waskom:2021psk} and \GWPY{}~\citep{gwpy-software}.
\NUMPY{}~\citep{Harris:2020xlr} and \SCIPY{}~\citep{Virtanen:2019joe} were used
in the preparation of the manuscript.
We made use of the software packages \gwcosmo, see \url{https://git.ligo.org/lscsoft/gwcosmo} and \icarogw, see \url{https://github.com/simone-mastrogiovanni/icarogw}.}

\appendix
\section{Overview Of The Models}\label{app:overview_models}

\subsection{\bspline}
\label{app:bspline}
\begin{figure}[t!]
    \centering
    \includegraphics[width=0.7\columnwidth]{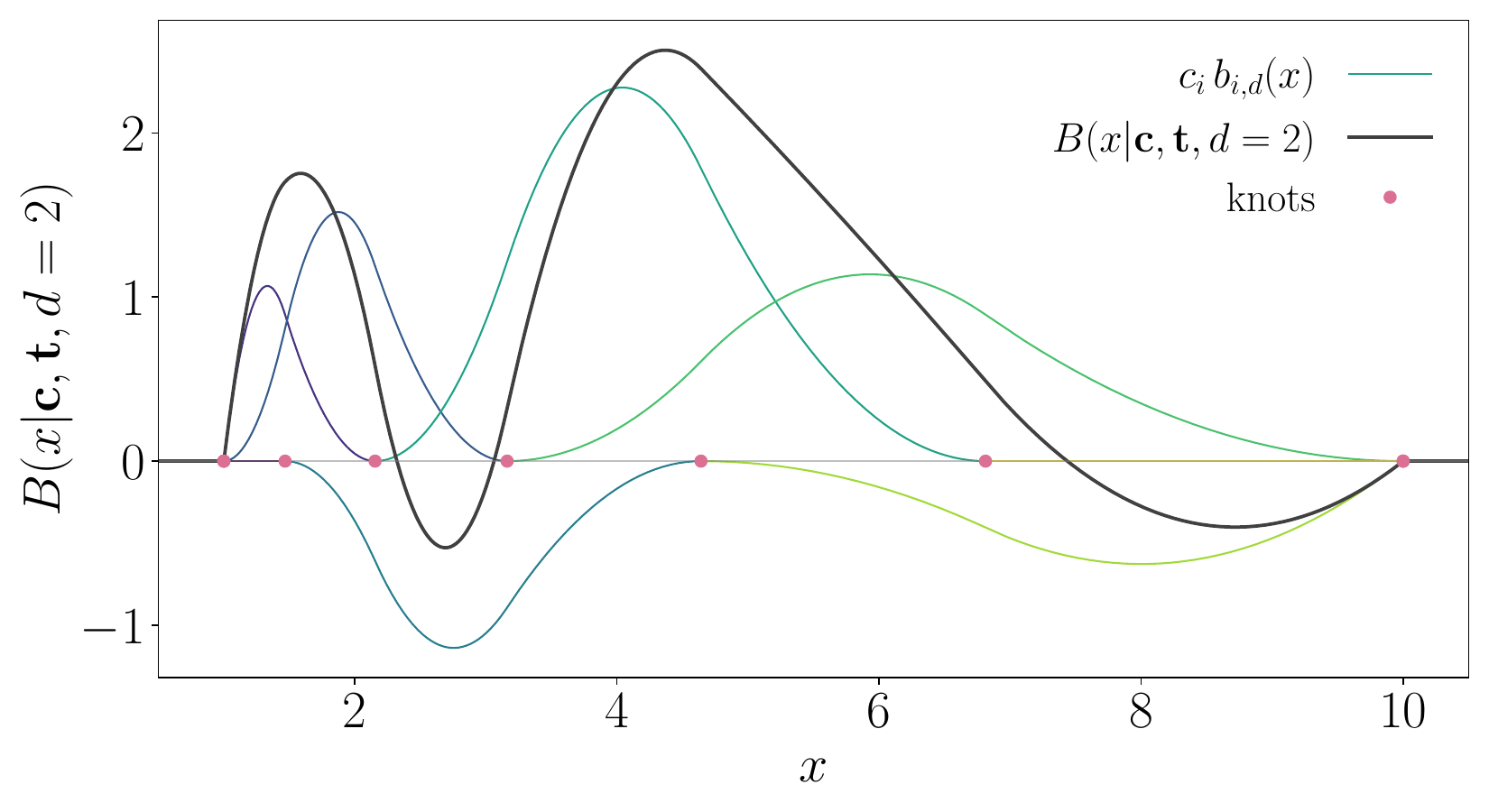}
    \caption{Schematic view of the weakly-modeled \bspline model. The example uses basis polynomials of degree $d=2$ and 9 log-spaced knots in a clamped sequence.}
    \label{fig:bspline_schematic}
\end{figure}

The weakly-parametrized \bspline model is a population mass model used to describe the entire CBC mass spectrum~\citep{Edelman:2021zkw,Edelman:2022ydv,Godfrey:2023oxb,KAGRA:2021duu,LIGOScientific:2025pvj,LIGOScientific:2026ctl}, similar to the \fullpop and \fullpopthreepeak multi-population models. \bspline assumes both mass components are drawn from the same underlying distribution $\pi(m|\PEhyparameter)$, which are then combined using a regular pairing function $f(m_1,m_2|\PEhyparameter)$. The joint mass distribution hence reads as
\begin{eqnarray}
    \pi(m_1,m_2|\PEhyparameter)\propto \pi(m_1|\PEhyparameter)\pi(m_2|\PEhyparameter)f(m_1,m_2|\PEhyparameter),
\end{eqnarray}
where the pairing function is the usual power law in mass ratio
\begin{eqnarray}
    f(m_1,m_2|\beta)=\left(\frac{m_2}{m_1}\right)^{\beta}\Theta(m_2<m_1),
\end{eqnarray}
ensuring the convention $q\equiv m_2/m_1\leq 1$ is respected.
The probability distribution function $\pi(m|\PEhyparameter)$ takes the form of a truncated power law tapered at its lower end via a smoothing function, then multiplicatively modulated by a B-spline. This probability is expressed as
\begin{eqnarray}
    \pi(m|\PEhyparameter) = \mathcal{P}(m|-\alpha,m_{\rm min},m_{\rm max})S_{h}(m|m_{\rm min},\delta_{\rm m})e^{B(\psi(m)|\boldsymbol{c},\boldsymbol{t},d)},
\end{eqnarray}
where $\mathcal{P}(m|\PEhyparameter)$ is the power law basis, $S_{h}(m|\PEhyparameter)$ the low mass tapering, and $B(\psi(m)|\boldsymbol{c},\boldsymbol{t},d)$ is a linear combination of basis polynomials, namely the B-spline. The function $\psi(m)$ is a one-to-one continuous mapping, so that the splines are polynomials in the variable $\psi(m)$. In this work, we use $\psi(m)=\log m$.  
In general, such a function $B(x|\boldsymbol{c},\boldsymbol{t},d)$ reads as 
\begin{eqnarray}
    B(x | {\boldsymbol{c}}, {\boldsymbol{t}}, d) = \sum_{i=0}^{N_c-1} c_i \, b_{i, d} (x | {\boldsymbol{t}}),
\end{eqnarray}
where $b_{i, d}$ are the basis polynomials of degree $d$, and $c_i$ are the modulating coefficients associated to the $i$-th basis function. The combination of polynomials is constructed recursively from the ordered knot sequence, according to the Cox--de Boor formula \citep{DEBOOR197250}, which relates the number of basis functions $N_c$ and the number of knots. 
In this work, we fix the degree of the polynomial function to $d=2$, and we use the clamped knot sequence which ensures the basis functions sum to one across the entire domain, including at its boundaries. In addition, the coefficients associated with the first and last basis functions ($c_0$ and $c_{N_c -1}$) are set to 0 to avoid the apparition of unwanted sharp features at the domain boundaries. Figure~\ref{fig:bspline_schematic} shows a schematic view of the mass distribution constructed from our \bspline model, in the case of $d=2$ with 9 knots.

For the spacing and position of the knots, several prescriptions can be used which depend on the type of problem being tackled. In our fiducial configuration, the knots are log-uniformly spaced and attached, i.e. the first and last knots coincide with the minimum and maximum mass parameters. As a result, the whole knot grid moves as these two parameters are inferred, while the individual knot positions are not free parameters. In Section~\ref{subsec:discussion_weak_models}, we also test a configuration in which the knot grid is fixed a priori, independently of the other population parameters.

\begin{deluxetable}{ccc}
\tablecaption{Summary of \bspline model parameters and priors.}
\tablehead{
\colhead{Parameter} & \colhead{Description} & \colhead{Prior}
}
\label{tab:bspline}
\startdata
$\alpha$ & {Power-law index} of the basis power law function for primary and secondary masses & U$(0, 4)$ \\
$m_{\rm min}$ & Minimum primary and secondary mass $[M_{\odot}]$ & U$(1, 1.4)$ \\
$m_{\rm max}$ & Maximum primary and secondary mass $[M_{\odot}]$ & U$(100, 300)$ \\
$\delta_{\rm m}$ & Smoothing parameter of the low mass $[M_{\odot}]$ & U$(0.01, 10)$ \\
$\beta$ & {Power-law index} of the mass-ratio pairing function & U$(0,4)$ \\
$c_{i}$ & $i$-th coefficient modulating the b-splines, for $i\in\{1,N_{\rm c}2\}$ & U$(-5, 5)$ \\
\enddata
\end{deluxetable}

The hyperparameters $\PEhyparameter$ of the \bspline model are therefore the $N_c-2$ coefficients, in addition to those of the baseline power law and pairing function. For simplicity, throughout this work, we label specific configurations of the \bspline model by its number of inferred coefficients $N$, which implicitly means $N_c=N+2$. We summarize the prior used for the hyperparameters in Table~\ref{tab:bspline} and more details about technicalities of the model can be found in \cite{Tagliazucchi:2026gxn, Gennari:2026dfy}.

The priors used for the other two mass models are given in Table~\ref{tab:fullpop} (\fullpop) and Table~\ref{tab:fullpopthreepeak} (\fullpopthreepeak) below. An extensive description about their implementations can be found in \cite{LIGOScientific:2025jau} and \cite{Pierra:2026ffj}, respectively.
\begin{deluxetable}{ccc}
\tablecaption{Summary of \fullpop model parameters and priors.}
\tablehead{
\colhead{Parameter} & \colhead{Description} & \colhead{Prior}
}
\label{tab:fullpop}
\startdata
$\alpha_{1}$ & Spectral index of the power law before $b$ & $\text{U}(-1,7)$ \\
$\alpha_{2}$ & Spectral index of the power law  after $b$ & $\text{U}(-1,6)$ \\
$\beta_{1}$ & Spectral index of the pairing function before $m_{\rm break}$ & $\text{U}(-1,5)$ \\
$\beta_{2}$ & Spectral index of the pairing function after $m_{\rm break}$ & $\text{U}(0,6)$ \\
$m_{\rm min}$ & Minimum primary and secondary mass [$M_\odot$] & $\text{U}(1,1.4)$ \\ 
$m_{\rm max}$ & Maximum primary and secondary mass [$M_\odot$] & $\text{U}(50,300)$ \\ 
$\delta_{\rm m}^{\rm min}$ & First smoothing parameter of the low mass [$M_\odot$] & $\rm \text{LogU}(10^{-2},1)$ \\ 
$\delta_{\rm m}^{\rm max}$ & Second smoothing parameter of the low mass [$M_\odot$] & $\rm \text{LogU}(10^{-3},10)$ \\ 
$\mu_{\rm g}^{\rm low}$ & Location of the first peak [$M_\odot$] & $\text{U}(6,12)$ \\ 
$\sigma_{\rm g}^{\rm low}$ & Width of the first peak [$M_\odot$] & $\text{U}(0.4,5)$ \\ 
$\mu_{\rm g}^{\rm high}$ & Location of the second peak [$M_\odot$] & $\text{U}(15,35)$ \\ 
$\sigma_{\rm g}^{\rm high}$ & Width of the second peak [$M_\odot$] & $\text{U}(0.4,20)$ \\
$\lambda_{\rm g}$ & Fraction of sources in peaks & $\text{U}(0,1)$ \\ 
$\lambda_{\rm g}^{\rm low}$ & Fraction of sources in the first peak & $\text{U}(0,1)$ \\ 
$m_{\rm d}^{\rm low}$ & Left side of the dip  [$M_\odot$] & $\text{U}(1.5,3)$ \\
$m_{\rm d}^{\rm high}$ & Right side of the dip [$M_\odot$] & $\text{U}(5,7)$ \\ 
$\delta_{\rm d}^{\rm min}$ & Smoothing of the left side of the dip [$M_\odot$] & $\rm \text{LogU}(0.01,2)$ \\ 
$\delta_{\rm d}^{\rm max}$ & Smoothing of the right side of the dip [$M_\odot$] & $\rm \text{LogU}(0.01,2)$ \\ 
$A$ & Amplitude of the dip ($A=1$; completely empty gap) & $\text{U}(0,1)$ \\
\enddata
\end{deluxetable}
\begin{deluxetable}{ccc}
\tablecaption{Summary of \fullpopthreepeak model parameters and priors.}
\tablehead{
\colhead{Parameter} & \colhead{Description} & \colhead{Prior}
}
\label{tab:fullpopthreepeak}
\startdata
$\alpha_{1}$ & Spectral index of the power law before $b$ & $\text{U}(-1,7)$ \\
$\alpha_{2}$ & Spectral index of the power law  after $b$ & $\text{U}(-1,6)$ \\
$\beta_{1}$ & Spectral index of the pairing function before $m_{\rm break}$ & $\text{U}(-1,5)$ \\
$\beta_{2}$ & Spectral index of the pairing function after $m_{\rm break}$ & $\text{U}(0,6)$ \\
$m_{\rm min}$ & Minimum primary and secondary mass [$M_\odot$] & $\text{U}(1,1.4)$ \\
$m_{\rm max}$ & Maximum primary and secondary mass [$M_\odot$] & $\text{U}(50,300)$ \\
$\delta_{\rm m}^{\rm min}$ & First smoothing parameter of the low mass [$M_\odot$] & $\rm \text{LogU}(10^{-2},1)$ \\ 
$\delta_{\rm m}^{\rm max}$ & Second smoothing parameter of the low mass [$M_\odot$] & $\rm \text{LogU}(10^{-3},10)$ \\ 
$\mu_{\rm g}^{(1)}$ & Location of the first peak [$M_\odot$] & $\text{U}(6,12)$ \\ 
$\sigma_{\rm g}^{(1)}$ & Width of the first peak [$M_\odot$] & $\text{U}(0.4,5)$ \\ 
$\mu_{\rm g}^{(2)}$ & Location of the second peak [$M_\odot$] & $\text{U}(15,35)$ \\ 
$\sigma_{\rm g}^{(2)}$ & Width of the second peak [$M_\odot$] & $\text{U}(0.4,20)$ \\ 
$\mu_{\rm g}^{(3)}$ & Location of the third peak [$M_\odot$] & $\text{U}(40,80)$ \\ 
$\sigma_{\rm g}^{(3)}$ & Width of the third peak [$M_\odot$] & $\text{U}(0.4,30)$ \\ 
$\lambda_{\rm g}$ & Fraction of sources in peaks & $\text{U}(0,1)$ \\ 
$\lambda_{\rm g}^{(1)}$ & Gaussian peak fraction one & $\text{Beta}(0,1)$ \\ 
$\lambda_{\rm g}^{(2)}$ & Gaussian peak fraction two & $\text{U}(0,1)$ \\ 
$m_{\rm d}^{\rm low}$ & Left side of the dip [$M_\odot$] & $\text{U}(1.5,3)$ \\
$m_{\rm d}^{\rm high}$ & Right side of the dip [$M_\odot$] & $\text{U}(5,7)$ \\ 
$\delta_{\rm d}^{\rm min}$ & Smoothing of the left side of the dip [$M_\odot$] & $\rm \text{LogU}(0.01,2)$ \\ 
$\delta_{\rm d}^{\rm max}$ & Smoothing of the right side of the dip [$M_\odot$] & $\rm \text{LogU}(0.01,2)$ \\ 
$A$ & Amplitude of the dip ($A=1$; completely empty gap) & $\text{U}(0,1)$ \\
\enddata
\end{deluxetable}

\subsection{Linear $\chi_{\rm eff}$}
\label{app:linear_chieff}
The ($\chi_{\rm eff},q$) and ($\chi_{\rm eff},z$) \textsc{Linear} spin parametrizations assume that the effective inspiral spin parameter $\chi_{\rm eff}$ is modeled as a truncated Gaussian distribution, where $\mu_{\rm eff}$ and $\sigma_{\rm eff}$ linearly depend on either the redshift $z$, or the mass ratio $q$. As the two flavors of the model are identical, we substitute $x$ for $q$ and $z$ for simplicity in the equations below.
The Gaussian distribution for $\chi_{\rm eff}$, truncated over the physical range $|\chi_{\rm eff}|\leq 1$, reads as 
\begin{eqnarray}
    \pi(\chi_{\rm eff}|x) = \mathcal{N}(\mu_{\rm eff}(x),\sigma_{\rm eff}(x)),
\end{eqnarray}
where the mean and variance are defined such that
\begin{eqnarray}
    \mu_{\rm eff}(x) &=& \mu_{\rm eff|x} + \delta\mu_{\rm eff|x}\,x ,\\
    \text{ln}\,\sigma_{\rm eff}(x) &=& \text{ln}\,\sigma_{\rm eff|x} + \text{ln}\,\delta\sigma_{\rm eff|x}\,x.
\end{eqnarray}
This model therefore has four hyperparameters, where $\delta\mu_{\rm eff|x}$ and $\text{ln}\,\delta\sigma_{\rm eff|x}$ quantify how strong is the correlation between $x$, the mean of the $\chi_{\rm eff}$ and the width of $\chi_{\rm eff}$. We summarize the prior used for the hyperparameters in Table~\ref{tab:linearspin}.
Such models, which allow for correlations between the effective spin parameter and other quantities like the redshift or the mass ratio, allow us to infer different trends between the evolution of the mean and width. However, as for the purpose of this paper we also free the cosmology, there might be non-trivial effects that could affect them (i.e., convergence of the nested sampling, lack of effective PE samples). The interpretation of these correlations, even more than for fixed cosmology analyses, should be taken with care. We refer the reader to LVK astrophysical distribution paper \citep{GWTC:AstroDist} for more robust and detailed discussion about such models.
\begin{deluxetable}{ccc}
\tablecaption{Summary of \textsc{Linear}-$\chi_{\rm eff}$ model parameters and priors.}
\tablehead{
\colhead{Parameter} & \colhead{Description} & \colhead{Prior}
}
\label{tab:linearspin}
\startdata
$\mu_{\rm eff|x}$ & $x=0$ intercept in linear $\mu_{\rm eff}(x)$ & U$(-1, 1)$ \\
$\delta\mu_{\rm eff|x}$ & Gradient in linear $\mu_{\rm eff}(x)$ & U$(-2, 2)$ \\
$\text{ln}\,\sigma_{\rm eff|x}$ & $x=0$ intercept in linear $\text{ln}\,\sigma_{\rm eff}(x)$ & U$(-5, 0)$ \\
$\text{ln}\,\delta\sigma_{\rm eff|x}$ & Gradient in linear $\text{ln}\,\sigma_{\rm eff}(x)$ & U$(-12, 4)$ \\
\enddata
\end{deluxetable}

For the other two spin parametrizations used in this work, we refer the reader to \cite{LIGOScientific:2025pvj, LIGOScientific:2026ctl} for the \textsc{Default Gaussian} model and to \cite{Pierra:2024fbl} for the \textsc{Transition Gaussian} model. The hyperparameter prior ranges for them are summarized in Table~\ref{tab:defaultspin} and Table~\ref{tab:transitionspin}, respectively.
\begin{deluxetable}{ccc}
\tablecaption{Summary of \textsc{Default Gaussian} spin model parameters and priors.}
\tablehead{
\colhead{Parameter} & \colhead{Description} & \colhead{Prior}
}
\label{tab:defaultspin}
\startdata
$\mu_{\chi}$ & Mean of the spin magnitude distribution & $\text{U}(0,1)$ \\
$\sigma_{\chi}$ & Variance of the spin magnitude distribution & $\text{U}(0.05,5)$ \\
$\sigma_t$ & Width of the Gaussian component of the $\cos \theta$ distribution & $\text{U}(0.1,2)$ \\
$\zeta_{\text{spin}}$ & Mixing fraction for the spin components & $\text{U}(0,1)$ \\ 
\enddata
\end{deluxetable}
\begin{deluxetable}{ccc}
\tablecaption{Summary of \textsc{Transition Gaussian} spin model parameters and priors.}
\tablehead{
\colhead{Parameter} & \colhead{Description} & \colhead{Prior}
}
\label{tab:transitionspin}
\startdata
$\mu_{\chi_{1}}$ & Mean of the spin magnitude distribution before the transition & $\text{U}(0,1)$ \\
$\mu_{\chi_{2}}$ & Mean of the spin magnitude distribution after the transition & $\text{U}(0,1)$ \\
$\sigma_{\chi_{1}}$ & Variance of the spin magnitude distribution before the transition & $\text{U}(0.05,5)$ \\
$\sigma_{\chi_{2}}$ & Variance of the spin magnitude distribution after the transition & $\text{U}(0.05,5)$ \\
$\sigma_t$ & Width of the Gaussian component of the $\cos \theta$ distribution & $\text{U}(0.1,2)$ \\
$m_{\rm t}$ & Transition mass between the first and second spin distribution [$M_\odot$] & $\text{U}(20,80)$ \\
$\delta_{m_{\rm t}}$ & Steepness of the spin transition [$M_\odot$]. & $\text{U}(1,25)$ \\
$\lambda_{\rm f}$ & Mixing fraction at between first and second spin distributions at mass $=0$  & $\text{U}(0.8,1)$ \\
\enddata
\end{deluxetable}

\subsection{Modified gravity}
\label{app:MG}
Our MG analyses continue those of \cite{LIGOScientific:2025jau,LIGOScientific:2026uyd}. We focus on the common feature of cosmological MG models, sometimes referred to as \emph{GW friction}~\citep{Saltas:2014dha,Pettorino:2014bka,Nishizawa:2017nef,Amendola:2017ovw,Lagos:2019kds} or \emph{modified GW propagation}~\citep{Belgacem:2017ihm,Belgacem:2018lbp,LISACosmologyWorkingGroup:2019mwx}. Under this effect, new terms in the \ac{GW} propagation equation result in modifications to the \ac{GW} amplitude received at the observer. This effect is indistinguishable from a change in the luminosity distance to the \ac{GW} source. The result is that the luminosity distance $\DLGW$ inferred for a \ac{GW} source differs from the \ac{EM} luminosity distance $\DLEM$. 

Based on this, multiple studies~\citep{Belgacem:2017ihm,Belgacem:2018lbp,LISACosmologyWorkingGroup:2019mwx,Belgacem:2019tbw,Mukherjee:2020mha,Finke:2021aom,Finke:2021znb,Finke:2021eio,Ezquiaga:2021ayr,Finke:2021aom,Mancarella:2021ecn,Kalogera:2021bya,Leyde:2022orh,Liu:2023onj,Branchesi:2023mws, Chen:2023wpj,Afroz:2024joi,Afroz:2023ndy, ET:2025xjr} have considered the ratio $\DLGW / \DLEM$ as a convenient probe of departures from \ac{GR} on cosmological scales. This ratio, equal to one in \ac{GR}, can become a function of redshift in cosmological MG models. Here we consider two commonly used parametrized forms for the \ac{GW}\textendash \ac{EM} luminosity-distance ratio.

Two assumptions are relevant to both parametrized forms. First, we assume the \ac{GW} propagation speed, $c_T$, is luminal due to the tight constraint on this parameter from GW170817~\citep{LIGOScientific:2017zic}. Secondly, we treat departures from \ac{GR} as impacting only the propagation phase of \ac{GW} signals: we do not consider modifications to the generation of \ac{GW}s, which would affect the waveform at source.

\begin{deluxetable}{ccc}
\tablecaption{Summary of cosmological models parameters and priors. Note that for the $\Xi_{0}$-n and $\alpha_{\rm M}$ models, the prior on the Hubble constant is changed to $H_0\sim {\rm U}(10,120)$ and the matter energy density fixed to $\Omega_{\rm m,0}=0.3065$.}
\tablehead{
\colhead{Parameter} & \colhead{Description} & \colhead{Prior}
}
\label{tab:prior_cosmo}
\startdata
\multicolumn{3}{c}{\textbf{$\boldsymbol{\Lambda}$CDM}} \\
\hline
$H_0$ & Local expansion rate of the universe (Hubble constant) & $\text{U}(10,200)$ \\
$\Omega_{\rm m,0}$ & Fractional energy density in matter components today (CDM + baryonic matter) & $\text{U}(0,1)$ \\
\hline
\hline
\multicolumn{3}{c}{\textbf{$\boldsymbol{w}$CDM}} \\
\hline
$w$ & Dark energy equation-of-state parameter & $\text{U}(-3,0)$ \\
\hline
\hline
\multicolumn{3}{c}{$\boldsymbol{\Xi_{0}}$-\textbf{n}} \\
\hline
$\Xi_0$ & GW friction parameter & $\text{LogU}(0.1,10)$ \\
$n$ & Power law index & $\text{U}(0.1,10)$ \\
\hline
\hline
\multicolumn{3}{c}{$\boldsymbol{\alpha_{M}}$} \\
\hline
$c_{M}$ & GW friction parameter & $\text{U}(-10,10)$ \\
\enddata
\end{deluxetable}
\begin{deluxetable}{ccc}
    \tablecaption{Summary of merger rate parameters and priors.}
    \tablehead{
    \colhead{Parameter} & \colhead{Description} & \colhead{Prior}
    }
    \label{tab:ratepriors}
    \startdata
    $\gamma$ & Slope of the power law before the point $z_\textrm{p}$ & $\text{U}(0,12)$ \\
    $\kappa$ & Slope of the power law after the point $z_\textrm{p}$ & $\text{U}(0,6)$ \\
    $z_\textrm{p}$ & Redshift turning point between the power laws & $\text{U}(0,4)$ \\
    \enddata
    \end{deluxetable}

\subsubsection{$\Xi_0$\textendash$n$}
\label{app:xi0}
In this parametrization, $\DLGW$ is described by \citep{Belgacem:2018lbp}
\begin{equation}
\label{eq:Xi_parametrization_dl}
\DLGW = \DLEM \left(\Xi_0 + \frac{1-\Xi_0}{(1+z)^n}\right) \, ,
\end{equation}
where both parameters $\Xi_0$ and $n$ are positive. The primary parameter of interest is $\Xi_0$, which controls the overall amplitude of departures from \ac{GR}. At low redshifts, $\DLGW/\DLEM \rightarrow 1$ irrespective of $\Xi_0$. At high redshifts, $\DLGW/\DLEM \rightarrow \Xi_0$, as changes to $\DLGW$ should saturate at redshifts where the fractional energy density of dark energy, $\Omega_{\Lambda}(z)$, is negligible. This holds under the assumption that deviations from \ac{GR} are associated to the late-time emergence of dark energy. The power-law index $n$ controls the rate of transition between these two regimes.

The specific form of the $\Xi_0$\textendash$n$ parametrization is an assumption, and Equation~\eqref{eq:Xi_parametrization_dl} was calibrated to cover a large spectrum of known luminal modified-gravity theories \citep{LISACosmologyWorkingGroup:2019mwx}. The \ac{GR} limit of the theory is $\Xi_0\rightarrow 1$ for any value of $n$. The parametrization also gives $\DLGW = \DLEM$ when $n\rightarrow 0$, but this regime can be excluded by prior choices.
Hyperparameters prior ranges are shown in Table~\ref{tab:prior_cosmo}.

\subsubsection{$\alpha_M$}
\label{app:cM}
This parametrization is inspired by Horndeski gravity~\citep{Horndeski:1974wa, Deffayet:2011gz,Kobayashi:2011nu,Kobayashi:2019hrl}, which is the most general family of scalar\textendash tensor gravity models with second-order equations of motion. In the widespread basis of~\cite{Bellini:2014fua}, adopted for describing linear cosmological perturbations of Horndeski theories around a \ac{FLRW} solution, $\alpha_M(z)$ is the rate of change of the effective Planck mass, and hence the effective gravitational coupling strength \citep{Bellini:2014fua, Gleyzes:2014rba}. This results in the following expression for $\DLGW$~\citep{Lagos:2019kds}:
\begin{equation}
\DLGW =
\DLEM \exp\left( \frac{1}{2} \int_0^z \frac{\mathrm{d} z^{\prime}}{1+z^{\prime}} \alpha_M\left(z^{\prime}\right)\right) \, ,
\label{eq:aM_param}
\end{equation}
where in this work we use the following ansatz for $\alpha_M(z)$
\begin{eqnarray}
\alpha_M(z)=c_M \frac{\Omega_{\Lambda}(z)}{\Omega_{\Lambda}}= c_M \frac{1}{E^2(z)} \, ,
\label{eq:aM_ansatz}
\end{eqnarray}
where $\Omega_{\Lambda}=\Omega_{\Lambda}(z=0)$ and $c_M=\alpha_M(z=0)$ is a constant of proportionality. In general, a nonzero $\alpha_M(z)$ implies a departure from $\Lambda$CDM, and the redshift evolution of the effective dark energy density fraction, $\Omega_{\rm DE}(z)$, need not follow its $\Lambda$CDM evolution. A general phenomenological parametrization would therefore allow both $\alpha_M(z)$ and $\Omega_{\rm DE}(z)$, or equivalently the dark energy equation of state $w_{\rm DE}(z)$, to be free functions of redshift. In this work we instead assume a flat-$\Lambda$CDM background expansion, $w_{\rm DE}(z)=-1$, so that $\Omega_{\rm DE}(z)=\Omega_\Lambda(z)$ and $E(z)$ is the standard $\Lambda$CDM expansion rate, while allowing for a nontrivial $\alpha_M(z)$. This is motivated by the fact that standard siren observables are generally more sensitive to modifications of GW propagation than to deviations from a $\Lambda$CDM background expansion, as discussed in~\cite{Belgacem:2018lbp} in the context of the $\Xi_0$ parametrization. Consistently with this expectation, when fixing $\alpha_M=0$ and allowing for a constant $w_{\rm DE}=w$, our data do not provide informative constraints on $w$. At the current observational sensitivity, we therefore expect small departures from a $\Lambda$CDM background to have a limited impact on our constraints on $\alpha_M$. A related point is that, in principle, $\alpha_M(z)$ also enters the background evolution equations; however, any resulting change can be absorbed into other functions such as the effective dark energy equation of state~\citep{Bellini:2014fua}. Consistently with the assumption above, we take this effective equation of state to coincide with that of a cosmological constant. The \ac{GR} limit of the model is obtained for $c_M=0$.

The redshift-dependent form of $\alpha_M(z)$ is a choice. The form of Equation~\eqref{eq:aM_ansatz} has been widely adopted for \ac{LSS} constraints~\citep{Bellini:2015xja,Noller:2018wyv,Baker:2020apq,Seraille:2024beb, Ishak:2024jhs}. 

The $\alpha_M(z)$ parametrization can be matched analytically to $\Xi_0$\textendash$n$ at $z\rightarrow\infty$ and $z\sim 0$. Under the assumption of a flat-$\Lambda$CDM cosmology, and under our ansatz in Equation~\eqref{eq:aM_ansatz}, the following relations hold~\citep{LISACosmologyWorkingGroup:2019mwx,Baker:2020apq,Mancarella:2021ecn}:
\begin{equation}
\label{eq:Xi0_to_cM_relation}
\ln \Xi_0 = \frac{c_M}{6 \Omega_{\Lambda}} \ln \frac{1}{\Omega_{\rm m}} \, , \quad n = - \frac{3}{\ln \Omega_{\rm m}} \, .
\end{equation}
The $\alpha_M$ parametrization features only a single free parameter, with its time evolution fully specified by the dark energy density, whereas the $\Xi_0$\textendash$n$ parametrization allows additional flexibility via the redshift evolution index $n$, over which we marginalize.
For suitable $n$, the $\Xi_0$--$n$ form closely approximates the $\Xi(z)$ generated by $\alpha_{\rm M}$, but the $\alpha_{\rm M}$ parametrization has the advantage of a direct link to theoretical models in \ac{EFT} of dark energy, including Horndeski.

Finally, in the \ac{EFT} of dark energy, the function $\alpha_M(z)$ controls the rate of change of an effective gravitational coupling strength. In this context, the following relation holds:
\begin{align}
\label{eq:GW_coupling}
\frac{G_{\rm GW}(z)}{G_{\rm GW}(0)}
=\left(\frac{D_{\rm L}^{\rm GW}}{D_{\rm L}^{\rm EM}}\right)^2 \, ,
\end{align}
where $G_{\rm GW}(z)$ is an effective gravitational coupling associated to \ac{GW} propagation, which may be redshift-dependent. In GR this quantity would be Newton's constant, $G_{\rm N}$. A change in the value of $G_{\rm GW}(z)$ between $z_{\rm source}$ and $z=0$ is a common leading-order change to \ac{GW} propagation in Horndeski gravity. By squaring our constraints on the GW-EM distance ratio, we can interpret our constraints in this light via Equation~\eqref{eq:GW_coupling}.

A different gravitational coupling strength, sometimes denoted $G_{\rm eff}$, $G_{\rm matter}$ or $\mu$, can also be constrained by LSS surveys. The quantities $G_{\rm GW}$ and $G_{\rm eff}$ can be the same under some conditions, which allows for a comparison of GW and LSS results \citep{Bellini:2014fua,Gleyzes:2014rba,Perenon:2015sla,BeltranJimenez:2015sgd,Romano:2025pcs}.
Hyperparameter prior ranges are shown in Table~\ref{tab:prior_cosmo}.

\section{Galaxy catalogs}\label{app:galaxy_catalogs}

\subsection{Fractional Coverage}
\label{app:fractional_coverage}

A useful diagnostic statistic for galaxy catalogs $f_\mathrm{cov}$ is defined as the percentage of the total localization volume of $N_\mathrm{events}$ \ac{GW} events that overlap with the three-dimensional completeness fraction of the catalog:

\begin{equation}\label{eq:cat_fcov}
    f_\mathrm{cov} = N_\mathrm{events}^{-1} \int \mathrm{d}D_{\rm L}\,\frac{\mathrm{d}N_\mathrm{events,cov}}{\mathrm{d}D_{\rm L}}.
\end{equation}
The number of \ac{GW} events, denoted by $\mathrm{d}N_\mathrm{events,cov}/\mathrm{d}D_{\rm L}$, covered by a galaxy catalog per luminosity distance is given by

\begin{equation}\label{eq:cat_cov}
    \frac{\mathrm{d}N_\mathrm{events,cov}}{\mathrm{d}D_{\rm L}} = \sum^{N_\mathrm{events}}_{j=1} \sum_{i=1}^{N_\mathrm{pix}} \;p_\mathrm{cat}(D_{\rm L},\,\Omega_{i,j}) \;p_\mathrm{pix}(\Omega_{i,j}) \;\mathcal{N}\left(D_{\rm L},\,\mu(\Omega_{i,j}),\,\sigma(\Omega_{i,j})\right) \,,
\end{equation}
where $N_\mathrm{events}$ is the number of events, $N_\mathrm{pix}$ is the number of pixels in the \ac{GW} skymap, and $p_\mathrm{cat}$ is the fraction of galaxies which are observable at the threshold magnitude of a given pixel, as a function of distance. The function $\mathcal{N}$ is a normalized Gaussian function of the mean $\mu$ and standard deviation $\sigma$ distance given in each pixel of a \ac{GW} skymap with sky location $\Omega$, and $p_\mathrm{pix}$ is the localization probability assigned to that pixel. 
The variable $p_\mathrm{cat}$ is an adaptation of the out-of-catalog term in Equation~\eqref{eq:total}:

\begin{equation}\label{eq:pcat}
    p_\mathrm{cat}(D_{\rm L},\,\Omega_{i,j}) = 1 - \left( \int_{x_\mathrm{thr}(D_{\rm L},\,\Omega_{i,j})}^{x_\mathrm{max}} \mathrm{d}x \;x^{\alpha+\epsilon} \;e^{-x} \right) \cdot \left( \int_{x_\mathrm{min}}^{x_\mathrm{max}} \mathrm{d}x \;x^{\alpha+\epsilon} \;e^{-x} \right)^{-1} \,,
\end{equation}
where

\begin{equation}\label{eq:pcat_xthr}
    x_\mathrm{thr}(D_{\rm L},\,\Omega_{i,j}) = 10^{0.4[M^* - M_\mathrm{thr}(D_{\rm L},\,m_\mathrm{thr}(\Omega_{i,j}))]},
\end{equation}
and
\begin{equation}\label{eq:pcat_xmax_xmin}
    x_\mathrm{max} = 10^{0.4(M^* - M_\mathrm{max})}\,, \quad\quad
    x_\mathrm{min} = 10^{0.4(M^* - M_\mathrm{min})} \,.
\end{equation}
The Schechter parameters $\alpha$, $M^*$, $M_\mathrm{min}$, and $M_\mathrm{max}$ are identical to parameters used when constructing the line-of-sight priors for each catalog. We choose the luminosity weighting factor $\epsilon=1$ for diagnostic purposes. The absolute magnitude $M_\mathrm{thr}$ is derived from a given distance and apparent magnitude threshold for each pixel $m_\mathrm{thr}$. Further details about the derivation of $p_\mathrm{cat}$ can be found in Appendix B of \citet{LIGOScientific:2025jau}.

\subsection{\des}
\label{app:des}

As in the previous \ac{LVK} cosmology analysis \citep{LIGOScientific:2026uyd}, we employ the DES Year 6 Gold catalog \citep{DES:2025key}, a cosmology-focused photometric survey of 4923 deg$^2$ in the southern sky, which detected 669 million objects using DECam at the 4-m Blanco telescope at Cerro Tololo Inter-American Observatory in Chile \citep{DES:2005dhi}. Typical photometric redshift errors for each galaxy are of the order $\sigma_z / (1+z) < 10\%$. We choose to use $r$-band photometry because the average photometric magnitude errors in this filter are smaller than in the other three bands ($giz$). The $10\sigma$ magnitude depth of the survey in $r$-band is 23.9. A more detailed discussion of the preparation of \des for dark sirens can be found in \citet{McMahon:2026nhi}.

Compared to the version of \des we used in the \ac{O4b} analysis, there are a few methodological changes:

\begin{enumerate}
	\item Bright objects can saturate the CCDs used in DECam and contaminate the catalog with inaccurate photometry that could lead to cosmological biases. To account for CCD saturation, we determine the minimum $r$-band magnitude for which the number of observed sources follows a power law distribution. As a result, we apply a conservative bright-end apparent magnitude cut at $m_\mathrm{th,bright}=15.5$ in $r$-band. This magnitude cut replaces the redshift cut of $z_\mathrm{min}=0.05$ assumed in \ac{O4b} for similar reasons.

	\item Photometric redshifts have a known bias for faint galaxies. This occurs for two main reasons: a lack of suitable spectroscopic training galaxies in this population and the crossing of the 4000 $\AA$ break in between the $g$ and $r$ bands. These combined effects lead to biased redshift inference when additional bands are not available, leading to an observed overdensity of galaxies if those faint ones are not excluded. By comparing photometric redshifts from objects in DES to redshifts obtained from spectroscopic surveys, we identified regions where the absolute photometric redshift bias in redshift-magnitude space does not exceed 10\% on average. This underpins the restriction on the faint-end apparent magnitude, constraining it to $m_{\rm th,faint}=20$.

	\item We adopt a redshift limit of $z_\mathrm{max}=0.5$ on the in-catalog part of the prior. K-corrections cannot be computed reliably beyond this redshift using only the $griz$ bands, as the relevant spectral features are redshifted out of the filter wavelength interval in the observed frame. Within this redshift range, the galaxy redshift distribution is consistent with the comoving volume distribution. The out-of-catalog term compensates for catalog incompleteness outside the apparent magnitude range of validity, and an isotropic comoving volume prior is assumed for all redshifts where $z > 0.5$.

    \item We use the $r$-band Schechter luminosity function parameters ($M^*_r=-21.01$, $\alpha=-1.17$, $M_\mathrm{max}=-24.46$, $M_\mathrm{min}=-18$), standardized to $h=1$ \citep{McMahon:2026nhi}.
\end{enumerate}

Similar to the previous analyses using \des, we use magnitudes which are corrected for Galactic extinction, apply photometric quality cuts, mask out regions near bright stars, and use the \texttt{XGBoost} \citep{Chen:2016btl} object classification score included in the catalog to mitigate stellar contamination from fainter stellar sources. With all of these changes, the total number of galaxies passing the new stricter criteria drops from $3.5\times 10^8$ in \ac{O4b} to $5.8\times 10^6$.

\subsection{\delve}
\label{app:delve}

\delve is processed with the same DES data management detrending and coaddition pipeline used for \des to ensure consistency \citep{AstroDataLab:2021smn, DELVE:2022wbh, DELVE:2025ihq}. Compared to the contiguous \textsc{DES} footprint, \textsc{DELVE} is substantially less homogeneous in depth and image quality because it aggregates many independent observing programs rather than a single uniform survey design. This has some influence on the photometric redshift precision outside the \textsc{DES} footprint and at $z>0.2$. Due to the similarity of the data processing pipeline and the astronomical instrument used for acquisition, we apply identical apparent magnitude limits, object quality cuts, and bright star masks as \textsc{DES}.

Further details of all choices and methodology for using the DELVE DR3 catalog can be found in \citet{MacBride:2026ufy}. We adopt identical magnitude limits, redshift limits, Schechter parametrization, and other choices as \des for use in \delve.

\section{Construction of redshift priors}\label{app:gal_cat_method}

\noindent Here we detail the construction of population redshift priors informed by the galaxy catalogs and used in the dark sirens analysis.
We write the population distribution appearing in Equation~\eqref{eq:likelihood} in terms of the source-frame merger rate as~\citep{Mastrogiovanni:2023emh,Gray:2023wgj,Mastrogiovanni:2023zbw,LIGOScientific:2026uyd}
\begin{equation}\label{eq:total}
     p_{\mathrm{pop}}(\PEparameter_i | \PEhyparameter) \propto \,p_{\mathrm{pop}}(\bar{\PEparameter}_i | \PEhyparameter) \frac{\psi(z | \PEhyparameter)}{1+z} \times \left[\frac{\mathrm{d}N^{\rm eff}_{\rm gal,cat}}{\mathrm{d}z \mathrm{d}\Omega }+\frac{\mathrm{d}N^{\rm eff}_{\rm gal,out}}{\mathrm{d}z \mathrm{d}\Omega} \right].
\end{equation}
In the above equation, $\bar\PEparameter$ denotes all source-frame waveform parameters other than redshift and sky position $\Omega$, such that the all source-frame parameters $\PEparameter$ are $\PEparameter\equiv \{z, \Omega, \bar\PEparameter\}$. 
The function $\psi(z|\PEhyparameter)$ parametrizes the redshift dependence of the \ac{CBC} merger rate and the factor of $(1+z)^{-1}$ accounts for the conversion of time intervals from source to observer frame.
The terms in square brackets represent the contributions to the redshift prior from galaxies within the catalog (first term), and a model for unobserved out-of-catalog galaxies (second term).
We will discuss the details of these two terms next.

\paragraph{In-catalog part, $\mathrm{d}N^{\rm eff}_{\rm gal,cat}/(\mathrm{d}z \mathrm{d}\Omega)$} This term is built starting from the galaxies in the catalog. The sky is divided in equal-size pixels, labeled with their central coordinates $\Omega$, 
of area $\Delta \Omega$, with the \texttt{healpix} pixelization algorithm~\citep{Gorski:2004by,Zonca:2019vzt}. 
Within each pixel, we select all galaxies with an apparent magnitude brighter than the median magnitude in that pixel (\gladep) or brighter than a fixed magnitude threshold (\des, \delve), denoted by $m_{\rm thr}(\Omega)$ \citep{Gray:2021sew, Gray:2023wgj}. This choice reflects the magnitude-limited nature of galaxy surveys, in which fainter galaxies are not observed. When using the median threshold, the value of the threshold depends on the sky position, if the galaxy catalog is compiled from multiple surveys or does not have uniform coverage.

For each pixel, a redshift prior is constructed as a weighted sum of the posterior distributions for the true redshift $z$ given observed redshifts $z^j_{\rm obs}$ for the selected galaxies $j=1, \dots, N_{\rm gal}(\Omega)$ in the pixel, each denoted by $p(z|z^j_{\rm obs},\sigma^j_{\rm z,obs}, \PEhyparameter_{\rm c})$. 
The in-catalog term is then obtained as
\begin{equation}
    \frac{\mathrm{d} N^{\rm eff}_{\rm gal,cat}}{\mathrm{d} z \mathrm{d} \Omega} =  \,\frac{1}{\Delta \Omega} \sum_{j}^{N_{\rm gal}(\Omega)} \,  w_j(\epsilon, M_j) \times p(z|z^j_{\rm obs},\sigma^j_{\rm z,obs}, \PEhyparameter_{\rm c}) \, \delta(\Omega-\Omega_j)\, , 
    \label{eq:dngaleffcat}
\end{equation}
where $M_j$ is the absolute magnitude of a galaxy in a specific band \citep{Mastrogiovanni:2023emh,Gray:2023wgj,LIGOScientific:2026uyd}. We assume negligible uncertainties on the magnitude and sky position, and define the weights \citep{Gray:2019ksv}
\begin{equation}
    w_j(\epsilon, M_j) =  \left(\frac{L_j}{L_*}\right)^{\epsilon} = 
    10^{-0.4 \epsilon ( M_j-M_*)} \,,  \label{eq:gal_weights} 
\end{equation}
where $L_*$ and $M_*$ are the reference luminosity and corresponding magnitude at the knee of the luminosity function, respectively. We assume the luminosity function to be given by the Schechter function \citep{Schechter:1976iz}.
Luminosity weighting reflects an assumption that such galaxy properties may also correlate with the likelihood to host \ac{CBC} mergers \citep[e.g.,][]{OShaughnessy:2016nny,Artale:2019doq,Gray:2019ksv,Vijaykumar:2023bgs}. We treat the luminosity weight parameter $\epsilon$ as fixed and consider the cases $\epsilon=0$, corresponding to equal probability for all galaxies to host \acp{CBC}, which we will refer to as \emph{uniform weighting} case, and $\epsilon=1$ corresponding to a linear weight of galaxies by their luminosity, which we will refer to as \emph{luminosity weighting} case.

\paragraph{Out-of-catalog part, $\mathrm{d}N^{\rm eff}_{\rm gal,out}/(\mathrm{d}z \mathrm{d}\Omega)$}
This term models the contributions from galaxies that are missed by the survey due to magnitude limits. It requires some prior assumption on the number and distribution of missing galaxies in luminosity, redshift, and sky position. We assume that galaxies are uniformly distributed in comoving volume and solid angle, and that their absolute magnitude $M$ follows a redshift-independent Schechter function ${\rm Sch}(M;\lambda)$ defined as 
\begin{align}\label{eq:schechter_mag}
    \mathrm{Sch}(M; \lambda)\, \mathrm{d}M = 0.4 \ln(10)\, \phi_*\, 10^{0.4(\alpha + 1)(M_* - M)}\, \exp\left[-10^{0.4(M_* - M)}\right]\, \mathrm{d}M \,,
\end{align}
where the parameters $\lambda$ consist of: the normalization $\phi_*$, representing the galaxy number density at the characteristic luminosity, $M_*$, the characteristic magnitude introduced in Equation~\eqref{eq:gal_weights}, and the faint-end slope $\alpha$ that determines the abundance of low-luminosity galaxies.  
We note that these parameters take different values in different luminosity bands.

The number of missing galaxies per unit redshift, solid angle, and absolute magnitude is estimated as 
\begin{equation}
    \frac{\mathrm{d} N_{\rm gal,out}}{\mathrm{d} z \mathrm{d} \Omega \mathrm{d} M} = \frac{\mathrm{d} V_{\rm c}}{\mathrm{d} z \mathrm{d} \Omega}(z, \Omega)\, {\rm Sch}(M;\lambda) \, p_{\rm miss}(z,\Omega,M) \, ,
    \label{eq:dnout}
\end{equation}
where ${\mathrm{d} V_{\rm c}}/({\mathrm{d} z \mathrm{d} \Omega})$ is the comoving volume element, and $p_{\rm miss}(z,\Omega,M) = \Theta\left(M-M_{\rm thr}\left[z,m_{\rm thr}(\Omega)\right]\right)$ is the probability of missing a galaxy. The latter is modeled as a Heaviside step function following the assumption that a galaxy is included in the in-catalog part if its apparent magnitude $m$ is smaller (i.e., it is brighter) than the threshold $m_{\rm thr}(\Omega)$. 

An effective out-of-catalog term can be obtained integrating Equation~\eqref{eq:dnout} with a luminosity weight $\propto 10^{-0.4 \epsilon ( M-M_*)}$ (analog to Equation~\eqref{eq:gal_weights}) over the absolute magnitude $M$ between the faint end of the Schechter function $M_{\rm max}$ and the threshold $M_{\rm thr}(z,m_{\rm thr}(\Omega))$. One obtains
\begin{equation}
\begin{split}
    \frac{\mathrm{d} N^{\rm eff}_{\rm gal,out} (z, \Omega)}{\mathrm{d}z \mathrm{d}\Omega} &= \frac{\mathrm{d}V_c (z, \Omega)}{\mathrm{d}z \mathrm{d}\Omega}\, \int_{M_{\rm thr}(z,m_{\rm thr}(\Omega))}^{M_{\rm max}} {\rm d} M \,10^{-0.4 \epsilon ( M-M_*)} \rm{Sch}(M, \lambda). 
    \label{eq:emitters1}
\end{split}
\end{equation}
We refer the reader to \citet{LIGOScientific:2026uyd} for further details on the derivation of the Schechter function as a function of absolute magnitude and on the calculation of the integral of between the faint end and the magnitude threshold.
\section{Additional results}
\label{app:MGtests}

In this appendix, we collect additional results in support of the discussion appearing in the main text. 

\subsection{Reconstruction of the mass spectrum}
\label{app:mass-spectrum}

\begin{figure}[t!]
    \centering
    \includegraphics[width=0.8\columnwidth]{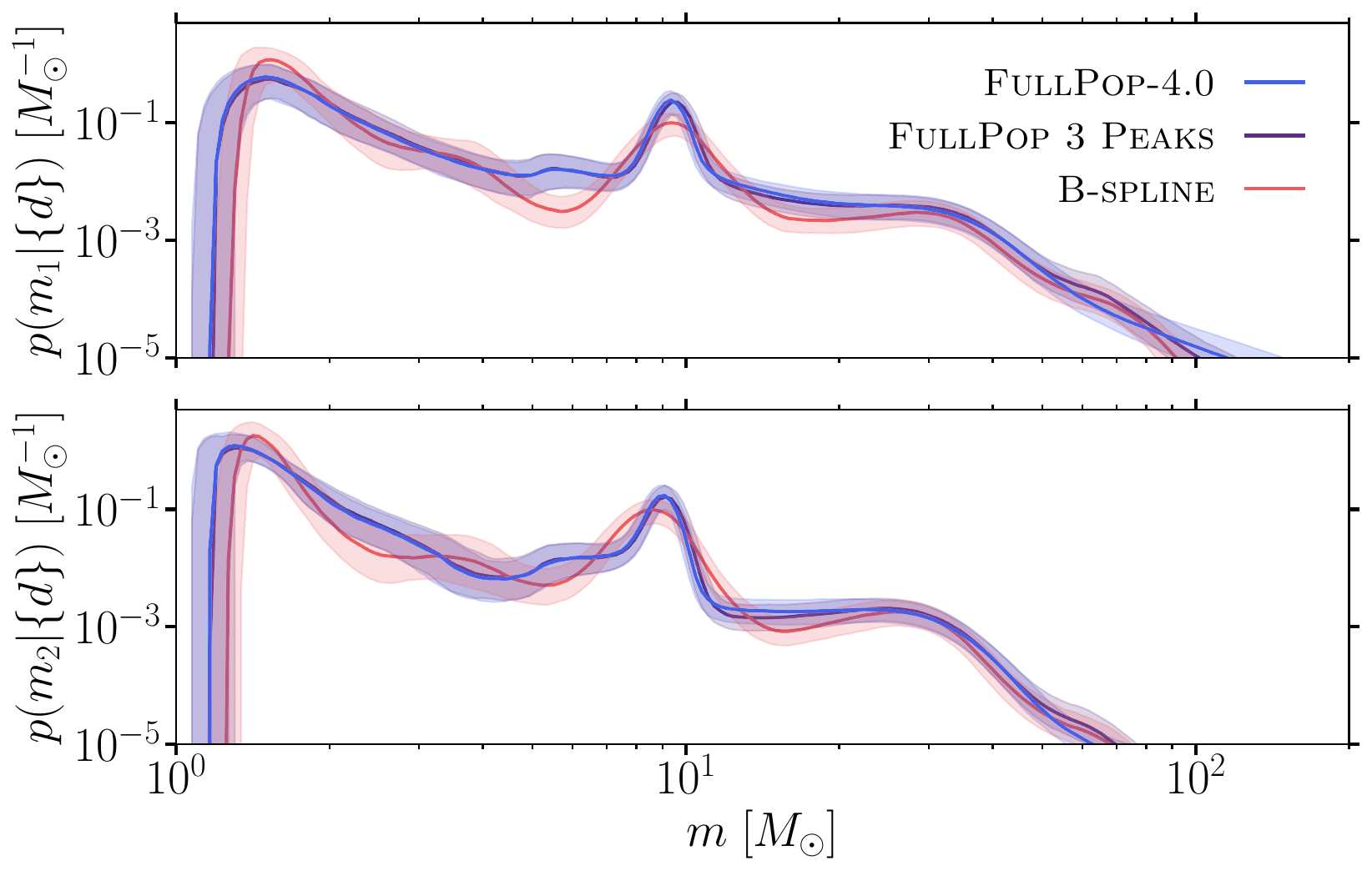}
	\caption{Reconstructed source-frame primary (top panel) and secondary-mass (bottom panel) distributions (solid curve: median; shaded region: 90\% CI).
	Results in both panels are obtained from spectral siren analyses using the \fullpop (blue), \fullpopthreepeak (purple), and \bspline (red) mass models. Note that the \fullpopthreepeak mass spectrum is mostly hidden behind the \fullpop one.}
    \label{fig:MassModels}
\end{figure}

\begin{figure}[t!]
    \centering
    \includegraphics[width=0.8\columnwidth]{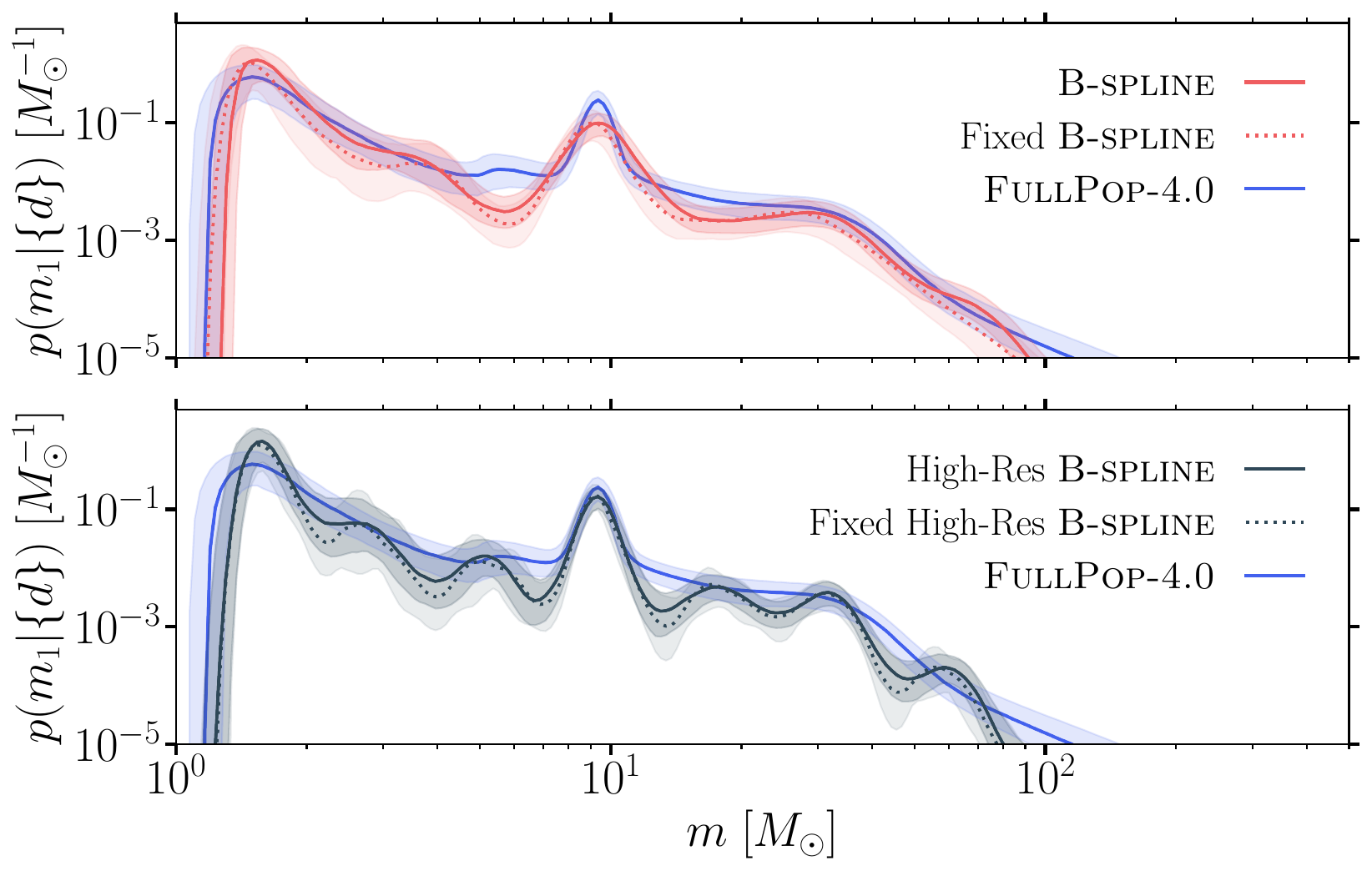}
    \caption{Reconstructed source-frame primary mass distribution of \fullpop (with 90\% CI) compared to variations on the \bspline model. \textit{Top:} The \bspline model compared to \fullpop with fixed (solid) and unfixed (dotted) nodes. \textit{Bottom:} A higher-resolution \bspline model with fixed (solid) and unfixed (dotted) nodes.}
    \label{fig:bspline_node_systematics}
\end{figure}

Figure~\ref{fig:MassModels} compares the reconstructed source-frame primary and secondary mass distributions obtained from spectral siren analyses with our three different mass models.
Figure~\ref{fig:bspline_node_systematics} focuses on the baseline \bspline model, showing how the reconstructed mass spectrum changes under variations of its default configuration with a higher resolution of splines and with fixed knots positions; versus our baseline configuration.
In the fixed-knots configuration, we place 17 knots uniformly in $\log_{10}$ space between $0.7$ and $300\,M_{\odot}$, so that the knot spacing grows with mass, yielding finer resolution at low masses. The high-resolution configuration uses 31 knots with the same $\log_{10}$ spacing over the same mass range.

\subsection{$w$CDM results}
\label{app:w0cdm}

\begin{figure}[t]
        \centering
        \includegraphics[width=0.7\linewidth]{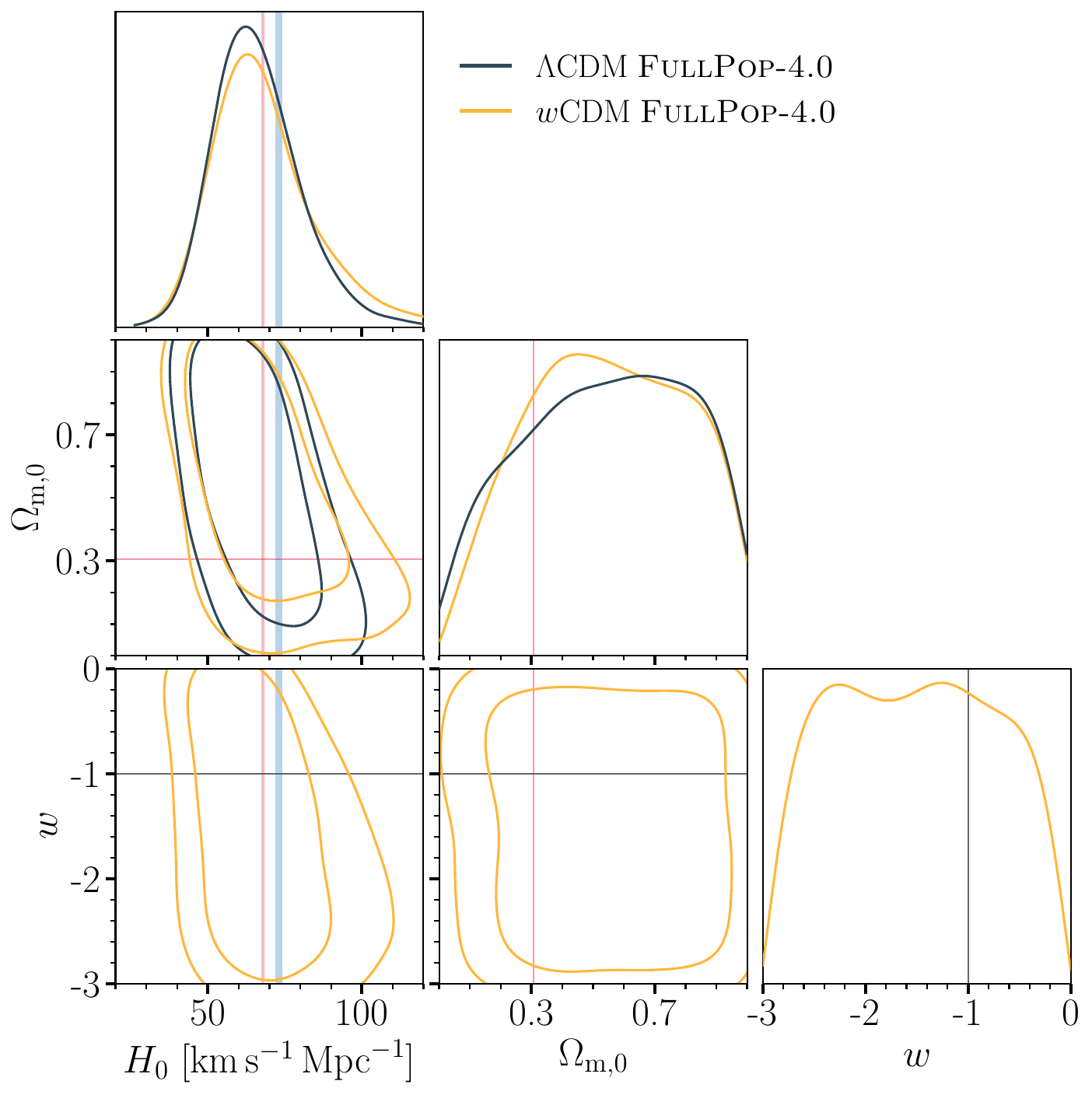}
        \caption{ 
Reduced corner plot of the $\Lambda$CDM and $w$CDM parametrizations, displaying the Hubble constant $H_0$, the matter-density parameter $\Omega_{\rm m,0}$, and the dark EoS parameter $w$. They are obtained with the spectral siren inference assuming the \fullpop mass model. Contours indicate the 68.3\% and 90\% CR. Additional lines indicate the 68.3\% CI constraints inferred from Planck \citep[red;][]{Planck:2015fie} and SH0ES \citep[blue;][]{Riess:2021jrx}.} 
        \label{fig:Om0_corner}
\end{figure}

Figure~\ref{fig:Om0_corner} compares the posterior distribution recovered assuming a $w$CDM scenario in the plane $H_0$\textendash$\Omega_{\rm m,0}$\textendash$w$ versus the flat-$\Lambda$CDM one.

\subsection{Prior effects for MG results}
\label{subsec:MG_prior_systematics}
\begin{figure*}
    \centering
    \includegraphics[width=0.45\textwidth]{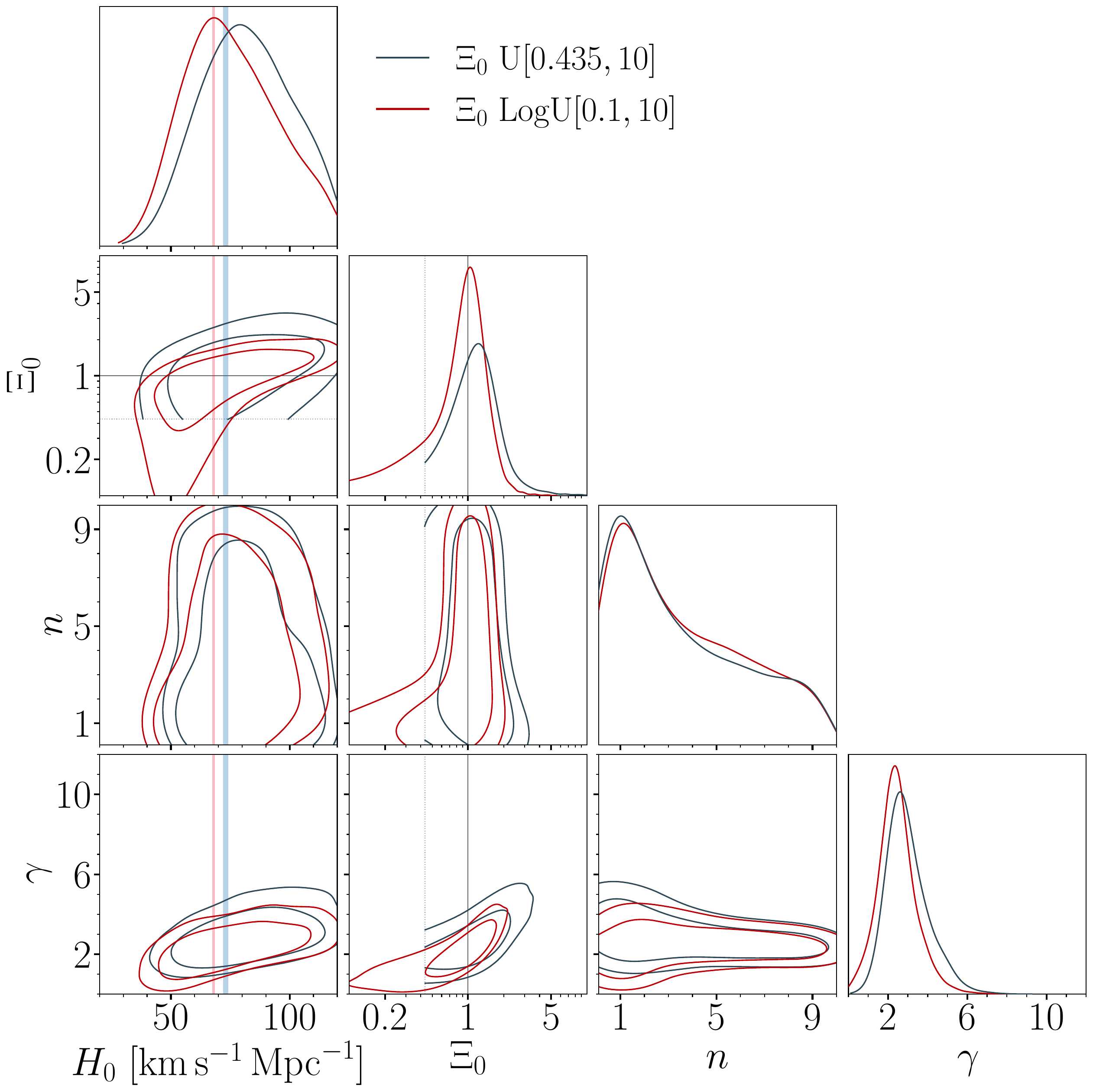}
    \hfill
    \includegraphics[width=0.45\textwidth]{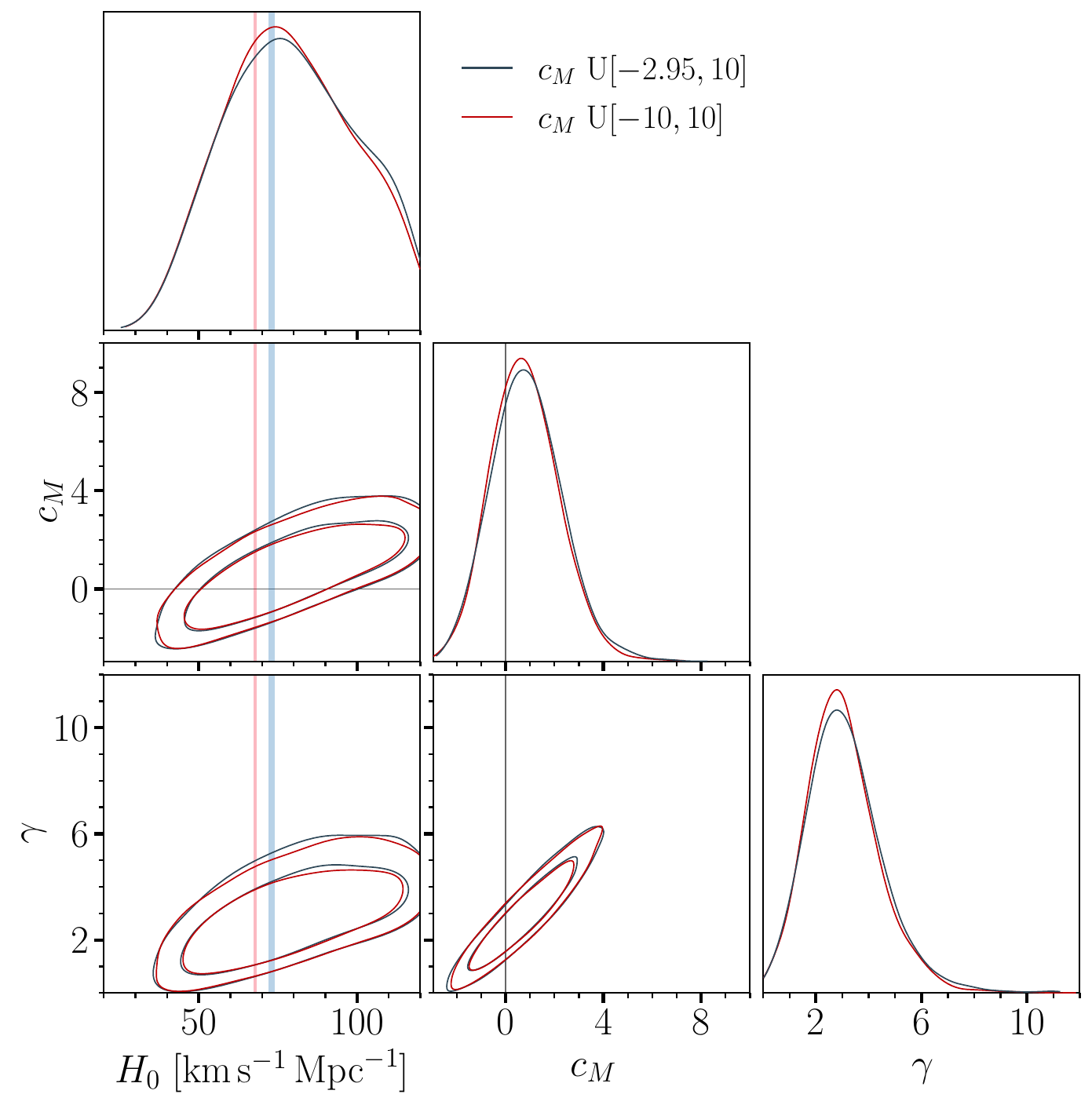}
    \caption{Reduced corner plots of the MG parametrizations $\Xi_0$--$n$ (left), and $c_M$ (right), displaying the Hubble constant $H_0$, the MG parameters, and the merger rate slope $\gamma$, comparing prior configurations. The dotted line shows the lower limit of the stricter $\Xi_0$ prior. Contours indicate the $68.3\%$ and $90\%$ CR. Additional lines indicate the GR limit and $H_0$ measurements from Planck \citep[red;][]{Planck:2015fie} and SH0ES \citep[blue;][]{Riess:2021jrx}.}
    \label{fig:mg_cornerplots_priors}
\end{figure*}

Figure~\ref{fig:mg_cornerplots_priors} displays the effect of prior configurations in the context of strongly-parametrized MG models. In particular, we compare our baseline prior for MG analyses with previous used narrower priors. We find that the $\alpha_M$ inference is mainly unchanged, while the $\Xi_0\text{\textendash}n$ is sensitive to the choice of prior on $\Xi_0$.

\subsection{$c_M$\textendash$\Xi_0$ mapping}
The $\Xi_0$--$n$ parametrization directly describes the redshift evolution of the distance ratio. In contrast, in the $\alpha_M$ parametrization, the observable distance ratio is related to the integral of the function $\alpha_M(z)$, which encodes deviations from GR.
As long as the dark energy density $\Omega_\Lambda(z)$ causes the integral in Equation~\eqref{eq:aM_param} to saturate at large redshift, the resulting distance ratio exhibits the same qualitative behavior as described by Equation~\eqref{eq:Xi_parametrization_dl}. The two parametrizations can be matched analytically at $z\to\infty$ and $z\sim0$, as given in Equation~\eqref{eq:Xi0_to_cM_relation}.

\begin{figure}[t!]
    \centering
    \includegraphics[width=0.6\columnwidth]{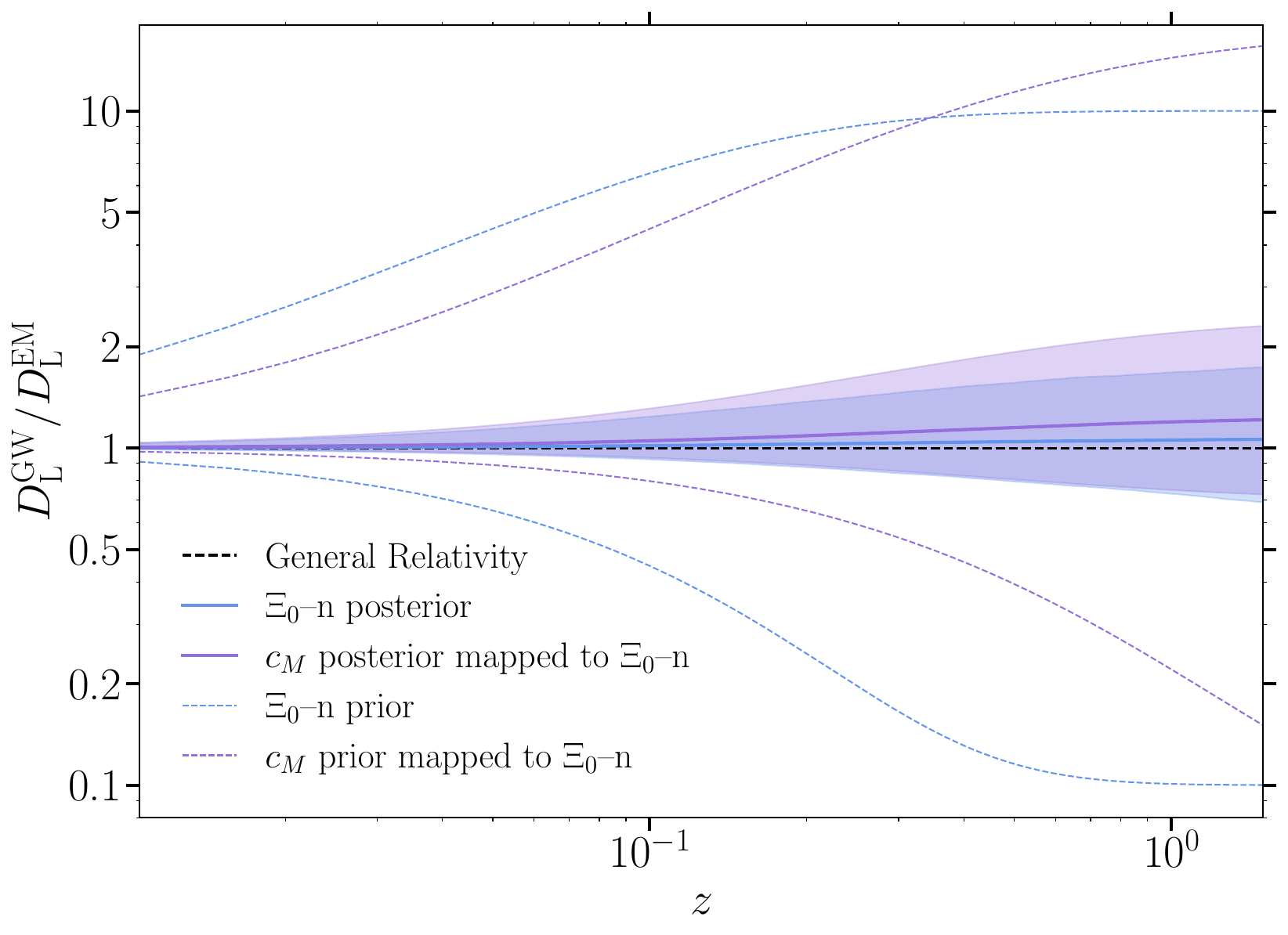}
    \caption{Reconstructed ratio $\DLGW/\DLEM$ as a function of cosmological redshift $z$, for the $\Xi_0$--$n$ results and the $\alpha_M$ results mapped to $\Xi_0$--$n$.
	The contours show the 90\% \ac{CI} with median (solid curve) reconstructed from spectral siren analyses with the \fullpop mass model. The dotted lines show the prior boundaries. The black dashed curve represents the \ac{GR} limit.}
    \label{fig:dgw_ratio_mapping}
\end{figure}

Mapped into the $\Xi_0$--$n$ parametrization and reweighted to ensure a uniform prior in $\Xi_0$, the $c_M$ posteriors produce $\Xi_0$ = \MGxiMappingSixtySixReweighted, which is highly consistent with the fiducial results, $\Xi_0$=\MGxiSpectralFullPopgwtcsixsixty. We find that the $\Xi_0$--n results are however \MGxiMappingSixtySixImprovementXiwrtXiMapping \% more constraining than the $c_M$ results mapped onto the $\Xi_0$--n parametrization. Figure~\ref{fig:dgw_ratio_mapping} shows the result of the mapping and confirms the consistency between the two parametrizations. In this figure, the posteriors are not reweighted, so it also illustrates the different functional forms induced by the two parametrizations, as represented by their priors. 

\bibliography{}

\begin{thebibliography}{}
\expandafter\ifx\csname natexlab\endcsname\relax\def\natexlab#1{#1}\fi
\providecommand{\url}[1]{\href{#1}{#1}}
\providecommand{\dodoi}[1]{doi:~\href{http://doi.org/#1}{\nolinkurl{#1}}}
\providecommand{\doeprint}[1]{\href{http://ascl.net/#1}{\nolinkurl{http://ascl.net/#1}}}
\providecommand{\doarXiv}[1]{\href{https://arxiv.org/abs/#1}{\nolinkurl{https://arxiv.org/abs/#1}}}

\bibitem[{Abac {et~al.}(2026)}]{ET:2025xjr}
Abac, A., {et~al.} 2026, JCAP, 03, 081, \dodoi{10.1088/1475-7516/2026/03/081}

\bibitem[{{Abac} {et~al.}(2026{\natexlab{a}}){Abac}, {Abouelfettouh}, {Acernese}, {et~al.}}]{GWTC:Introduction}
{Abac}, A.~G., {Abouelfettouh}, I., {Acernese}, F., {et~al.} 2026{\natexlab{a}}, To be published in this issue.
\newblock \url{https://dcc.ligo.org/LIGO-P2600193/public}

\bibitem[{{Abac} {et~al.}(2026{\natexlab{b}}){Abac}, {Abouelfettouh}, {Acernese}, {et~al.}}]{GWTC:Results}
---. 2026{\natexlab{b}}, To be published in this issue.
\newblock \url{https://dcc.ligo.org/LIGO-P2600202/public}

\bibitem[{{Abac} {et~al.}(2026{\natexlab{c}}){Abac}, {Abouelfettouh}, {Acernese}, {et~al.}}]{GWTC:AstroDist}
---. 2026{\natexlab{c}}, To be published in this issue.
\newblock \url{https://dcc.ligo.org/LIGO-P2600507/public}

\bibitem[{{Abac} {et~al.}(2026{\natexlab{d}}){Abac}, {Abouelfettouh}, {Acernese}, {et~al.}}]{GWTC:Methods}
---. 2026{\natexlab{d}}, To be published in this issue.
\newblock \url{https://dcc.ligo.org/LIGO-P2600205/public}

\bibitem[{Abac {et~al.}(2026)Abac, Abouelfettouh, Acernese, {et~al.}}]{GWTC:ObsScenario}
Abac, A.~G., Abouelfettouh, I., Acernese, F., {et~al.} 2026.
\newblock \url{https://dcc.ligo.org/LIGO-G2002127/public}

\bibitem[{{Abac} {et~al.}(2026){Abac}, {Abouelfettouh}, {Acernese}, {et~al.}}]{OpenData}
{Abac}, A.~G., {Abouelfettouh}, I., {Acernese}, F., {et~al.} 2026, To be published in this issue.
\newblock \url{https://dcc.ligo.org/LIGO-P2600344/public}

\bibitem[{Abac {et~al.}(2024)}]{LIGOScientific:2024elc}
Abac, A.~G., {et~al.} 2024, Astrophys. J. Lett., 970, L34, \dodoi{10.3847/2041-8213/ad5beb}

\bibitem[{Abac {et~al.}(2025)}]{LIGOScientific:2025rsn}
---. 2025, Astrophys. J. Lett., 993, L25, \dodoi{10.3847/2041-8213/ae0c9c}

\bibitem[{Abac {et~al.}(2026{\natexlab{a}})}]{LIGOScientific:2025jau}
---. 2026{\natexlab{a}}, Astrophys. J. Lett., 1007, L17, \dodoi{10.3847/2041-8213/ae69dd}

\bibitem[{Abac {et~al.}(2026{\natexlab{b}})}]{LIGOScientific:2026uyd}
---. 2026{\natexlab{b}}.
\newblock \doarXiv{2605.27227}

\bibitem[{Abac {et~al.}(2026{\natexlab{c}})}]{LIGOScientific:2025pvj}
---. 2026{\natexlab{c}}, Astrophys. J. Lett., 1005, L51, \dodoi{10.3847/2041-8213/ae771e}

\bibitem[{Abac {et~al.}(2026{\natexlab{d}})}]{LIGOScientific:2026ctl}
---. 2026{\natexlab{d}}.
\newblock \doarXiv{2605.27226}

\bibitem[{Abac {et~al.}(2026{\natexlab{e}})}]{LIGOScientific:2026sit}
---. 2026{\natexlab{e}}.
\newblock \doarXiv{2605.27223}

\bibitem[{Abac {et~al.}(2026{\natexlab{f}})}]{LIGOScientific:2026wfs}
---. 2026{\natexlab{f}}.
\newblock \doarXiv{2605.27225}

\bibitem[{Abbott {et~al.}(2017{\natexlab{a}})}]{LIGOScientific:2017vwq}
Abbott, B.~P., {et~al.} 2017{\natexlab{a}}, Phys. Rev. Lett., 119, 161101, \dodoi{10.1103/PhysRevLett.119.161101}

\bibitem[{Abbott {et~al.}(2017{\natexlab{b}})}]{LIGOScientific:2017adf}
---. 2017{\natexlab{b}}, Nature, 551, 85, \dodoi{10.1038/nature24471}

\bibitem[{Abbott {et~al.}(2017{\natexlab{c}})}]{LIGOScientific:2017zic}
---. 2017{\natexlab{c}}, Astrophys. J. Lett., 848, L13, \dodoi{10.3847/2041-8213/aa920c}

\bibitem[{Abbott {et~al.}(2019)}]{LIGOScientific:2018jsj}
---. 2019, Astrophys. J. Lett., 882, L24, \dodoi{10.3847/2041-8213/ab3800}

\bibitem[{Abbott {et~al.}(2021{\natexlab{a}})}]{LIGOScientific:2019zcs}
---. 2021{\natexlab{a}}, Astrophys. J., 909, 218, \dodoi{10.3847/1538-4357/abdcb7}

\bibitem[{Abbott {et~al.}(2021{\natexlab{b}})}]{LIGOScientific:2020kqk}
Abbott, R., {et~al.} 2021{\natexlab{b}}, Astrophys. J. Lett., 913, L7, \dodoi{10.3847/2041-8213/abe949}

\bibitem[{Abbott {et~al.}(2023{\natexlab{a}})}]{LIGOScientific:2021aug}
---. 2023{\natexlab{a}}, Astrophys. J., 949, 76, \dodoi{10.3847/1538-4357/ac74bb}

\bibitem[{Abbott {et~al.}(2023{\natexlab{b}})}]{KAGRA:2021duu}
---. 2023{\natexlab{b}}, Phys. Rev. X, 13, 011048, \dodoi{10.1103/PhysRevX.13.011048}

\bibitem[{Abbott {et~al.}(2005)}]{DES:2005dhi}
Abbott, T., {et~al.} 2005.
\newblock \doarXiv{astro-ph/0510346}

\bibitem[{Abbott {et~al.}(2026{\natexlab{a}})}]{DES:2026fyc}
Abbott, T. M.~C., {et~al.} 2026{\natexlab{a}}.
\newblock \doarXiv{2601.14559}

\bibitem[{Abbott {et~al.}(2026{\natexlab{b}})}]{DES:Multiprobe_2026}
---. 2026{\natexlab{b}}.
\newblock \doarXiv{2611.00415}

\bibitem[{Adams {et~al.}(2016)Adams, Buskulic, Germain, Guidi, Marion, Montani, Mours, Piergiovanni, \& Wang}]{Adams:2015ulm}
Adams, T., Buskulic, D., Germain, V., {et~al.} 2016, Class. Quant. Grav., 33, 175012, \dodoi{10.1088/0264-9381/33/17/175012}

\bibitem[{Ade {et~al.}(2016)}]{Planck:2015fie}
Ade, P. A.~R., {et~al.} 2016, Astron. Astrophys., 594, A13, \dodoi{10.1051/0004-6361/201525830}

\bibitem[{Adhikari {et~al.}(2020)Adhikari, Fishbach, Holz, Wechsler, \& Fang}]{Adhikari:2020wpn}
Adhikari, S., Fishbach, M., Holz, D.~E., Wechsler, R.~H., \& Fang, Z. 2020, Astrophys. J., 905, 21, \dodoi{10.3847/1538-4357/abbfb7}

\bibitem[{Afroz \& Mukherjee(2024{\natexlab{a}})}]{Afroz:2024joi}
Afroz, S., \& Mukherjee, S. 2024{\natexlab{a}}, Mon. Not. Roy. Astron. Soc., 534, 1283, \dodoi{10.1093/mnras/stae2139}

\bibitem[{Afroz \& Mukherjee(2024{\natexlab{b}})}]{Afroz:2023ndy}
---. 2024{\natexlab{b}}, Mon. Not. Roy. Astron. Soc., 530, 3812, \dodoi{10.1093/mnras/stae951}

\bibitem[{Afroz \& Mukherjee(2025)}]{Afroz:2025xpp}
---. 2025.
\newblock \doarXiv{2509.25356}

\bibitem[{Agapito {et~al.}(2026)Agapito, De~Renzis, \& Mancarella}]{Agapito:2026kak}
Agapito, A., De~Renzis, V., \& Mancarella, M. 2026, Phys. Rev. D, 114, 063503, \dodoi{10.1103/jk7y-ddyb}

\bibitem[{Agapito \& Mancarella(2026)}]{Agapito:2026pbb}
Agapito, A., \& Mancarella, M. 2026.
\newblock \doarXiv{2609.38110}

\bibitem[{Agarwal {et~al.}(2025)}]{Agarwal:2024hld}
Agarwal, A., {et~al.} 2025, Astrophys. J., 987, 47, \dodoi{10.3847/1538-4357/adda3a}

\bibitem[{Aghamousa {et~al.}(2016)}]{DESI:2016fyo}
Aghamousa, A., {et~al.} 2016.
\newblock \doarXiv{1611.00036}

\bibitem[{Aghanim {et~al.}(2020)}]{Planck:2018vyg}
Aghanim, N., {et~al.} 2020, Astron. Astrophys., 641, A6, \dodoi{10.1051/0004-6361/201833910}

\bibitem[{Alfradique {et~al.}(2026)Alfradique, Bom, Teixeira, \& Santos}]{Alfradique:2026dsq}
Alfradique, V., Bom, C.~R., Teixeira, G., \& Santos, A. 2026, Improved constraint on the Hubble constant from dark sirens with LIGO/Virgo/KAGRA O4a.
\newblock \doarXiv{2603.20195}

\bibitem[{Alfradique {et~al.}(2024)Alfradique, Bom, Palmese, Teixeira, Santana-Silva, Drlica-Wagner, Riley, Martínez-Vázquez, Sand, Stringfellow, Medina, Carballo-Bello, Choi, Esteves, Limberg, Mutlu-Pakdil, Noël, Pace, Sakowska, \& Wu}]{Alfradique:2023giv}
Alfradique, V., Bom, C.~R., Palmese, A., {et~al.} 2024, Mon. Not. Roy. Astron. Soc., 528, 3249, \dodoi{10.1093/mnras/stae086}

\bibitem[{Allen {et~al.}(2012)Allen, Anderson, Brady, Brown, \& Creighton}]{Allen:2005fk}
Allen, B., Anderson, W.~G., Brady, P.~R., Brown, D.~A., \& Creighton, J. D.~E. 2012, Phys. Rev. D, 85, 122006, \dodoi{10.1103/PhysRevD.85.122006}

\bibitem[{All{\'e}n{\'e} {et~al.}(2025)}]{Allene:2025saz}
All{\'e}n{\'e}, C., {et~al.} 2025, Class. Quant. Grav., 42, 105009, \dodoi{10.1088/1361-6382/add234}

\bibitem[{Amendola {et~al.}(2018)Amendola, Sawicki, Kunz, \& Saltas}]{Amendola:2017ovw}
Amendola, L., Sawicki, I., Kunz, M., \& Saltas, I.~D. 2018, JCAP, 08, 030, \dodoi{10.1088/1475-7516/2018/08/030}

\bibitem[{{Andrade-Oliveira} {et~al.}(2026){Andrade-Oliveira}, {Sanchez-Cid}, {Laghi}, \& {Soares-Santos}}]{Multiprobe:Andrade}
{Andrade-Oliveira}, F., {Sanchez-Cid}, D., {Laghi}, D., \& {Soares-Santos}, M. 2026, \aap, 709, L14, \dodoi{10.1051/0004-6361/202659044}

\bibitem[{Antonini {et~al.}(2025)Antonini, Romero-Shaw, \& Callister}]{Antonini:2024het}
Antonini, F., Romero-Shaw, I.~M., \& Callister, T. 2025, Phys. Rev. Lett., 134, 011401, \dodoi{10.1103/PhysRevLett.134.011401}

\bibitem[{Artale {et~al.}(2019)Artale, Mapelli, Giacobbo, Sabha, Spera, Santoliquido, \& Bressan}]{Artale:2019doq}
Artale, M.~C., Mapelli, M., Giacobbo, N., {et~al.} 2019, Mon. Not. Roy. Astron. Soc., 487, 1675, \dodoi{10.1093/mnras/stz1382}

\bibitem[{Ashton {et~al.}(2019)}]{Ashton:2018jfp}
Ashton, G., {et~al.} 2019, Astrophys. J. Suppl., 241, 27, \dodoi{10.3847/1538-4365/ab06fc}

\bibitem[{Aubin {et~al.}(2021)}]{Aubin:2020goo}
Aubin, F., {et~al.} 2021, Class. Quant. Grav., 38, 095004, \dodoi{10.1088/1361-6382/abe913}

\bibitem[{Baker \& Harrison(2021)}]{Baker:2020apq}
Baker, T., \& Harrison, I. 2021, JCAP, 01, 068, \dodoi{10.1088/1475-7516/2021/01/068}

\bibitem[{Bechtol {et~al.}(2025)}]{DES:2025key}
Bechtol, K., {et~al.} 2025.
\newblock \doarXiv{2501.05739}

\bibitem[{Beirnaert {et~al.}(2025)Beirnaert, Dálya, \& Ghosh}]{Beirnaert:2025}
Beirnaert, F., Dálya, G., \& Ghosh, A. 2025, Mon. Not. Roy. Astron. Soc., 542, 3346–3353, \dodoi{10.1093/mnras/staf1432}

\bibitem[{Belgacem {et~al.}(2019{\natexlab{a}})Belgacem, Dirian, Foffa, Howell, Maggiore, \& Regimbau}]{Belgacem:2019tbw}
Belgacem, E., Dirian, Y., Foffa, S., {et~al.} 2019{\natexlab{a}}, JCAP, 08, 015, \dodoi{10.1088/1475-7516/2019/08/015}

\bibitem[{Belgacem {et~al.}(2018{\natexlab{a}})Belgacem, Dirian, Foffa, \& Maggiore}]{Belgacem:2018lbp}
Belgacem, E., Dirian, Y., Foffa, S., \& Maggiore, M. 2018{\natexlab{a}}, Phys. Rev. D, 98, 023510, \dodoi{10.1103/PhysRevD.98.023510}

\bibitem[{Belgacem {et~al.}(2018{\natexlab{b}})Belgacem, Dirian, Foffa, \& Maggiore}]{Belgacem:2017ihm}
---. 2018{\natexlab{b}}, Phys. Rev. D, 97, 104066, \dodoi{10.1103/PhysRevD.97.104066}

\bibitem[{Belgacem {et~al.}(2019{\natexlab{b}})}]{LISACosmologyWorkingGroup:2019mwx}
Belgacem, E., {et~al.} 2019{\natexlab{b}}, JCAP, 07, 024, \dodoi{10.1088/1475-7516/2019/07/024}

\bibitem[{Bellini {et~al.}(2016)Bellini, Cuesta, Jimenez, \& Verde}]{Bellini:2015xja}
Bellini, E., Cuesta, A.~J., Jimenez, R., \& Verde, L. 2016, JCAP, 02, 053, \dodoi{10.1088/1475-7516/2016/06/E01}

\bibitem[{Bellini \& Sawicki(2014)}]{Bellini:2014fua}
Bellini, E., \& Sawicki, I. 2014, JCAP, 07, 050, \dodoi{10.1088/1475-7516/2014/07/050}

\bibitem[{Beltran~Jimenez {et~al.}(2016)Beltran~Jimenez, Piazza, \& Velten}]{BeltranJimenez:2015sgd}
Beltran~Jimenez, J., Piazza, F., \& Velten, H. 2016, Phys. Rev. Lett., 116, 061101, \dodoi{10.1103/PhysRevLett.116.061101}

\bibitem[{Berti {et~al.}(2026)Berti, Crescimbeni, Franciolini, Mastrogiovanni, Pani, \& Pierra}]{Berti:2025usa}
Berti, E., Crescimbeni, F., Franciolini, G., {et~al.} 2026, Phys. Rev. D, 113, 043048, \dodoi{10.1103/3mb7-vnft}

\bibitem[{Besuner {et~al.}(2025)}]{Spec-S5:2025uom}
Besuner, R., {et~al.} 2025.
\newblock \doarXiv{2503.07923}

\bibitem[{Biscoveanu {et~al.}(2022)Biscoveanu, Callister, Haster, Ng, Vitale, \& Farr}]{Biscoveanu:2022qac}
Biscoveanu, S., Callister, T.~A., Haster, C.-J., {et~al.} 2022, Astrophys. J. Lett., 932, L19, \dodoi{10.3847/2041-8213/ac71a8}

\bibitem[{Bom {et~al.}(2024)Bom, Alfradique, Palmese, Teixeira, Santana-Silva, Santos, \& Darc}]{Bom:2024afj}
Bom, C.~R., Alfradique, V., Palmese, A., {et~al.} 2024, Mon. Not. Roy. Astron. Soc., 535, 961, \dodoi{10.1093/mnras/stae2390}

\bibitem[{Borghi {et~al.}(2024)Borghi, Mancarella, Moresco, Tagliazucchi, Iacovelli, Cimatti, \& Maggiore}]{Borghi:2023opd}
Borghi, N., Mancarella, M., Moresco, M., {et~al.} 2024, Astrophys. J., 964, 191, \dodoi{10.3847/1538-4357/ad20eb}

\bibitem[{Borghi {et~al.}(2026)Borghi, Moresco, Tagliazucchi, \& Cuomo}]{Borghi:2025pav}
Borghi, N., Moresco, M., Tagliazucchi, M., \& Cuomo, G. 2026, Astron. Astrophys., 706, A199, \dodoi{10.1051/0004-6361/202557354}

\bibitem[{Branchesi {et~al.}(2023)}]{Branchesi:2023mws}
Branchesi, M., {et~al.} 2023, JCAP, 07, 068, \dodoi{10.1088/1475-7516/2023/07/068}

\bibitem[{Broekgaarden {et~al.}(2022)}]{Broekgaarden:2021efa}
Broekgaarden, F.~S., {et~al.} 2022, Mon. Not. Roy. Astron. Soc., 516, 5737, \dodoi{10.1093/mnras/stac1677}

\bibitem[{Callister {et~al.}(2021)Callister, Haster, Ng, Vitale, \& Farr}]{Callister:2021fpo}
Callister, T.~A., Haster, C.-J., Ng, K. K.~Y., Vitale, S., \& Farr, W.~M. 2021, Astrophys. J. Lett., 922, L5, \dodoi{10.3847/2041-8213/ac2ccc}

\bibitem[{Cannon {et~al.}(2020)}]{Cannon:2020qnf}
Cannon, K., {et~al.} 2020.
\newblock \doarXiv{2010.05082}

\bibitem[{Chen {et~al.}(2024{\natexlab{a}})Chen, Gray, \& Baker}]{Chen:2023wpj}
Chen, A., Gray, R., \& Baker, T. 2024{\natexlab{a}}, JCAP, 02, 035, \dodoi{10.1088/1475-7516/2024/02/035}

\bibitem[{Chen {et~al.}(2024{\natexlab{b}})Chen, Ezquiaga, \& Gupta}]{Chen:2024gdn}
Chen, H.-Y., Ezquiaga, J.~M., \& Gupta, I. 2024{\natexlab{b}}, Class. Quant. Grav., 41, 125004, \dodoi{10.1088/1361-6382/ad424f}

\bibitem[{Chen {et~al.}(2018)Chen, Fishbach, \& Holz}]{Chen:2017rfc}
Chen, H.-Y., Fishbach, M., \& Holz, D.~E. 2018, Nature, 562, 545, \dodoi{10.1038/s41586-018-0606-0}

\bibitem[{Chen {et~al.}(2024{\natexlab{c}})Chen, Talbot, \& Chase}]{Chen:2023dgw}
Chen, H.-Y., Talbot, C., \& Chase, E.~A. 2024{\natexlab{c}}, Phys. Rev. Lett., 132, 191003, \dodoi{10.1103/PhysRevLett.132.191003}

\bibitem[{Chen \& Guestrin(2016)}]{Chen:2016btl}
Chen, T., \& Guestrin, C. 2016, \dodoi{10.1145/2939672.2939785}

\bibitem[{Chernoff \& Finn(1993)}]{Chernoff:1993th}
Chernoff, D.~F., \& Finn, L.~S. 1993, Astrophys. J. Lett., 411, L5, \dodoi{10.1086/186898}

\bibitem[{Chudaykin {et~al.}(2025)Chudaykin, Kunz, \& Carron}]{Chudaykin:2025gdn}
Chudaykin, A., Kunz, M., \& Carron, J. 2025, Phys. Rev. D, 112, 083537, \dodoi{10.1103/9zjh-8htv}

\bibitem[{Colangeli {et~al.}(2026)Colangeli, Leyde, Baker, \& Chen}]{Colangeli:2026kbi}
Colangeli, E., Leyde, K., Baker, T., \& Chen, A. 2026.
\newblock \doarXiv{2608.18310}

\bibitem[{Colleoni {et~al.}(2025)Colleoni, Vidal, Garc{\'\i}a-Quir{\'o}s, Ak{\c{c}}ay, \& Bera}]{Colleoni:2024knd}
Colleoni, M., Vidal, F. A.~R., Garc{\'\i}a-Quir{\'o}s, C., Ak{\c{c}}ay, S., \& Bera, S. 2025, Phys. Rev. D, 111, 104019, \dodoi{10.1103/PhysRevD.111.104019}

\bibitem[{Colombo {et~al.}(2026)Colombo, Triscari-Benimav{\`o}, \& Mastrogiovanni}]{Colombo:2026xkj}
Colombo, A., Triscari-Benimav{\`o}, S., \& Mastrogiovanni, S. 2026.
\newblock \doarXiv{2609.12053}

\bibitem[{Cornish \& Littenberg(2015)}]{Cornish:2014kda}
Cornish, N.~J., \& Littenberg, T.~B. 2015, Class. Quant. Grav., 32, 135012, \dodoi{10.1088/0264-9381/32/13/135012}

\bibitem[{Cornish {et~al.}(2021)Cornish, Littenberg, B{\'e}csy, Chatziioannou, Clark, Ghonge, \& Millhouse}]{Cornish:2020dwh}
Cornish, N.~J., Littenberg, T.~B., B{\'e}csy, B., {et~al.} 2021, Phys. Rev. D, 103, 044006, \dodoi{10.1103/PhysRevD.103.044006}

\bibitem[{Cross-Parkin {et~al.}(2025)Cross-Parkin, Howlett, Davis, \& Khetan}]{Cross-Parkin:2025xwf}
Cross-Parkin, M.~L., Howlett, C., Davis, T.~M., \& Khetan, N. 2025, Dark sirens and the impact of redshift precision.
\newblock \doarXiv{2502.17747}

\bibitem[{Dal~Canton {et~al.}(2014)}]{DalCanton:2014hxh}
Dal~Canton, T., {et~al.} 2014, Phys. Rev. D, 90, 082004, \dodoi{10.1103/PhysRevD.90.082004}

\bibitem[{Dalal {et~al.}(2006)Dalal, Holz, Hughes, \& Jain}]{Dalal:2006qt}
Dalal, N., Holz, D.~E., Hughes, S.~A., \& Jain, B. 2006, Phys. Rev. D, 74, 063006, \dodoi{10.1103/PhysRevD.74.063006}

\bibitem[{Dalang \& Baker(2024)}]{Dalang:2023ehp}
Dalang, C., \& Baker, T. 2024, JCAP, 02, 024, \dodoi{10.1088/1475-7516/2024/02/024}

\bibitem[{Dalang {et~al.}(2024)Dalang, Fiorini, \& Baker}]{Dalang:2024gfk}
Dalang, C., Fiorini, B., \& Baker, T. 2024.
\newblock \doarXiv{2410.03275}

\bibitem[{D{\'a}lya {et~al.}(2018)D{\'a}lya, Galg{\'o}czi, Dobos, Frei, Heng, Macas, Messenger, Raffai, \& de~Souza}]{Dalya:2018cnd}
D{\'a}lya, G., Galg{\'o}czi, G., Dobos, L., {et~al.} 2018, Mon. Not. Roy. Astron. Soc., 479, 2374, \dodoi{10.1093/mnras/sty1703}

\bibitem[{D{\'a}lya {et~al.}(2022)}]{Dalya:2021ewn}
D{\'a}lya, G., {et~al.} 2022, Mon. Not. Roy. Astron. Soc., 514, 1403, \dodoi{10.1093/mnras/stac1443}

\bibitem[{Davies {et~al.}(2020)Davies, Dent, T{\'a}pai, Harry, McIsaac, \& Nitz}]{Davies:2020tsx}
Davies, G.~S., Dent, T., T{\'a}pai, M., {et~al.} 2020, Phys. Rev. D, 102, 022004, \dodoi{10.1103/PhysRevD.102.022004}

\bibitem[{{de Boor}(1972)}]{DEBOOR197250}
{de Boor}, C. 1972, Journal of Approximation Theory, 6, 50, \dodoi{https://doi.org/10.1016/0021-9045(72)90080-9}

\bibitem[{{de Jong} {et~al.}(2019){de Jong}, {Agertz}, {Berbel}, {Aird}, {Alexander}, {Amarsi}, {Anders}, {Andrae}, {Ansarinejad}, {Ansorge}, \& et~al.}]{2019Msngr.175....3D}
{de Jong}, R.~S., {Agertz}, O., {Berbel}, A.~A., {et~al.} 2019, The Messenger, 175, 3, \dodoi{10.18727/0722-6691/5117}

\bibitem[{De~Renzis {et~al.}(2026)De~Renzis, Agapito, \& Mancarella}]{DeRenzis:2026hcp}
De~Renzis, V., Agapito, A., \& Mancarella, M. 2026.
\newblock \doarXiv{2610.10535}

\bibitem[{Deffayet {et~al.}(2011)Deffayet, Gao, Steer, \& Zahariade}]{Deffayet:2011gz}
Deffayet, C., Gao, X., Steer, D.~A., \& Zahariade, G. 2011, Phys. Rev. D, 84, 064039, \dodoi{10.1103/PhysRevD.84.064039}

\bibitem[{Del~Pozzo(2012)}]{DelPozzo:2011vcw}
Del~Pozzo, W. 2012, Phys. Rev. D, 86, 043011, \dodoi{10.1103/PhysRevD.86.043011}

\bibitem[{Dhani {et~al.}(2026)Dhani, Gair, \& Buonanno}]{Dhani:2025xgt}
Dhani, A., Gair, J., \& Buonanno, A. 2026, Phys. Rev. D, 114, 104019, \dodoi{10.1103/p4cs-y5d4}

\bibitem[{Dhani {et~al.}(2025)Dhani, V{\"o}lkel, Buonanno, Estelles, Gair, Pfeiffer, Pompili, \& Toubiana}]{Dhani:2024jja}
Dhani, A., V{\"o}lkel, S.~H., Buonanno, A., {et~al.} 2025, Phys. Rev. X, 15, 031036, \dodoi{10.1103/5pks-qz6b}

\bibitem[{Drlica-Wagner {et~al.}(2021)}]{AstroDataLab:2021smn}
Drlica-Wagner, A., {et~al.} 2021, Astrophys. J. Supp., 256, 2, \dodoi{10.3847/1538-4365/ac079d}

\bibitem[{Drlica-Wagner {et~al.}(2022)}]{DELVE:2022wbh}
---. 2022, Astrophys. J. Suppl., 261, 38, \dodoi{10.3847/1538-4365/ac78eb}

\bibitem[{Dupletsa {et~al.}(2026)}]{Dupletsa:2026uqs}
Dupletsa, U., {et~al.} 2026.
\newblock \doarXiv{2605.12606}

\bibitem[{Edelman {et~al.}(2022)Edelman, Doctor, Godfrey, \& Farr}]{Edelman:2021zkw}
Edelman, B., Doctor, Z., Godfrey, J., \& Farr, B. 2022, Astrophys. J., 924, 101, \dodoi{10.3847/1538-4357/ac3667}

\bibitem[{Edelman {et~al.}(2023)Edelman, Farr, \& Doctor}]{Edelman:2022ydv}
Edelman, B., Farr, B., \& Doctor, Z. 2023, Astrophys. J., 946, 16, \dodoi{10.3847/1538-4357/acb5ed}

\bibitem[{Essick(2023)}]{Essick:2023toz}
Essick, R. 2023, Phys. Rev. D, 108, 043011, \dodoi{10.1103/PhysRevD.108.043011}

\bibitem[{Essick \& Farr(2022)}]{Essick:2022ojx}
Essick, R., \& Farr, W. 2022.
\newblock \doarXiv{2204.00461}

\bibitem[{{Essick} {et~al.}(2020){Essick}, {Godwin}, {Hanna}, {Blackburn}, \& {Katsavounidis}}]{Essick:2020qpo}
{Essick}, R., {Godwin}, P., {Hanna}, C., {Blackburn}, L., \& {Katsavounidis}, E. 2020, Machine Learning: Science and Technology, 2, 015004, \dodoi{10.1088/2632-2153/abab5f}

\bibitem[{Essick {et~al.}(2025)}]{Essick:2025zed}
Essick, R., {et~al.} 2025, Phys. Rev. D, 112, 102001, \dodoi{10.1103/44x3-hv3y}

\bibitem[{Ezquiaga(2021)}]{Ezquiaga:2021ayr}
Ezquiaga, J.~M. 2021, Phys. Lett. B, 822, 136665, \dodoi{10.1016/j.physletb.2021.136665}

\bibitem[{Ezquiaga \& Holz(2021)}]{Ezquiaga:2020tns}
Ezquiaga, J.~M., \& Holz, D.~E. 2021, Astrophys. J. Lett., 909, L23, \dodoi{10.3847/2041-8213/abe638}

\bibitem[{Ezquiaga \& Holz(2022)}]{Ezquiaga:2022zkx}
---. 2022, Phys. Rev. Lett., 129, 061102, \dodoi{10.1103/PhysRevLett.129.061102}

\bibitem[{Fairhurst(2009)}]{Fairhurst:2009tc}
Fairhurst, S. 2009, New J. Phys., 11, 123006, \dodoi{10.1088/1367-2630/11/12/123006}

\bibitem[{Fairhurst(2011)}]{Fairhurst:2010is}
---. 2011, Class. Quant. Grav., 28, 105021, \dodoi{10.1088/0264-9381/28/10/105021}

\bibitem[{Farah {et~al.}(2025)Farah, Callister, Ezquiaga, Zevin, \& Holz}]{Farah:2024xub}
Farah, A.~M., Callister, T.~A., Ezquiaga, J.~M., Zevin, M., \& Holz, D.~E. 2025, Astrophys. J., 978, 153, \dodoi{10.3847/1538-4357/ad9253}

\bibitem[{Farah {et~al.}(2022)Farah, Fishbach, Essick, Holz, \& Galaudage}]{Farah:2021qom}
Farah, A.~M., Fishbach, M., Essick, R., Holz, D.~E., \& Galaudage, S. 2022, Astrophys. J., 931, 108, \dodoi{10.3847/1538-4357/ac5f03}

\bibitem[{Farr(2019)}]{Farr:2019rap}
Farr, W.~M. 2019, Research Notes of the AAS, 3, 66, \dodoi{10.3847/2515-5172/ab1d5f}

\bibitem[{Farr {et~al.}(2019)Farr, Fishbach, Ye, \& Holz}]{Farr:2019twy}
Farr, W.~M., Fishbach, M., Ye, J., \& Holz, D. 2019, Astrophys. J. Lett., 883, L42, \dodoi{10.3847/2041-8213/ab4284}

\bibitem[{Feeney {et~al.}(2019)Feeney, Peiris, Williamson, Nissanke, Mortlock, Alsing, \& Scolnic}]{Feeney:2018mkj}
Feeney, S.~M., Peiris, H.~V., Williamson, A.~R., {et~al.} 2019, Phys. Rev. Lett., 122, 061105, \dodoi{10.1103/PhysRevLett.122.061105}

\bibitem[{Finke {et~al.}(2021{\natexlab{a}})Finke, Foffa, Iacovelli, Maggiore, \& Mancarella}]{Finke:2021aom}
Finke, A., Foffa, S., Iacovelli, F., Maggiore, M., \& Mancarella, M. 2021{\natexlab{a}}, JCAP, 08, 026, \dodoi{10.1088/1475-7516/2021/08/026}

\bibitem[{Finke {et~al.}(2021{\natexlab{b}})Finke, Foffa, Iacovelli, Maggiore, \& Mancarella}]{Finke:2021znb}
---. 2021{\natexlab{b}}, Phys. Rev. D, 104, 084057, \dodoi{10.1103/PhysRevD.104.084057}

\bibitem[{Finke {et~al.}(2022)Finke, Foffa, Iacovelli, Maggiore, \& Mancarella}]{Finke:2021eio}
---. 2022, Phys. Dark Univ., 36, 100994, \dodoi{10.1016/j.dark.2022.100994}

\bibitem[{Fishbach {et~al.}(2020)Fishbach, Essick, \& Holz}]{Fishbach:2020ryj}
Fishbach, M., Essick, R., \& Holz, D.~E. 2020, Astrophys. J. Lett., 899, L8, \dodoi{10.3847/2041-8213/aba7b6}

\bibitem[{Fishbach {et~al.}(2019)}]{LIGOScientific:2018gmd}
Fishbach, M., {et~al.} 2019, Astrophys. J. Lett., 871, L13, \dodoi{10.3847/2041-8213/aaf96e}

\bibitem[{Fisher {et~al.}(2020)Fisher, Hemming, Bizouard, Brown, Couvares, Robinet, \& Verkindt}]{Fisher:2020pnr}
Fisher, R.~P., Hemming, G., Bizouard, M.-A., {et~al.} 2020.
\newblock \doarXiv{2008.11316}

\bibitem[{Franciolini \& Pani(2022)}]{Franciolini:2022iaa}
Franciolini, G., \& Pani, P. 2022, Phys. Rev. D, 105, 123024, \dodoi{10.1103/PhysRevD.105.123024}

\bibitem[{Gair {et~al.}(2023)}]{Gair:2022zsa}
Gair, J.~R., {et~al.} 2023, Astron. J., 166, 22, \dodoi{10.3847/1538-3881/acca78}

\bibitem[{Gennari {et~al.}(2026)Gennari, Bertheas, \& Tamanini}]{Gennari:2026dfy}
Gennari, V., Bertheas, T., \& Tamanini, N. 2026.
\newblock \doarXiv{2604.14290}

\bibitem[{Gennari {et~al.}(2025)Gennari, Mastrogiovanni, Tamanini, Marsat, \& Pierra}]{Gennari:2025nho}
Gennari, V., Mastrogiovanni, S., Tamanini, N., Marsat, S., \& Pierra, G. 2025.
\newblock \doarXiv{2502.20445}

\bibitem[{Gleyzes {et~al.}(2015)Gleyzes, Langlois, \& Vernizzi}]{Gleyzes:2014rba}
Gleyzes, J., Langlois, D., \& Vernizzi, F. 2015, Int. J. Mod. Phys. D, 23, 1443010, \dodoi{10.1142/S021827181443010X}

\bibitem[{Godfrey {et~al.}(2023)Godfrey, Edelman, \& Farr}]{Godfrey:2023oxb}
Godfrey, J., Edelman, B., \& Farr, B. 2023.
\newblock \doarXiv{2304.01288}

\bibitem[{G{\'o}rski {et~al.}(2005)G{\'o}rski, Hivon, Banday, Wandelt, Hansen, Reinecke, \& Bartelman}]{Gorski:2004by}
G{\'o}rski, K.~M., Hivon, E., Banday, A.~J., {et~al.} 2005, Astrophys. J., 622, 759, \dodoi{10.1086/427976}

\bibitem[{Gray {et~al.}(2022)Gray, Messenger, \& Veitch}]{Gray:2021sew}
Gray, R., Messenger, C., \& Veitch, J. 2022, Mon. Not. Roy. Astron. Soc., 512, 1127, \dodoi{10.1093/mnras/stac366}

\bibitem[{Gray {et~al.}(2026)Gray, Williams, \& Papadopoulos}]{Gray:2026loe}
Gray, R., Williams, D., \& Papadopoulos, A. 2026.
\newblock \doarXiv{2609.04991}

\bibitem[{Gray {et~al.}(2020)}]{Gray:2019ksv}
Gray, R., {et~al.} 2020, Phys. Rev. D, 101, 122001, \dodoi{10.1103/PhysRevD.101.122001}

\bibitem[{Gray {et~al.}(2023)}]{Gray:2023wgj}
---. 2023, JCAP, 12, 023, \dodoi{10.1088/1475-7516/2023/12/023}

\bibitem[{Hanna {et~al.}(2020)}]{Hanna:2019ezx}
Hanna, C., {et~al.} 2020, Phys. Rev. D, 101, 022003, \dodoi{10.1103/PhysRevD.101.022003}

\bibitem[{Hanselman {et~al.}(2025)Hanselman, Vijaykumar, Fishbach, \& Holz}]{Hanselman:2024hqy}
Hanselman, A.~G., Vijaykumar, A., Fishbach, M., \& Holz, D.~E. 2025, Astrophys. J., 979, 9, \dodoi{10.3847/1538-4357/ad9393}

\bibitem[{Harris {et~al.}(2020)}]{Harris:2020xlr}
Harris, C.~R., {et~al.} 2020, Nature, 585, 357, \dodoi{10.1038/s41586-020-2649-2}

\bibitem[{Heinzel {et~al.}(2023)Heinzel, Biscoveanu, \& Vitale}]{Heinzel2023}
Heinzel, J., Biscoveanu, S., \& Vitale, S. 2023, Probing Correlations in the Binary Black Hole Population with Flexible Models.
\newblock \doarXiv{2312.00993}

\bibitem[{Heinzel {et~al.}(2024)Heinzel, Biscoveanu, \& Vitale}]{Heinzel:2023hlb}
---. 2024, Phys. Rev. D, 109, 103006, \dodoi{10.1103/PhysRevD.109.103006}

\bibitem[{Heinzel {et~al.}(2025{\natexlab{a}})Heinzel, Mould, {\'A}lvarez-L{\'o}pez, \& Vitale}]{Heinzel:2024jlc}
Heinzel, J., Mould, M., {\'A}lvarez-L{\'o}pez, S., \& Vitale, S. 2025{\natexlab{a}}, Phys. Rev. D, 111, 063043, \dodoi{10.1103/PhysRevD.111.063043}

\bibitem[{Heinzel {et~al.}(2025{\natexlab{b}})Heinzel, Mould, \& Vitale}]{Heinzel:2024hva}
Heinzel, J., Mould, M., \& Vitale, S. 2025{\natexlab{b}}, Phys. Rev. D, 111, L061305, \dodoi{10.1103/PhysRevD.111.L061305}

\bibitem[{Heinzel \& Vitale(2025)}]{Heinzel:2025ogf}
Heinzel, J., \& Vitale, S. 2025.
\newblock \doarXiv{2509.07221}

\bibitem[{Holz \& Hughes(2005)}]{Holz:2005df}
Holz, D.~E., \& Hughes, S.~A. 2005, Astrophys. J., 629, 15, \dodoi{10.1086/431341}

\bibitem[{Horndeski(1974)}]{Horndeski:1974wa}
Horndeski, G.~W. 1974, Int. J. Theor. Phys., 10, 363, \dodoi{10.1007/BF01807638}

\bibitem[{Hoy \& Leyde(2026)}]{Hoy:2025ule}
Hoy, C., \& Leyde, K. 2026, JCAP, 06, 085, \dodoi{10.1088/1475-7516/2026/06/085}

\bibitem[{Hoy \& Raymond(2021)}]{Hoy:2020vys}
Hoy, C., \& Raymond, V. 2021, SoftwareX, 15, 100765, \dodoi{10.1016/j.softx.2021.100765}

\bibitem[{Hunter(2007)}]{Hunter:2007ouj}
Hunter, J.~D. 2007, Comput. Sci. Eng., 9, 90, \dodoi{10.1109/MCSE.2007.55}

\bibitem[{Ishak {et~al.}(2024)}]{Ishak:2024jhs}
Ishak, M., {et~al.} 2024.
\newblock \doarXiv{2411.12026}

\bibitem[{Ivezi\'c {et~al.}(2019)}]{LSST:2008ijt}
Ivezi\'c, v., {et~al.} 2019, Astrophys. J., 873, 111, \dodoi{10.3847/1538-4357/ab042c}

\bibitem[{Joshi {et~al.}(2025)}]{Joshi:2025nty}
Joshi, P., {et~al.} 2025.
\newblock \doarXiv{2506.06497}

\bibitem[{Kalogera {et~al.}(2021)}]{Kalogera:2021bya}
Kalogera, V., {et~al.} 2021.
\newblock \doarXiv{2111.06990}

\bibitem[{Kapil {et~al.}(2024)Kapil, Reali, Cotesta, \& Berti}]{Kapil:2024zdn}
Kapil, V., Reali, L., Cotesta, R., \& Berti, E. 2024, Phys. Rev. D, 109, 104043, \dodoi{10.1103/PhysRevD.109.104043}

\bibitem[{Klimenko \& Mitselmakher(2004)}]{Klimenko:2004qh}
Klimenko, S., \& Mitselmakher, G. 2004, Class. Quant. Grav., 21, S1819, \dodoi{10.1088/0264-9381/21/20/025}

\bibitem[{Klimenko {et~al.}(2005)Klimenko, Mohanty, Rakhmanov, \& Mitselmakher}]{Klimenko:2005xv}
Klimenko, S., Mohanty, S., Rakhmanov, M., \& Mitselmakher, G. 2005, Phys. Rev. D, 72, 122002, \dodoi{10.1103/PhysRevD.72.122002}

\bibitem[{Klimenko {et~al.}(2008)Klimenko, Yakushin, Mercer, \& Mitselmakher}]{Klimenko:2008fu}
Klimenko, S., Yakushin, I., Mercer, A., \& Mitselmakher, G. 2008, Class. Quant. Grav., 25, 114029, \dodoi{10.1088/0264-9381/25/11/114029}

\bibitem[{Klimenko {et~al.}(2011)Klimenko, Vedovato, Drago, Mazzolo, Mitselmakher, Pankow, Prodi, Re, Salemi, \& Yakushin}]{Klimenko:2011hz}
Klimenko, S., Vedovato, G., Drago, M., {et~al.} 2011, Phys. Rev. D, 83, 102001, \dodoi{10.1103/PhysRevD.83.102001}

\bibitem[{Klimenko {et~al.}(2016)}]{Klimenko:2015ypf}
Klimenko, S., {et~al.} 2016, Phys. Rev. D, 93, 042004, \dodoi{10.1103/PhysRevD.93.042004}

\bibitem[{Kobayashi(2019)}]{Kobayashi:2019hrl}
Kobayashi, T. 2019, Rept. Prog. Phys., 82, 086901, \dodoi{10.1088/1361-6633/ab2429}

\bibitem[{Kobayashi {et~al.}(2011)Kobayashi, Yamaguchi, \& Yokoyama}]{Kobayashi:2011nu}
Kobayashi, T., Yamaguchi, M., \& Yokoyama, J. 2011, Prog. Theor. Phys., 126, 511, \dodoi{10.1143/PTP.126.511}

\bibitem[{Lagos {et~al.}(2019)Lagos, Fishbach, Landry, \& Holz}]{Lagos:2019kds}
Lagos, M., Fishbach, M., Landry, P., \& Holz, D.~E. 2019, Phys. Rev. D, 99, 083504, \dodoi{10.1103/PhysRevD.99.083504}

\bibitem[{Lalleman {et~al.}(2025)Lalleman, Turbang, Callister, \& van Remortel}]{Lalleman:2025xcs}
Lalleman, M., Turbang, K., Callister, T., \& van Remortel, N. 2025.
\newblock \doarXiv{2501.10295}

\bibitem[{Laureijs {et~al.}(2011)}]{EUCLID:2011zbd}
Laureijs, R., {et~al.} 2011.
\newblock \doarXiv{1110.3193}

\bibitem[{Leyde {et~al.}(2024)Leyde, Baker, \& Enzi}]{Leyde:2024tov}
Leyde, K., Baker, T., \& Enzi, W. 2024, JCAP, 12, 013, \dodoi{10.1088/1475-7516/2024/12/013}

\bibitem[{Leyde {et~al.}(2025)Leyde, Baker, \& Enzi}]{Leyde:2025rzk}
---. 2025.
\newblock \doarXiv{2507.12171}

\bibitem[{Leyde \& Colangeli(2026)}]{Leyde:2026bat}
Leyde, K., \& Colangeli, E. 2026.
\newblock \doarXiv{2608.18281}

\bibitem[{Leyde {et~al.}(2022)Leyde, Mastrogiovanni, Steer, Chassande-Mottin, \& Karathanasis}]{Leyde:2022orh}
Leyde, K., Mastrogiovanni, S., Steer, D.~A., Chassande-Mottin, E., \& Karathanasis, C. 2022, JCAP, 09, 012, \dodoi{10.1088/1475-7516/2022/09/012}

\bibitem[{Li {et~al.}(2026{\natexlab{a}})Li, Zhang, \& Dong}]{Li:2026sbr}
Li, S., Zhang, P., \& Dong, F. 2026{\natexlab{a}}, JCAP, 09, 017, \dodoi{10.1088/1475-7516/2026/09/017}

\bibitem[{Li {et~al.}(2024)Li, Tang, Wang, \& Fan}]{Li:2024rmi}
Li, Y.-J., Tang, S.-P., Wang, Y.-Z., \& Fan, Y.-Z. 2024, Astrophys. J., 976, 153, \dodoi{10.3847/1538-4357/ad888b}

\bibitem[{Li {et~al.}(2025{\natexlab{a}})Li, Wang, Tang, Chen, \& Fan}]{Li:2025rhu}
Li, Y.-J., Wang, Y.-Z., Tang, S.-P., Chen, T., \& Fan, Y.-Z. 2025{\natexlab{a}}, Astrophys. J., 987, 65, \dodoi{10.3847/1538-4357/add535}

\bibitem[{Li {et~al.}(2026{\natexlab{b}})Li, Wang, Tang, \& Fan}]{Li:2025iux}
Li, Y.-J., Wang, Y.-Z., Tang, S.-P., \& Fan, Y.-Z. 2026{\natexlab{b}}, Phys. Rev. Lett., 137, 021407, \dodoi{10.1103/qyfv-wkv1}

\bibitem[{Li {et~al.}(2025{\natexlab{b}})Li, Gray, \& Heng}]{Li:2025hrh}
Li, Z., Gray, R., \& Heng, I.~S. 2025{\natexlab{b}}, Using gravitational wave dark sirens to choose between host galaxy weighting models.
\newblock \doarXiv{2508.15574}

\bibitem[{{LIGO--Virgo--KAGRA Collaboration}(2018)}]{lalsuite}
{LIGO--Virgo--KAGRA Collaboration}. 2018, {LVK} {A}lgorithm {L}ibrary - {LALS}uite, Free software (GPL), \dodoi{10.7935/GT1W-FZ16}

\bibitem[{{LIGO Scientific Collaboration} {et~al.}(2026){LIGO Scientific Collaboration}, {VIRGO Collaboration}, \& {KAGRA Collaboration}}]{lvk_cosmo_data_release_gwtc6}
{LIGO Scientific Collaboration}, {VIRGO Collaboration}, \& {KAGRA Collaboration}. 2026, GWTC-6.: Constraints on the Cosmic Expansion Rate and Modified Gravitational-wave Propagation,  Zenodo, \dodoi{10.5281/zenodo.24369472}

\bibitem[{{LIGO Scientific Collaboration and Virgo Collaboration}(2018)}]{DQRdocumentation}
{LIGO Scientific Collaboration and Virgo Collaboration}. 2018, {Data quality report user documentation}, \href{https://docs.ligo.org/detchar/data-quality-report/}{docs.ligo.org/detchar/data-quality-report/}

\bibitem[{Littenberg {et~al.}(2016)Littenberg, Kanner, Cornish, \& Millhouse}]{Littenberg:2015kpb}
Littenberg, T.~B., Kanner, J.~B., Cornish, N.~J., \& Millhouse, M. 2016, Phys. Rev. D, 94, 044050, \dodoi{10.1103/PhysRevD.94.044050}

\bibitem[{Liu {et~al.}(2024)Liu, Laghi, \& Tamanini}]{Liu:2023onj}
Liu, C., Laghi, D., \& Tamanini, N. 2024, Phys. Rev. D, 109, 063521, \dodoi{10.1103/PhysRevD.109.063521}

\bibitem[{Loredo(2004)}]{Loredo:2004nn}
Loredo, T.~J. 2004, AIP Conf. Proc., 735, 195, \dodoi{10.1063/1.1835214}

\bibitem[{Lu \& Simon(2026)}]{Lu:2025sjg}
Lu, Z., \& Simon, T. 2026, Phys. Rev. D, 113, 063555, \dodoi{10.1103/hfxk-bdr3}

\bibitem[{MacBride {et~al.}(2026)}]{MacBride:2026ufy}
MacBride, S.~P., {et~al.} 2026.
\newblock \doarXiv{2610.25909}

\bibitem[{MacLeod \& Hogan(2008)}]{MacLeod:2007jd}
MacLeod, C.~L., \& Hogan, C.~J. 2008, Phys. Rev. D, 77, 043512, \dodoi{10.1103/PhysRevD.77.043512}

\bibitem[{{Macleod} {et~al.}(2021){Macleod}, {Areeda}, {Coughlin}, {Massinger}, \& {Urban}}]{gwpy-software}
{Macleod}, D.~M., {Areeda}, J.~S., {Coughlin}, S.~B., {Massinger}, T.~J., \& {Urban}, A.~L. 2021, SoftwareX, 13, 100657, \dodoi{10.1016/j.softx.2021.100657}

\bibitem[{Madau \& Dickinson(2014)}]{Madau:2014bja}
Madau, P., \& Dickinson, M. 2014, Ann. Rev. Astron. Astrophys., 52, 415, \dodoi{10.1146/annurev-astro-081811-125615}

\bibitem[{Maga{\~n}a~Hernandez \& Palmese(2025)}]{MaganaHernandez:2024qkz}
Maga{\~n}a~Hernandez, I., \& Palmese, A. 2025, Phys. Rev. D, 111, 083031, \dodoi{10.1103/PhysRevD.111.083031}

\bibitem[{Mainieri {et~al.}(2024)}]{WST:2024rai}
Mainieri, V., {et~al.} 2024.
\newblock \doarXiv{2403.05398}

\bibitem[{Mali \& Essick(2025)}]{Mali:2024wpq}
Mali, U., \& Essick, R. 2025, Astrophys. J., 980, 85, \dodoi{10.3847/1538-4357/ad9de7}

\bibitem[{Mancarella {et~al.}(2026)Mancarella, De~Renzis, \& Agapito}]{Mancarella:2026tjm}
Mancarella, M., De~Renzis, V., \& Agapito, A. 2026.
\newblock \doarXiv{2610.36087}

\bibitem[{Mancarella {et~al.}(2022)Mancarella, Genoud-Prachex, \& Maggiore}]{Mancarella:2021ecn}
Mancarella, M., Genoud-Prachex, E., \& Maggiore, M. 2022, Phys. Rev. D, 105, 064030, \dodoi{10.1103/PhysRevD.105.064030}

\bibitem[{Mancarella {et~al.}(2024)Mancarella, Iacovelli, Foffa, Muttoni, \& Maggiore}]{Mancarella:2024qle}
Mancarella, M., Iacovelli, F., Foffa, S., Muttoni, N., \& Maggiore, M. 2024, Phys. Rev. Lett., 133, 261001, \dodoi{10.1103/PhysRevLett.133.261001}

\bibitem[{Mandel {et~al.}(2019)Mandel, Farr, \& Gair}]{Mandel:2018mve}
Mandel, I., Farr, W.~M., \& Gair, J.~R. 2019, Mon. Not. Roy. Astron. Soc., 486, 1086, \dodoi{10.1093/mnras/stz896}

\bibitem[{Markovic(1993)}]{Markovic:1993cr}
Markovic, D. 1993, Phys. Rev. D, 48, 4738, \dodoi{10.1103/PhysRevD.48.4738}

\bibitem[{Mastrogiovanni {et~al.}(2021)Mastrogiovanni, Leyde, Karathanasis, Chassande-Mottin, Steer, Gair, Ghosh, Gray, Mukherjee, \& Rinaldi}]{Mastrogiovanni:2021wsd}
Mastrogiovanni, S., Leyde, K., Karathanasis, C., {et~al.} 2021, Phys. Rev. D, 104, 062009, \dodoi{10.1103/PhysRevD.104.062009}

\bibitem[{Mastrogiovanni {et~al.}(2023)Mastrogiovanni, Laghi, Gray, Santoro, Ghosh, Karathanasis, Leyde, Steer, Perries, \& Pierra}]{Mastrogiovanni:2023emh}
Mastrogiovanni, S., Laghi, D., Gray, R., {et~al.} 2023, Phys. Rev. D, 108, 042002, \dodoi{10.1103/PhysRevD.108.042002}

\bibitem[{Mastrogiovanni {et~al.}(2024)Mastrogiovanni, Pierra, Perri\`es, Laghi, Caneva~Santoro, Ghosh, Gray, Karathanasis, \& Leyde}]{Mastrogiovanni:2023zbw}
Mastrogiovanni, S., Pierra, G., Perri\`es, S., {et~al.} 2024, Astron. Astrophys., 682, A167, \dodoi{10.1051/0004-6361/202347007}

\bibitem[{McMahon {et~al.}(2026)McMahon, Laghi, Soares-Santos, Ackley, Dálya, Gen\c{c}el, Sánchez-Cid, Andrade-Oliveira, MacBride, Chapman-Bird, Gray, \& Papadopoulos}]{McMahon:2026nhi}
McMahon, I., Laghi, D., Soares-Santos, M., {et~al.} 2026, Mon. Not. Roy. Astron. Soc., 550, stag1167, \dodoi{10.1093/mnras/stag1167}

\bibitem[{Mellier {et~al.}(2025)}]{Euclid:2024yrr}
Mellier, Y., {et~al.} 2025, Astron. Astrophys., 697, A1, \dodoi{10.1051/0004-6361/202450810}

\bibitem[{Messenger \& Read(2012)}]{Messenger:2011gi}
Messenger, C., \& Read, J. 2012, Phys. Rev. Lett., 108, 091101, \dodoi{10.1103/PhysRevLett.108.091101}

\bibitem[{Messick {et~al.}(2017)}]{Messick:2016aqy}
Messick, C., {et~al.} 2017, Phys. Rev. D, 95, 042001, \dodoi{10.1103/PhysRevD.95.042001}

\bibitem[{Mishra {et~al.}(2025)Mishra, Bhaumik, Gayathri, Szczepa{\'n}czyk, Bartos, \& Klimenko}]{Mishra:2024zzs}
Mishra, T., Bhaumik, S., Gayathri, V., {et~al.} 2025, Phys. Rev. D, 111, 023054, \dodoi{10.1103/PhysRevD.111.023054}

\bibitem[{Mould(2026)}]{Mould2026}
Mould, M. 2026, Joint population and strong-lensing inference for resolved gravitational-wave events probes the black-hole merger rate beyond the peak of star formation.
\newblock \doarXiv{2606.30144}

\bibitem[{Mould {et~al.}(2022)Mould, Gerosa, \& Taylor}]{Mould:2022ccw}
Mould, M., Gerosa, D., \& Taylor, S.~R. 2022, Phys. Rev. D, 106, 103013, \dodoi{10.1103/PhysRevD.106.103013}

\bibitem[{Mukherjee(2022)}]{Mukherjee_2022}
Mukherjee, S. 2022, Monthly Notices of the Royal Astronomical Society, 515, 5495–5505, \dodoi{10.1093/mnras/stac2152}

\bibitem[{Mukherjee {et~al.}(2021{\natexlab{a}})Mukherjee, Lavaux, Bouchet, Jasche, Wandelt, Nissanke, Leclercq, \& Hotokezaka}]{Mukherjee:2019qmm}
Mukherjee, S., Lavaux, G., Bouchet, F.~R., {et~al.} 2021{\natexlab{a}}, Astron. Astrophys., 646, A65, \dodoi{10.1051/0004-6361/201936724}

\bibitem[{Mukherjee {et~al.}(2021{\natexlab{b}})Mukherjee, Wandelt, \& Silk}]{Mukherjee:2020mha}
Mukherjee, S., Wandelt, B.~D., \& Silk, J. 2021{\natexlab{b}}, Mon. Not. Roy. Astron. Soc., 502, 1136, \dodoi{10.1093/mnras/stab001}

\bibitem[{Nanadoumgar-Lacroze {et~al.}(2026)Nanadoumgar-Lacroze, Leyde, Cunnington, Baker, Harrison, Dupletsa, Mastrogiovanni, Murgia, Ronconi, Schulz, \& Spinelli}]{NanadoumgarLacroze:2026}
Nanadoumgar-Lacroze, D., Leyde, K., Cunnington, S., {et~al.} 2026, Cosmological Inference with Gravitational-Wave Dark Sirens and 21-cm Intensity Mapping: Forecasts for {LIGO-Virgo-KAGRA} with {MeerKAT} and {SKAO}.
\newblock \doarXiv{2610.31081}

\bibitem[{Neijssel {et~al.}(2019)Neijssel, Vigna-G{\'o}mez, Stevenson, Barrett, Gaebel, Broekgaarden, de~Mink, Sz{\'e}csi, Vinciguerra, \& Mandel}]{Neijssel:2019irh}
Neijssel, C.~J., Vigna-G{\'o}mez, A., Stevenson, S., {et~al.} 2019, Mon. Not. Roy. Astron. Soc., 490, 3740, \dodoi{10.1093/mnras/stz2840}

\bibitem[{Nishizawa(2017)}]{Nishizawa:2016ood}
Nishizawa, A. 2017, Phys. Rev. D, 96, 101303, \dodoi{10.1103/PhysRevD.96.101303}

\bibitem[{Nishizawa(2018)}]{Nishizawa:2017nef}
---. 2018, Phys. Rev. D, 97, 104037, \dodoi{10.1103/PhysRevD.97.104037}

\bibitem[{Nissanke {et~al.}(2013)Nissanke, Holz, Dalal, Hughes, Sievers, \& Hirata}]{Nissanke:2013fka}
Nissanke, S., Holz, D.~E., Dalal, N., {et~al.} 2013.
\newblock \doarXiv{1307.2638}

\bibitem[{Nissanke {et~al.}(2010)Nissanke, Holz, Hughes, Dalal, \& Sievers}]{Nissanke:2009kt}
Nissanke, S., Holz, D.~E., Hughes, S.~A., Dalal, N., \& Sievers, J.~L. 2010, Astrophys. J., 725, 496, \dodoi{10.1088/0004-637X/725/1/496}

\bibitem[{Nitz {et~al.}(2017)Nitz, Dent, Dal~Canton, Fairhurst, \& Brown}]{Nitz:2017svb}
Nitz, A.~H., Dent, T., Dal~Canton, T., Fairhurst, S., \& Brown, D.~A. 2017, Astrophys. J., 849, 118, \dodoi{10.3847/1538-4357/aa8f50}

\bibitem[{Noller \& Nicola(2019)}]{Noller:2018wyv}
Noller, J., \& Nicola, A. 2019, Phys. Rev. D, 99, 103502, \dodoi{10.1103/PhysRevD.99.103502}

\bibitem[{Oguri(2016)}]{Oguri:2016dgk}
Oguri, M. 2016, Phys. Rev. D, 93, 083511, \dodoi{10.1103/PhysRevD.93.083511}

\bibitem[{O'Shaughnessy {et~al.}(2017)O'Shaughnessy, Bellovary, Brooks, Shen, Governato, \& Christensen}]{OShaughnessy:2016nny}
O'Shaughnessy, R., Bellovary, J.~M., Brooks, A., {et~al.} 2017, Mon. Not. Roy. Astron. Soc., 464, 2831, \dodoi{10.1093/mnras/stw2550}

\bibitem[{Ouzriat {et~al.}(2025)Ouzriat, Sordini, \& Di~Renzo}]{Ouzriat:2025ben}
Ouzriat, A., Sordini, V., \& Di~Renzo, F. 2025, Characterizing Low-Latency Sky Localization in Multi-Detector Gravitational-Wave Networks.
\newblock \doarXiv{2510.21930}

\bibitem[{Palmese {et~al.}(2020)}]{DES:2020nay}
Palmese, A., {et~al.} 2020, Astrophys. J. Lett., 900, L33, \dodoi{10.3847/2041-8213/abaeff}

\bibitem[{Panther {et~al.}(2026)Panther, Moncrieff, \& Button}]{Panther:2026tii}
Panther, F.~H., Moncrieff, J. W.~N., \& Button, M.~L. 2026.
\newblock \doarXiv{2609.16463}

\bibitem[{Papadopoulos {et~al.}(2026)Papadopoulos, Chapman-Bird, Gray, Messenger, \& Bertheas}]{Papadopoulos:2026puy}
Papadopoulos, A., Chapman-Bird, C. E.~A., Gray, R., Messenger, C., \& Bertheas, T. 2026, {}.
\newblock \doarXiv{2605.23538}

\bibitem[{Payne \& Thrane(2023)}]{Payne:2022xan}
Payne, E., \& Thrane, E. 2023, Phys. Rev. Res., 5, 023013, \dodoi{10.1103/PhysRevResearch.5.023013}

\bibitem[{Perenon {et~al.}(2015)Perenon, Piazza, Marinoni, \& Hui}]{Perenon:2015sla}
Perenon, L., Piazza, F., Marinoni, C., \& Hui, L. 2015, JCAP, 11, 029, \dodoi{10.1088/1475-7516/2015/11/029}

\bibitem[{Perivolaropoulos \& Skara(2022)}]{Perivolaropoulos:2021jda}
Perivolaropoulos, L., \& Skara, F. 2022, New Astron. Rev., 95, 101659, \dodoi{10.1016/j.newar.2022.101659}

\bibitem[{Perna {et~al.}(2024)Perna, Mastrogiovanni, \& Ricciardone}]{Perna:2024lod}
Perna, G., Mastrogiovanni, S., \& Ricciardone, A. 2024.
\newblock \doarXiv{2405.07904}

\bibitem[{Pettorino \& Amendola(2015)}]{Pettorino:2014bka}
Pettorino, V., \& Amendola, L. 2015, Phys. Lett. B, 742, 353, \dodoi{10.1016/j.physletb.2015.02.007}

\bibitem[{Pierra {et~al.}(2026)Pierra, Colombo, \& Mastrogiovanni}]{Pierra:2025hoc}
Pierra, G., Colombo, A., \& Mastrogiovanni, S. 2026, Class. Quant. Grav., 43, 155015, \dodoi{10.1088/1361-6382/ae849b}

\bibitem[{Pierra {et~al.}(2024{\natexlab{a}})Pierra, Mastrogiovanni, \& Perri{\`e}s}]{Pierra:2024fbl}
Pierra, G., Mastrogiovanni, S., \& Perri{\`e}s, S. 2024{\natexlab{a}}, Astron. Astrophys., 692, A80, \dodoi{10.1051/0004-6361/202452545}

\bibitem[{Pierra {et~al.}(2024{\natexlab{b}})Pierra, Mastrogiovanni, Perri\`es, \& Mapelli}]{Pierra:2023deu}
Pierra, G., Mastrogiovanni, S., Perri\`es, S., \& Mapelli, M. 2024{\natexlab{b}}, Phys. Rev. D, 109, 083504, \dodoi{10.1103/PhysRevD.109.083504}

\bibitem[{Pierra \& Papadopoulos(2026{\natexlab{a}})}]{Pierra:2026hbh}
Pierra, G., \& Papadopoulos, A. 2026{\natexlab{a}}, Heavy Black-Holes Also Matter in Standard Siren Cosmology.
\newblock \doarXiv{2601.03257}

\bibitem[{Pierra \& Papadopoulos(2026{\natexlab{b}})}]{Pierra:2026ffj}
---. 2026{\natexlab{b}}.
\newblock \doarXiv{2601.03257}

\bibitem[{Rauf {et~al.}(2023)Rauf, Howlett, Davis, \& Lagos}]{Rauf:2023oiy}
Rauf, L., Howlett, C., Davis, T.~M., \& Lagos, C. D.~P. 2023, Mon. Not. Roy. Astron. Soc., 523, 5719, \dodoi{10.1093/mnras/stad1757}

\bibitem[{Ray {et~al.}(2023)Ray, Maga{\~n}a~Hernandez, Mohite, Creighton, \& Kapadia}]{Ray:2023upk}
Ray, A., Maga{\~n}a~Hernandez, I., Mohite, S., Creighton, J., \& Kapadia, S. 2023, Astrophys. J., 957, 37, \dodoi{10.3847/1538-4357/acf452}

\bibitem[{Riess {et~al.}(2021)Riess, Casertano, Yuan, Bowers, Macri, Zinn, \& Scolnic}]{Riess:2020fzl}
Riess, A.~G., Casertano, S., Yuan, W., {et~al.} 2021, Astrophys. J. Lett., 908, L6, \dodoi{10.3847/2041-8213/abdbaf}

\bibitem[{Riess {et~al.}(2022)}]{Riess:2021jrx}
Riess, A.~G., {et~al.} 2022, Astrophys. J. Lett., 934, L7, \dodoi{10.3847/2041-8213/ac5c5b}

\bibitem[{Robinet {et~al.}(2020)Robinet, Arnaud, Leroy, Lundgren, Macleod, \& McIver}]{Robinet:2020lbf}
Robinet, F., Arnaud, N., Leroy, N., {et~al.} 2020, SoftwareX, 12, 100620, \dodoi{10.1016/j.softx.2020.100620}

\bibitem[{Romano(2025)}]{Romano:2025pcs}
Romano, A.~E. 2025, Phys. Rev. D, 112, 124088, \dodoi{10.1103/y884-s66d}

\bibitem[{Romero-Shaw {et~al.}(2020)}]{Romero-Shaw:2020owr}
Romero-Shaw, I.~M., {et~al.} 2020, Mon. Not. Roy. Astron. Soc., 499, 3295, \dodoi{10.1093/mnras/staa2850}

\bibitem[{Roy {et~al.}(2025)Roy, van Son, Ray, \& Farr}]{Roy:2024oxh}
Roy, S.~K., van Son, L. A.~C., Ray, A., \& Farr, W.~M. 2025, Astrophys. J. Lett., 985, L33, \dodoi{10.3847/2041-8213/add34a}

\bibitem[{Sachdev {et~al.}(2019)}]{Sachdev:2019vvd}
Sachdev, S., {et~al.} 2019.
\newblock \doarXiv{1901.08580}

\bibitem[{Sakon {et~al.}(2024)}]{Sakon:2022ibh}
Sakon, S., {et~al.} 2024, Phys. Rev. D, 109, 044066, \dodoi{10.1103/PhysRevD.109.044066}

\bibitem[{Saltas {et~al.}(2014)Saltas, Sawicki, Amendola, \& Kunz}]{Saltas:2014dha}
Saltas, I.~D., Sawicki, I., Amendola, L., \& Kunz, M. 2014, Phys. Rev. Lett., 113, 191101, \dodoi{10.1103/PhysRevLett.113.191101}

\bibitem[{Santoliquido {et~al.}(2021)Santoliquido, Mapelli, Giacobbo, Bouffanais, \& Artale}]{Santoliquido:2020axb}
Santoliquido, F., Mapelli, M., Giacobbo, N., Bouffanais, Y., \& Artale, M.~C. 2021, Mon. Not. Roy. Astron. Soc., 502, 4877, \dodoi{10.1093/mnras/stab280}

\bibitem[{Schechter(1976)}]{Schechter:1976iz}
Schechter, P. 1976, Astrophys. J., 203, 297, \dodoi{10.1086/154079}

\bibitem[{Schutz(1986)}]{Schutz:1986gp}
Schutz, B.~F. 1986, Nature, 323, 310, \dodoi{10.1038/323310a0}

\bibitem[{Seraille {et~al.}(2024)Seraille, Noller, \& Sherwin}]{Seraille:2024beb}
Seraille, E., Noller, J., \& Sherwin, B.~D. 2024, Phys. Rev. D, 110, 123525, \dodoi{10.1103/PhysRevD.110.123525}

\bibitem[{Shah {et~al.}(2026)Shah, Koyama, Noller, \& Yi}]{Shah:2026etz}
Shah, N., Koyama, K., Noller, J., \& Yi, L. 2026.
\newblock \doarXiv{2606.31977}

\bibitem[{Smith {et~al.}(2011)Smith, Abbott, Hirose, Leroy, Macleod, McIver, Saulson, \& Shawhan}]{Smith:2011an}
Smith, J.~R., Abbott, T., Hirose, E., {et~al.} 2011, Class. Quant. Grav., 28, 235005, \dodoi{10.1088/0264-9381/28/23/235005}

\bibitem[{Soares-Santos {et~al.}(2019)}]{DES:2019ccw}
Soares-Santos, M., {et~al.} 2019, Astrophys. J. Lett., 876, L7, \dodoi{10.3847/2041-8213/ab14f1}

\bibitem[{Speagle(2020)}]{Speagle:2019ivv}
Speagle, J.~S. 2020, Mon. Not. Roy. Astron. Soc., 493, 3132, \dodoi{10.1093/mnras/staa278}

\bibitem[{Spergel {et~al.}(2015)}]{Spergel:2015sza}
Spergel, D., {et~al.} 2015.
\newblock \doarXiv{1503.03757}

\bibitem[{Srinivasan {et~al.}(2023)Srinivasan, Lamberts, Bizouard, Bruel, \& Mastrogiovanni}]{Srinivasan:2023vaa}
Srinivasan, R., Lamberts, A., Bizouard, M.~A., Bruel, T., \& Mastrogiovanni, S. 2023, Mon. Not. Roy. Astron. Soc., 524, 60, \dodoi{10.1093/mnras/stad1825}

\bibitem[{Tagliazucchi {et~al.}(2026)Tagliazucchi, Moresco, Borghi, \& Ciapetti}]{Tagliazucchi:2026gxn}
Tagliazucchi, M., Moresco, M., Borghi, N., \& Ciapetti, C. 2026, Astron. Astrophys., 709, A197, \dodoi{10.1051/0004-6361/202558756}

\bibitem[{Talbot \& Golomb(2023)}]{Talbot:2023pex}
Talbot, C., \& Golomb, J. 2023, Mon. Not. Roy. Astron. Soc., 526, 3495, \dodoi{10.1093/mnras/stad2968}

\bibitem[{Tan {et~al.}(2026)}]{DELVE:2025ihq}
Tan, C.~Y., {et~al.} 2026, Astrophys. J., 1000, 87, \dodoi{10.3847/1538-4357/ae4479}

\bibitem[{Taylor {et~al.}(2012)Taylor, Gair, \& Mandel}]{Taylor:2011fs}
Taylor, S.~R., Gair, J.~R., \& Mandel, I. 2012, Phys. Rev. D, 85, 023535, \dodoi{10.1103/PhysRevD.85.023535}

\bibitem[{Thrane \& Talbot(2019)}]{Thrane:2018qnx}
Thrane, E., \& Talbot, C. 2019, Publ. Astron. Soc. Austral., 36, e010, \dodoi{10.1017/pasa.2019.2}

\bibitem[{Tiwari(2018)}]{Tiwari:2017ndi}
Tiwari, V. 2018, Class. Quant. Grav., 35, 145009, \dodoi{10.1088/1361-6382/aac89d}

\bibitem[{Tiwari(2026)}]{Tiwari_2026}
---. 2026, The Astrophysical Journal, 1011, 171, \dodoi{10.3847/1538-4357/aea6bc}

\bibitem[{Tong {et~al.}(2026)Tong, Callister, Fishbach, Thrane, Antonini, Stevenson, Romero-Shaw, \& Dosopoulou}]{Tong:2025xir}
Tong, H., Callister, T.~A., Fishbach, M., {et~al.} 2026, Phys. Rev. D, 114, 083007, \dodoi{10.1103/lnzm-d2k1}

\bibitem[{Tong {et~al.}(2025)Tong, Fishbach, \& Thrane}]{Tong:2025xvd}
Tong, H., Fishbach, M., \& Thrane, E. 2025.
\newblock \doarXiv{2502.10780}

\bibitem[{Tsukada {et~al.}(2023)}]{Tsukada:2023edh}
Tsukada, L., {et~al.} 2023, Phys. Rev. D, 108, 043004, \dodoi{10.1103/PhysRevD.108.043004}

\bibitem[{Turski {et~al.}(2023)Turski, Bilicki, D\'alya, Gray, \& Ghosh}]{Turski:2023lxq}
Turski, C., Bilicki, M., D\'alya, G., Gray, R., \& Ghosh, A. 2023, Mon. Not. Roy. Astron. Soc., 526, 6224, \dodoi{10.1093/mnras/stad3110}

\bibitem[{Urban {et~al.}(2021)}]{gwdetchar-software}
Urban, A.~L., {et~al.} 2021, {gwdetchar/gwdetchar}, \href{https://doi.org/10.5281/zenodo.2575786}{doi.org/10.5281/zenodo.2575786},  Zenodo, \dodoi{10.5281/zenodo.597016}

\bibitem[{Usman {et~al.}(2016)}]{Usman:2015kfa}
Usman, S.~A., {et~al.} 2016, Class. Quant. Grav., 33, 215004, \dodoi{10.1088/0264-9381/33/21/215004}

\bibitem[{Viets {et~al.}(2018)}]{Viets:2017yvy}
Viets, A., {et~al.} 2018, Class. Quant. Grav., 35, 095015, \dodoi{10.1088/1361-6382/aab658}

\bibitem[{Vijaykumar {et~al.}(2024)Vijaykumar, Fishbach, Adhikari, \& Holz}]{Vijaykumar:2023bgs}
Vijaykumar, A., Fishbach, M., Adhikari, S., \& Holz, D.~E. 2024, Astrophys. J., 972, 157, \dodoi{10.3847/1538-4357/ad6140}

\bibitem[{{Virgo Collaboration}(2021)}]{pythonvirgotools}
{Virgo Collaboration}. 2021, {PythonVirgoTools}, v5.1.1, \href{https://git.ligo.org/virgo/virgoapp/PythonVirgoTools}{git.ligo.org/virgo/virgoapp/PythonVirgoTools}

\bibitem[{Virtanen {et~al.}(2020)}]{Virtanen:2019joe}
Virtanen, P., {et~al.} 2020, Nature Meth., 17, 261, \dodoi{10.1038/s41592-019-0686-2}

\bibitem[{Vitale {et~al.}(2020)Vitale, Gerosa, Farr, \& Taylor}]{Vitale:2020aaz}
Vitale, S., Gerosa, D., Farr, W.~M., \& Taylor, S.~R. 2020, \dodoi{10.1007/978-981-15-4702-7_45-1}

\bibitem[{Wang {et~al.}(2026)Wang, Li, Gao, Tang, \& Fan}]{Wang_2026}
Wang, Y.-Z., Li, Y.-J., Gao, S.-J., Tang, S.-P., \& Fan, Y.-Z. 2026, Science China Physics, Mechanics \& Astronomy, 69, \dodoi{10.1007/s11433-026-3004-6}

\bibitem[{Waskom(2021)}]{Waskom:2021psk}
Waskom, M. 2021, J. Open Source Softw., 6, \dodoi{10.21105/joss.03021}

\bibitem[{Wette(2020)}]{Wette:2020air}
Wette, K. 2020, SoftwareX, 12, 100634, \dodoi{10.1016/j.softx.2020.100634}

\bibitem[{Williams {et~al.}(2023)Williams, Veitch, Chiofalo, Schmidt, Udall, Vajpeji, \& Hoy}]{Williams:2022pgn}
Williams, D., Veitch, J., Chiofalo, M.~L., {et~al.} 2023, J. Open Source Softw., 8, 4170, \dodoi{10.21105/joss.04170}

\bibitem[{Williams(2021)}]{nessai}
Williams, M.~J. 2021, nessai: Nested Sampling with Artificial Intelligence, latest,  Zenodo, \dodoi{10.5281/zenodo.4550693}

\bibitem[{Williams {et~al.}(2021)Williams, Veitch, \& Messenger}]{Williams:2021qyt}
Williams, M.~J., Veitch, J., \& Messenger, C. 2021, Phys. Rev. D, 103, 103006, \dodoi{10.1103/PhysRevD.103.103006}

\bibitem[{You {et~al.}(2021)You, Zhu, Ashton, Thrane, \& Zhu}]{You:2020wju}
You, Z.-Q., Zhu, X.-J., Ashton, G., Thrane, E., \& Zhu, Z.-H. 2021, Astrophys. J., 908, 215, \dodoi{10.3847/1538-4357/abd4d4}

\bibitem[{Zenteno {et~al.}(2025)}]{Zenteno:2025hix}
Zenteno, A., {et~al.} 2025, Astron. Astrophys., 698, A171, \dodoi{10.1051/0004-6361/202452440}

\bibitem[{Zonca {et~al.}(2019)Zonca, Singer, Lenz, Reinecke, Rosset, Hivon, \& Gorski}]{Zonca:2019vzt}
Zonca, A., Singer, L., Lenz, D., {et~al.} 2019, Journal of Open Source Software, 4, 1298, \dodoi{10.21105/joss.01298}

\bibitem[{{Zweizig, John}(2006)}]{DMTdocumentation}
{Zweizig, John}. 2006, {The Data Monitor Tool Project}, \href{https://labcit.ligo.caltech.edu/~jzweizig/DMT-Project.html}{labcit.ligo.caltech.edu/\~{}jzweizig/DMT-Project.html}

\end{thebibliography}

\ifprintauthors
\allauthors
\fi
\end{document}